\documentclass[aps, prd, reprint, onecolumn, amsmath, amssymb, nofootinbib]{revtex4-2} \usepackage{graphicx} \usepackage{bm} \usepackage[hidelinks]{hyperref}
\usepackage{mathtools,booktabs} \usepackage{multirow} \usepackage{tikz,pgfplots} \usetikzlibrary{arrows.meta} \definecolor{charge}{RGB}{42,91,127} \pgfplotsset{compat=1.18}
\newcommand{\dd}{\mathrm d}

\newcommand{\cN}{\mathcal N}
\newcommand{\Nlapse}{N}
\newcommand{\cX}{\mathcal X}
\newcommand{\cY}{\mathcal Y}
\newcommand{\cW}{\mathcal W}
\newcommand{\cK}{\mathcal{K}}
\newcommand{\cH}{\mathcal H}
\newcommand{\cM}{\mathcal M}
\newcommand{\cA}{\mathcal A}
\newcommand{\AdS}{\mathrm{AdS}}
\newcommand{\vol}{\operatorname{vol}}
\newcommand{\sech}{\operatorname{sech}}
\newcommand{\arctanh}{\operatorname{arctanh}}
\newcommand{\vev}[1]{\langle #1\rangle}
\newcommand{\OO}{\mathcal O}
\newcommand{\bX}{\mathbf X}
\newcommand{\Xt}{\widetilde X}
\newcommand{\bXt}{\widetilde{\mathbf X}}
\newcommand{\bv}{\mathbf V_\perp}
\newcommand{\om}{\omega_3}
\newcommand{\omt}{\widetilde\omega_3}

\newcommand{\gp}{\Gamma^{\hat +}}
\newcommand{\gm}{\Gamma^{\hat -}}
\newcommand{\gr}{\Gamma^{\hat r}}
\newcommand{\gy}{\Gamma^{\hat y}}

\begin{document}

\title{Null-Dependent Mass Deformations of ABJM Theory: Supersymmetric Waves and M-Brane Dynamics}

\author{Seungjoon Hyun} \email{sjhyun@yonsei.ac.kr} \affiliation{ Department of Physics, Yonsei University, Seoul 03722, Korea
}

\author{Kyung Kiu Kim} \email{kimkyungkiu@kookmin.ac.kr} \affiliation{ College of General Education, Kookmin University, Seoul 02707, Korea
}

\author{Taehyeon Song} \email{sthing@yonsei.ac.kr} \affiliation{ Department of Physics, Yonsei University, Seoul 03722, Korea
}
\begin{abstract}
We construct exact solutions of four-dimensional maximal gauged supergravity dual to ABJM theory with a mass parameter $m(u)$ that depends on a null coordinate. We allow any smooth profile of fixed sign as well as $m=0$. Generic solutions preserve eight real supercharges for $k=1,2$ and six for $k>2$. An independent normalizable gravitational wave determines the null component of the boundary stress tensor. On the Coulomb branch, the eleven-dimensional uplift describes M2-branes uniformly distributed over a four-ball of varying radius. We reconstruct their radial current and determine their contribution to the wave. For nonzero mass, we identify the four-form flux induced by the null deformation of the Pope--Warner dielectric flow. On both branches, the number of supercharges doubles when the scalar profile parameter obeys $r_p(u)\propto 1/u$ and the normalizable wave coefficient vanishes. We show that these solutions are locally equivalent to static flows. In the static frame, $u=0$ maps to a patch of past null infinity of the three-dimensional boundary spacetime. We show that precisely the six global generators of the infinite-dimensional $\mathfrak{bms}_3$ algebra extend to conformal Killing vectors of the flat boundary. They preserve the mass and condensate profiles, providing a geometric link to flat-space holography.
\end{abstract}

\maketitle
\vspace{0pt minus 12pt}

\section{Introduction}\label{sec:intro}

ABJM theory describes the low-energy dynamics of $N$ coincident M2-branes on $\mathbb C^4/\mathbb Z_k$, where $k$ is the Chern--Simons level~\cite{Aharony:2008ug}. Its holographic dual is M-theory on $\AdS_4\times S^7/\mathbb Z_k$, which admits an eleven-dimensional supergravity description. ABJM theory also admits a mass deformation that breaks conformal symmetry while preserving all Poincar\'e supersymmetries~\cite{Hosomichi:2008jb, Gomis:2008vc}. The supersymmetric vacua of the resulting theory have been studied in field theory~\cite{Gomis:2008vc, Kim:2010mr} and through their gravitational descriptions, including dielectric M2--M5 configurations~\cite{Pope:2003jp, Bena:2004jw} and bubbling geometries~\cite{Lin:2004nb, Jang:2016aug}.

Supersymmetry in ABJM theory can be preserved even when the mass parameter depends on spacetime coordinates. In particular, mass deformations with arbitrary dependence on a single spatial or lightlike coordinate have been shown to preserve half of the Poincar\'e supersymmetries~\cite{Kim:2018qle}. For spatially dependent mass deformations, gravity duals have been constructed in the $SO(4)\times SO(4)$-invariant sector of four-dimensional maximal gauged supergravity~\cite{Gauntlett:2018vhk,Arav:2018njv}. The periodic Susy Q solutions describe boomerang RG flows that return to the ABJM vacuum in the infrared. More generally, reducing the BPS equations to a Helmholtz equation allows for a broader class of spatial profiles. Studies of inhomogeneous mass deformations have also addressed supersymmetric vacua~\cite{Kim:2019kns}, confinement transitions~\cite{Ahn:2019pqy}, and thermal pressure anisotropy~\cite{Hyun:2019juj}. Related deformations have been investigated in various other models~\cite{Kim:2020jrs,Kwon:2021flc,Kwon:2022fhv,Ho:2022omx,Kim:2023abp,Kim:2024gpu,Kim:2024gfn}. Of particular interest are spatially varying mass profiles of the form $m(x)\propto 1/x$, which preserve a subgroup of the original conformal symmetry~\cite{Herzog:2019bom,Dulac:2026hry}. We will encounter a similar situation in Section~\ref{sec:enhancedsymmetries}.

The holographic description of null-dependent mass deformations of ABJM theory, on the other hand, remains less explored. Null-dependent deformations have a long history in holography, particularly in the context of $\mathcal{N}=4$ super Yang--Mills (SYM) theory with varying marginal couplings~\cite{Chu:2006pa,Das:2006dz,Das:2006pw}. The holographic stress tensor in such backgrounds was investigated in~\cite{Awad:2007fj}, while normalizable null deformations of AdS with a nonvanishing null component of the boundary stress tensor were studied in~\cite{Narayan:2012wn}. In gauged supergravity, supersymmetric null deformations of scalar domain walls and their accompanying gravitational waves have also been studied~\cite{Celi:2006pd,Klemm:2009uw}. More broadly, related studies of time-dependent supersymmetric backgrounds include solutions admitting null Killing spinors and supersymmetric branes in pp-wave backgrounds~\cite{Ishino:2005ru,Ohta:2006sw,Maeda:2009tq}.

In this paper, we construct gravity duals of ABJM theory with a mass parameter that depends on the null coordinate $u=(t+x)/\sqrt{2}$. The null projection on the boundary supersymmetry parameters allows an arbitrary function $m(u)$. We focus on smooth profiles of fixed sign and include the massless case $m=0$. In gauged supergravity, the null projection eliminates the $u$ derivatives of the scalar from the spin-$\tfrac12$ variation, and the $uu$-component of the Einstein equation determines the gravitational backreaction. At the level of the metric--scalar sector with vanishing vector field strengths, our solutions can also be described within the $\mathcal{N}=2$ framework classified by Klemm and Zorzan~\cite{Klemm:2009uw}. In Appendix~\ref{app:n1bps}, we derive the BPS equations using an $\mathcal{N}=1$ formulation of the truncation and explain its relation to the $\mathcal{N}=2$ model of Klemm and Zorzan.

Working in the $SO(4)\times SO(4)$-invariant truncation, we obtain exact solutions for these profiles, extending the static Pope--Warner flows~\cite{Pope:2003jp} by incorporating null dependence and an accompanying null wave. We analyze the supersymmetry preserved by these solutions using the fermion variations of the full four-dimensional $\mathcal N=8$ gauged supergravity. For a generic profile, the solutions preserve eight real supercharges, six of which survive the ABJM $\mathbb Z_k$ quotient for $k>2$.

Using holographic renormalization, we compute the scalar one-point functions and the boundary stress tensor. In addition to the wave induced by the varying scalar, the bulk equations admit an independent normalizable wave whose coefficient $\Sigma(u)$ determines the null component of the boundary stress tensor. This coefficient is independent of the prescribed scalar profile and thus provides additional data specifying the boundary state. The resulting one-point functions satisfy the trace and diffeomorphism Ward identities.

We investigate the M-brane origin of our solutions through their consistent uplift to eleven dimensions. On the Coulomb branch, where the mass source vanishes, we find that the M2-branes are uniformly distributed over a four-ball whose radius varies along the null direction. We reconstruct the corresponding charge current and determine the contribution of the transverse motion of the M2-branes to the gravitational wave by matching the uplift to the fields of moving M2 sources~\cite{Sfetsos:2005bi,Dabholkar:1995nc}. If the transverse motion generates the entire wave, this matching fixes $\Sigma(u)$ uniquely. On the dielectric branch, where the mass source is nonzero, the uplift describes a null deformation of the Pope--Warner flow, in which M5-branes wrapping internal three-spheres carry dissolved M2 charge~\cite{Pope:2003jp,Bena:2004jw}. We analyze how the null dependence of the mass deformation is encoded in the eleven-dimensional geometry and four-form flux.

Both the Coulomb and dielectric branches exhibit enhanced supersymmetry when the normalizable wave coefficient $\Sigma(u)$ vanishes and the function $r_p(u)$ governing the bulk scalar profile is either a positive constant or of the form $r_p(u)=c_0/(u-u_0)$. For the inverse null profile, we take $c_0>0$ and restrict our attention to the null half-space $u-u_0>0$. The number of preserved supercharges then doubles to sixteen for $k=1,2$ and twelve for $k>2$. The inverse null profile is locally related to the static flow by a bulk coordinate transformation that induces a conformal transformation on the boundary. This map explains how the three-dimensional Poincar\'e symmetry of the static flow survives the null dependence. In the conformal frame of the static flow, the plane $u=u_0$ corresponds to a patch of null infinity, where the six preserved spacetime generators realize the global subalgebra of $\mathfrak{bms}_3$.

Section~\ref{sec:holo} reviews null-dependent mass deformations of ABJM theory and the holographic dictionary. In Section~\ref{sec:4d}, we construct the four-dimensional solutions, analyze their supersymmetry, and compute the holographic one-point functions. Section~\ref{sec:uplift} presents the eleven-dimensional uplift and its interpretation in terms of moving M2-branes and dielectric M5-branes. Section~\ref{sec:enhancedsymmetries} examines the enhanced symmetries of the inverse null profile and their realization at null infinity. We conclude in Section~\ref{sec:discussion}. The appendices contain the supersymmetry and field equations, holographic renormalization, uplift conventions, and detailed M2 source matching.

\section{Null-Dependent Mass Deformations and the Holographic Dictionary}
\label{sec:holo}

In this section, we review the null-dependent mass-deformed ABJM (NmABJM) theory and briefly discuss the inverse null mass profile and its associated supersymmetry enhancement. We also outline the holographic renormalization procedure and the corresponding dictionary between bulk fields and boundary operators.

\subsection{NmABJM theory}\label{sec:fieldtheory}

We begin by recalling the mass deformation of ABJM theory and the conventions needed to describe its null-dependent extension. ABJM theory has gauge group $U(N)_k\times U(N)_{-k}$, with four complex scalar fields $Y^A$ and their fermionic partners $\psi_A$, where $A=1,\ldots,4$. The supersymmetric mass deformation~\cite{Hosomichi:2008jb,Gomis:2008vc} is characterized by the matrix
\begin{equation}
\label{eq:MAB} M_A{}^B=\operatorname{diag}(1,1,-1,-1).
\end{equation}
In the conventions of~\cite{Kim:2018qle}, the mass-dependent terms in the Lagrangian are
\begin{equation}
\Delta\mathcal L=-m\, \OO_m-m^2\mathcal O_K. \label{eq:FTdeformation}
\end{equation}
Here $\mathcal{O}_K=\operatorname{Tr}(Y_A^\dagger Y^A)$, while $\OO_m$ is the dimension-two operator containing fermion bilinears and quartic scalar interactions:
\begin{align}
\OO_m={}&i M_A{}^B\operatorname{Tr}(\psi^{\dagger A}\psi_B) -\frac{4\pi}{k}M_B{}^D\operatorname{Tr}\left(Y_C^\dagger Y^C Y_D^\dagger Y^B-Y^C Y_C^\dagger Y^B Y_D^\dagger\right). \label{eq:FTmassoperator}
\end{align}
To obtain the null-dependent deformation, we allow the mass parameter to depend on the null coordinate, $m=m(u)$, with $u=(t+x)/\sqrt{2}$. We next specify the supersymmetry conventions used to identify the supercharges preserved by this deformation. The ABJM supersymmetry parameters $\omega_{AB}$ are two-component spinors, antisymmetric in the $SU(4)$ indices, and satisfy
\begin{equation}
\omega^{AB}=-\omega^{BA}=(\omega_{AB})^*=\frac12\varepsilon^{ABCD}\omega_{CD}, \label{eq:FTspinorreality}
\end{equation}
where $\varepsilon^{ABCD}$ is the invariant antisymmetric tensor with the orientation $\varepsilon^{1234}=1$. These parameters describe the six Majorana spinors, corresponding to twelve real supercharges of the manifest $\mathcal N=6$ supersymmetry. We use three-dimensional gamma matrices $\gamma^\alpha$ satisfying $\{\gamma^\alpha,\gamma^\beta\}=2\eta^{\alpha\beta}$. In Cartesian coordinates, $x^\alpha=(t,x,y)$ with signature $(-,+,+)$. In light-cone coordinates, we use $\alpha=+,-,3$, with $x^+=u$, $x^-=v=(t-x)/\sqrt{2}$, and $x^3=y$.

We use the mass-dependent supersymmetry transformations of the constant-mass theory, with the mass replaced by its spacetime-dependent profile~\cite{Kim:2018qle}. For $m=m(x)$, supersymmetry of the mass-deformed action requires an additional coupling proportional to $m'(x)M_A{}^B\operatorname{Tr}(Y^A Y_B^\dagger)$~\cite{Kim:2018qle}. For $m=m(u)$, the terms proportional to $\dot m\equiv\partial_u m$ in the supersymmetry variation of the full action instead multiply $\gamma^+\omega_{AB}$ and vanish if we impose
\begin{equation}
\gamma^+\omega_{AB}=0,\qquad \gamma^+=\frac{1}{\sqrt2}\left(\gamma^t+\gamma^x\right),\label{eq:FTnullprojection}
\end{equation}
so no additional scalar coupling proportional to $\dot m$ is required. This is the boundary counterpart of the bulk null projection and leaves six of the twelve Poincar\'e supercharges of ABJM~\cite{Kim:2018qle}, in agreement with the generic quotient count in Section~\ref{sec:4d}.

The profile $m(u)\propto 1/(u-u_0)$ on $u>u_0$ is the null analogue of the spatial conformal mass deformation $m(x)\propto 1/x$ on $x>0$~\cite{Herzog:2019bom,Dulac:2026hry}. A conformal transformation of the boundary coordinates and the mass source locally relates the inverse null profile to a constant mass. We discuss the resulting supersymmetry enhancement in Section~\ref{sec:reciprocalenhancement}.

We next summarize the internal symmetries and operator content relevant to the holographic description. The supergravity sector relevant to our construction has $SO(4)\times SO(4)$ internal symmetry before the ABJM quotient. For $k>2$, the subgroup of this $SO(4)\times SO(4)$ symmetry that commutes with the quotient action has Lie algebra $\mathfrak{su}(2)\oplus\mathfrak{su}(2) \oplus\mathfrak{u}(1)\oplus\mathfrak{u}(1)$. In the field-theory embedding, the two $SU(2)$ factors rotate the doublets $(Y^1,Y^2)$ and $(Y^3,Y^4)$ selected by the matrix $M_A{}^B$ defined in (\ref{eq:MAB}). The two abelian factors correspond to opposite phase rotations of these doublets within $SU(4)$ and to the common phase rotation $U(1)_b$ associated with the Hopf circle.

The two protected operators relevant to the supergravity truncation are $\OO_m$ defined in~\eqref{eq:FTmassoperator} and the scalar bilinear operator $\mathcal O_{\mathcal X}$, identified up to normalization as~\cite{Gauntlett:2018vhk,Arav:2018njv}
\begin{equation}
\mathcal O_{\mathcal X}\sim M_A{}^B\operatorname{Tr}(Y^A Y_B^\dagger). \label{eq:FTOperators}
\end{equation}
These operators belong to a short supermultiplet of the undeformed ABJM theory and have protected conformal dimensions $(\Delta_{\mathcal X},\Delta_{\mathcal Y})=(1,2)$. On the other hand, the $SU(4)$ singlet $\mathcal O_K$ in (\ref{eq:FTdeformation}), known as the Konishi operator~\cite{Imaanpur:2010yk}, is not BPS-protected and may acquire an anomalous dimension~\cite{Minahan:2008hf}. It has no corresponding bulk field in this truncation~\cite{Gauntlett:2018vhk, Arav:2018njv}. Its quadratic mass coupling in~\eqref{eq:FTdeformation} is nevertheless part of the supersymmetric deformation.

We denote the holographic sources by $\cX_s$ and $\cY_s$ and the corresponding operators by $\OO_{\cX}$ and $\OO_{\cY}$. We distinguish $\OO_{\cY}$ from the same operator in the Lagrangian normalization, $\OO_m$ in~\eqref{eq:FTmassoperator}. For the null-dependent deformation considered here, the null projection allows an arbitrary mass profile $m(u)$ without requiring an additional scalar coupling. We therefore take $\cX_s=0$. Choosing the orientation of the bulk pseudoscalar so that positive $m$ corresponds to positive $\cY_s$, we find
\begin{equation}
\mathcal Y_s(u)=2m(u),\qquad \OO_m=-2\OO_{\cY}.
\label{eq:massnormalization}
\end{equation}
Appendix~\ref{app:massnormalization} derives the factor of two from the two-point functions in the undeformed theory and checks it using the sphere free energy. We adopt the holographic conventions of~\cite{Gauntlett:2018vhk,Arav:2018njv}.

\subsection{Holographic dictionary}\label{sec:sourcedata}

We use boundary coordinates $x^\alpha=(u,v,y)$ and restrict the bulk fields to depend only on $u$ and the radial coordinate $r$. In Fefferman--Graham (FG) gauge the metric takes the form
\begin{equation}
ds_4^2=\frac{dr^2}{r^2}+r^2g_{\alpha\beta}(r,u)\,dx^\alpha dx^\beta,
\end{equation}
and the complex scalar field is written explicitly in terms of real and imaginary parts:
\begin{align}
\mathcal{Z}(r,u)=\mathcal{X}(r,u)+ i\mathcal{Y}(r,u).
\end{align}
To identify the boundary sources and expectation values, we consider the asymptotic expansions of the metric and scalar fields near $r\to\infty$:
\begin{align}
g_{\alpha\beta}&=g_{(0)\alpha\beta}  + \frac{1}{r^2} g_{(2)\alpha\beta} + \frac{1}{r^3} g_{(3)\alpha\beta}+\OO(r^{-4}),\\
\mathcal{X}&=\frac{1}{r}\cX_1(u)+\frac{1}{r^2}\cX_2(u)+\OO(r^{-3}),\\
\mathcal{Y}&=\frac{1}{r}\cY_1(u)+\frac{1}{r^2}\cY_2(u)+\OO(r^{-3}),
\end{align}
where the boundary metric is set by $g_{(0)\alpha\beta}\dd x^\alpha\dd x^\beta=-2\dd u\dd v+\dd y^2$.

Both bulk scalars, $\cX$ and $\cY$, have mass squared $-2$ in unit-radius $\AdS_4$, allowing both standard and alternate quantizations. Supersymmetry selects alternate quantization for $\cX$, with $\Delta_{\cX}=1$, and standard quantization for $\cY$, with $\Delta_{\cY}=2$. The corresponding generating functionals are related by a Legendre transform~\cite{Klebanov:1999tb}. Supersymmetry constrains the scalar boundary conditions and the associated boundary terms~\cite{Freedman:2016yue}. We set the AdS radius and $16\pi G_4$ to one. We use the supersymmetric renormalization scheme and normalizations of~\cite{Gauntlett:2018vhk, Arav:2018njv}, without additional finite multi-trace or curvature counterterms. Then, the coefficients in the asymptotic expansion relate to the sources and expectation values as follows:
\begin{equation}
\cX_s=-4\cX_2,\quad\vev{\OO_{\cX}}=\cX_1,\qquad \cY_s=\cY_1,\quad\vev{\OO_{\cY}}=4\cY_2 .\label{eq:dictionary}
\end{equation}

The boundary stress tensor is defined through the variation of the renormalized on-shell action:
\begin{align}
\delta S_{\rm ren} =\int d^3x\,\sqrt{-g_{(0)}}\, \bigg[ &-\frac12\langle T_{\alpha\beta}\rangle \delta g_{(0)}^{\alpha\beta} +\langle\OO_{\cX}\rangle\delta\cX_s +\langle\OO_{\cY}\rangle\delta\cY_s \bigg].
\end{align}
We follow the holographic stress-tensor prescription of~\cite{Balasubramanian:1999re,deHaro:2000vlm}, including the supersymmetric scalar boundary terms of~\cite{Gauntlett:2018vhk,Arav:2018njv}. The explicit stress tensor for our solutions will be evaluated in Section~\ref{sec:4d}. The quadratic coupling to $\mathcal O_K$ is not treated as an independent source in the present supergravity truncation. In the chosen renormalization scheme~\cite{Skenderis:2002wp,Gauntlett:2018vhk,Arav:2018njv}, the diffeomorphism and Weyl Ward identities for the retained sources and operators are therefore given by
\begin{align}
\vev{T^\alpha{}_\alpha}&=2\cX_s\vev{\OO_{\cX}} +\cY_s\vev{\OO_{\cY}},\label{eq:Weyl}\\
\nabla^\alpha\vev{T_{\alpha\beta}}&=\vev{\OO_{\cX}}\partial_\beta\cX_s +\vev{\OO_{\cY}}\partial_\beta\cY_s . \label{eq:diffeo}
\end{align}
Here $\nabla_\alpha$ denotes the covariant derivative associated with the boundary metric $g_{(0)\alpha\beta}$.

\section{Supersymmetric null solutions in four dimensions}\label{sec:4d}

In this section, we construct supersymmetric null-dependent solutions in four-dimensional gauged supergravity and analyze their preserved supersymmetries. We then apply the holographic dictionary of Section~\ref{sec:sourcedata} to determine the corresponding boundary sources, one-point functions, and stress tensor.

\subsection{Construction and supersymmetry of null solutions}
\label{sec:nullsolutions}

We consider the $SO(4)\times SO(4)$-invariant sector of four-dimensional maximal gauged supergravity~\cite{deWit:1982bul,Cvetic:1999au,Gauntlett:2018vhk}, using the scalar field $\mathcal Z$ and the conventions introduced in Section~\ref{sec:sourcedata}. Its bosonic action is
\begin{equation}
S_4=\int\dd^4x\sqrt{-g}\left[ R-\frac{2\partial_\mu\mathcal{Z}  \partial^\mu\bar{\mathcal{Z}}}  {(1-|\mathcal{Z}|^2)^2} +\frac{2(3-|\mathcal{Z}|^2)} {1-|\mathcal{Z}|^2}\right]. \label{eq:action}
\end{equation}
The vacuum $\mathcal{Z}=0$ corresponds to unit-radius $\AdS_4$. Using the null coordinates $(u,v,y)$ introduced in Section~\ref{sec:fieldtheory}, we seek solutions of the form
\begin{equation}
\dd s_4^2=\Nlapse{}^2\dd r^2+e^{2A}(-2\dd u\dd v+H\dd u^2)+e^{2V}\dd y^2, \qquad \mathcal{Z}=\mathcal{Z}(r,u),\label{eq:ansatz}
\end{equation}
where $N$ is the radial lapse function and all metric functions depend only on $r,u$. Dots and primes denote $\partial_u$ and $\partial_r$, respectively, unless specified otherwise. The function $H$ describes a gravitational wave propagating along the null direction. We use the null coframe
\begin{equation}
e^{\hat +}=e^A\dd u,\quad e^{\hat -}=e^A\left(\dd v-\frac H2\dd u\right), \quad e^{\hat y}=e^V\dd y,\quad e^{\hat r}=\Nlapse{}\dd r, \qquad \eta_{\hat +\hat -}=-1.\label{eq:frame}
\end{equation}
Hatted indices refer to the local Lorentz frame, with $e^{\hat r}$ oriented toward the asymptotic boundary, and the Dirac matrices obey $\{\Gamma^{\hat a},\Gamma^{\hat b}\}=2\eta^{\hat a\hat b}$.

The BPS equations can be obtained from the $\cN=1$ formulation of this truncation, as detailed in Appendix~\ref{app:n1bps}. For a four-component Majorana supersymmetry parameter $\widehat\epsilon$, we impose the radial projection $\gr\widehat\epsilon=-\widehat\epsilon$, together with the null projection $\gp\widehat\epsilon=0$. Since $\Gamma^u=e^{-A}\gp$, the null projection gives $\Gamma^u\partial_u\mathcal Z\,\widehat\epsilon=0$, eliminating the term involving $\partial_u\mathcal Z$ from the spin-$\tfrac12$ variation~\eqref{eq:n1chi}. The remaining spin-$\tfrac12$ and gravitino BPS equations are given by
\begin{equation}
\Nlapse{}^{-1}\mathcal{Z}'+\mathcal{Z}\sqrt{1-|\mathcal{Z}|^2}=0,\qquad \Nlapse{}^{-1}A'=\Nlapse{}^{-1}V'=\frac{1}{\sqrt{1-|\mathcal{Z}|^2}}.\label{eq:bps}
\end{equation}
The radial BPS equations determine the radial dependence at each fixed $u$ and contain no $u$ derivatives. The remaining gravitino equations constrain the scalar phase, as discussed below. The null projection removes all terms involving $H$ from the gravitino variation, so the $uu$-component of the Einstein equation determines the wave profile, as in the four-dimensional classification of null supersymmetric solutions~\cite{Klemm:2009uw}.

With $\mathcal{Z}=\rho\, e^{i \theta}$, the radial scalar BPS equation in~\eqref{eq:bps} gives $\theta'=0$. Compatibility of the radial and null gravitino equations further requires $\dot\theta=0$ on a nontrivial flow, leaving a constant phase $\theta_0$. The radial equations imply that $V-A$ depends only on $u$. We choose the radial gauge $N=1/r$ and normalize $e^A/r\to1$ as $r\to\infty$. Requiring the boundary metric to be $-2\dd u\dd v+\dd y^2$ then fixes $V=A$. Integrating the radial BPS equations~\eqref{eq:bps} at fixed $u$, with an integration parameter $r_p(u)$, we obtain
\begin{equation}
\rho=\frac{2\,r_p(u)\,r}{r^2+r_p(u)^2},\qquad e^A=\frac{r^2-r_p(u)^2}{r}.\label{eq:flow}
\end{equation}
Here $r_p(u)$ is an arbitrary smooth positive function on the nontrivial branch. We also include the solution with $r_p$ identically zero. The radial BPS equations impose no differential constraint on its $u$ dependence. We work in the exterior region $r>r_p(u)$, which extends to the AdS boundary $r=\infty$.

To determine $H$ and check whether the field equations restrict $r_p(u)$, we turn to the bosonic equations of motion. For constant scalar phase, $\theta=\theta_{0}$, they are
\begin{align}
&\square\rho+\frac{2\rho}{1-\rho^2}(\partial\rho)^2+2\rho=0,\label{eq:scalarEOM}\\
&\mathcal{E}_{\mu\nu}\equiv R_{\mu\nu} -\frac{2\partial_\mu\rho\partial_\nu\rho}{(1-\rho^2)^2} +\frac{3-\rho^2}{1-\rho^2}g_{\mu\nu}=0.\label{eq:Einstein}
\end{align}
The radial BPS equations imply the scalar equation and all components of the Einstein equation except $\mathcal{E}_{uu}=0$. Since $g^{uu}=0$ and the fields are independent of $v$, only radial derivatives contribute to the scalar equation. The mixed equation $\mathcal{E}_{ur}=0$ follows from the radial BPS equations. The $u$ derivatives enter $\mathcal{E}_{uu}$ through the combination
\begin{equation}
\cM(u)=r_p\ddot{r}_p-3\dot{r}_p^2.\label{eq:M}
\end{equation}
In terms of this function, the remaining Einstein equation becomes
\begin{equation}
H''+\left(\frac{6r}{r^2-r_p^2}-\frac2r\right)H' =\frac{4\cM(u)}{(r^2-r_p^2)^3},\label{eq:Hode}
\end{equation}
which is a radial equation for the wave at each value of $u$, so it imposes no differential constraint on $r_p(u)$. The reduction of the field equations is given in Appendix~\ref{app:einstein}.

As seen from the combination $-2\dd u\dd v+H\dd u^2$ in the metric ansatz (\ref{eq:ansatz}), a radially constant term in $H$ can be removed by a $u$-dependent shift of $v$. Using this coordinate freedom, we write the general solution of~\eqref{eq:Hode} as
\begin{equation}
H(r,u)=\frac{\cM(u)}{(r^2-r_p(u)^2)^2}+\Sigma(u)F(r;r_p(u)).\label{eq:Hfull}
\end{equation}
We normalize the homogeneous solution so that the remaining integration function $\Sigma(u)$ satisfies $\vev{T_{uu}}=\Sigma(u)$. At fixed $u$, the radial function $F(r;r_p(u))$ satisfies $\partial_r F=-r^2/(r^2-r_p(u)^2)^3$. Imposing $F(\infty;r_p(u))=0$, we obtain
\begin{equation}
F(r;r_p(u))=\int_r^\infty\frac{s^2\,\dd s}{(s^2-r_p(u)^2)^3}.\label{eq:F}
\end{equation}
For $r_p(u)\ne0$, the integral evaluates to
\begin{equation}
F(r;r_p(u))=\frac{r(r^2+r_p(u)^2)}{8r_p(u)^2(r^2-r_p(u)^2)^2}-\frac{1}{16r_p(u)^3}\log\frac{r+r_p(u)}{r-r_p(u)}.\label{eq:Fclosed}
\end{equation}
This is regular at $r_p=0$ for fixed $r>0$, where $F(r;0)=1/(3r^3)$. At large $r$ and fixed $u$, it has the expansion
\begin{equation}
F(r;r_p(u))=\frac{1}{3r^3}+\frac{3r_p(u)^2}{5r^5}+\OO(r^{-7}).\label{eq:Fasym}
\end{equation}
The first term in~\eqref{eq:Hfull} is the particular wave sourced by the varying scalar, whereas the second term with $\Sigma$ represents an independent normalizable wave solving the homogeneous equation. Using the holographic dictionary of Section~\ref{sec:sourcedata}, we will show below that $\Sigma(u)$ determines the null component of the boundary stress tensor at fixed scalar sources.

Collecting the results, we introduce the dimensionless ratio
\begin{equation}\label{eq:dimless rp}
\hat r_p(r,u)\equiv\frac{r_p(u)}{r}
\end{equation}
and write the metric and scalar field as
\begin{subequations}\label{eq:mainfields}
\begin{align}
&\dd s_4^2=\frac{\dd r^2}{r^2}+r^2(1-\hat r_p^2)^2\left[-2\dd u\dd v+\dd y^2+H(r,u)\dd u^2\right],\label{eq:mainmetric}\\
&\mathcal Z(r,u)=e^{i\theta_0}\frac{2\hat r_p}{1+\hat r_p^2}.\label{eq:mainscalar}
\end{align}
\end{subequations}
Here $H(r,u)$ is given by~\eqref{eq:Hfull}. The metric in square brackets has a three-dimensional pp-wave form at fixed $r$. The solutions are characterized by two arbitrary smooth functions, $r_p(u)$ and $\Sigma(u)$, and a constant scalar phase $\theta_0$. These solutions include both known limiting cases and new null-dependent configurations. Their holographic boundary data are summarized in Table~\ref{tab:solution_classes}. For arbitrary $r_p(u)$ and $\Sigma(u)$, the metric preserves the Killing vectors
\begin{equation}
P_v=\partial_v,\qquad P_y=\partial_y,\qquad J_{vy}=u\partial_y+y\partial_v.\label{eq:nullisometries}
\end{equation}
The third generates a null rotation, with $[P_y,J_{vy}]=P_v$. A generic nonconstant profile breaks time and $x$ translations individually, as well as Lorentz transformations that change $u$.

We determine the supersymmetry preserved by these solutions using the fermion variations of the full four-dimensional $\cN=8$ theory, as detailed in Appendix~\ref{app:maximal}. At constant scalar phase, the composite connections vanish and the phase factors cancel from the spin-$\tfrac12$ equations. Each of the eight Majorana parameters $\widehat\epsilon^I$, $I=1,\ldots,8$, therefore obeys the same spacetime conditions, with Killing spinors
\begin{equation}
\widehat\epsilon^I=e^{A/2}\eta^I,\qquad \gr\eta^I=-\eta^I,\qquad\gp\eta^I=0,\label{eq:killingspinor}
\end{equation}
where the $\eta^I$ are constant. The two projections in~\eqref{eq:killingspinor} leave one real component per Majorana spinor and impose no restriction on $I$. Both terms in~\eqref{eq:Hfull} preserve these eight supercharges. The ABJM quotient retains all eight for $k=1,2$ and six for $k>2$.\footnote{Under the $SU(4)\times U(1)_b$ decomposition associated with the Hopf circle of $S^7$, the internal spinors branch as $\mathbf8_s=\mathbf6_0\oplus\mathbf1_2\oplus\mathbf1_{-2}$, where the subscripts denote the $U(1)_b$ charges $Q_b=0,\pm2$. The $\mathbb Z_k$ quotient retains components satisfying $e^{2\pi i Q_b/k}=1$~\cite{Aharony:2008ug,Gauntlett:2018vhk}. Since the only nonzero charges in this decomposition are $Q_b=\pm2$, the charged components survive only for $k=1,2$. For $k>2$, only the six neutral components remain.}

For $r_p>0$, the number of supercharges doubles precisely when $\Sigma=0$ and $r_p$ is constant or proportional to $1/(u-u_0)$. Appendix~\ref{app:maximal} derives these conditions, and Section~\ref{sec:reciprocalenhancement} explains the enhancement through the local equivalence of the inverse null solution and the static flow. Pure AdS, with $r_p=\Sigma=0$, preserves all thirty-two supercharges of the $\cN=8$ theory.

\subsection{Holographic one-point functions}
\label{sec:onepoint}

\begin{table}[htbp]
\centering
\caption{The ABJM mass parameter and scalar condensate at representative values of the scalar phase $\theta_0$, for $r_p(u)>0$.}
\label{tab:phases}

\begingroup
\small
\setlength{\tabcolsep}{8pt}
\renewcommand{\arraystretch}{1.5}

\begin{tabular}{@{}l c c l@{}}
\toprule
$\arg\mathcal Z$ & $m(u)$ & $\vev{\OO_{\cX}}$ & Branch\\
\midrule
$\theta_0=0$ & $0$ & $2r_p$ & Coulomb branch\\
\addlinespace[3pt]
$0<\theta_0<\pi,\ \theta_0\ne\pi/2$ & $r_p\sin\theta_0$ & $2r_p\cos\theta_0$ & Dielectric branch with condensate\\
\addlinespace[3pt]
$\theta_0=\pi/2$ & $r_p$ & $0$ & Dielectric branch without condensate\\
\addlinespace[3pt]
$\theta_0=\pi$ & $0$ & $-2r_p$ & Coulomb branch\\
\bottomrule
\end{tabular}
\endgroup
\end{table}

To extract the boundary one-point functions, we expand the solutions~\eqref{eq:mainfields} near the AdS boundary $r\to\infty$. In the FG coordinates introduced in Section~\ref{sec:sourcedata}, we obtain
\begin{align}
&g_{\alpha\beta}(r,u)=g_{(0)\alpha\beta}-\frac{2r_p(u)^2}{r^2}g_{(0)\alpha\beta}+\frac{\Sigma(u)}{3r^3}\delta_\alpha^u\delta_\beta^u\nonumber\\
&\quad\quad\quad\quad\quad+\frac{1}{r^4}\left(r_p(u)^4g_{(0)\alpha\beta}+\cM(u)\delta_\alpha^u\delta_\beta^u\right)+\OO(r^{-5})\,,\label{eq:FG}\\
&\mathcal{Z}(r,u)=e^{i\theta_0}\left(\frac{2r_p(u)}{r}-\frac{2r_p(u)^3}{r^3}+\OO(r^{-5})\right).\label{eq:FGscalar}
\end{align}
The independent normalizable wave, characterized by $\Sigma(u)$, contributes to $g_{uu}(r, u)$ at order $r^{-3}$, whereas the particular wave induced by the scalar profile contributes at order $r^{-4}$ through $\cM(u)$. The absence of $r^{-2}$ terms in the scalar expansion implies $\cX_2=\cY_2=0$. Applying the holographic dictionary in~\eqref{eq:dictionary}, we obtain
\begin{equation}
\cX_s=0,\qquad\cY_s=2r_p(u)\sin\theta_0,\qquad\vev{\OO_{\cX}}=2r_p(u)\cos\theta_0,\qquad\vev{\OO_{\cY}}=0. \label{eq:onepoints}
\end{equation}
Table~\ref{tab:phases} summarizes the dependence of the mass and condensate on $\theta_0$. For a mass profile of fixed sign, interchanging the two $SU(2)$ doublets reverses the sign of $m$ and corresponds to $\theta_0\to\theta_0+\pi$ in the bulk. We therefore choose $0\leq\theta_0\leq\pi$, so that $m>0$ on the dielectric branch and $m=0$ on the Coulomb branch.

For $0<\theta_0<\pi$, the ABJM mass $m(u)$ fixes both the radial scale and the condensate at a given phase,
\begin{equation}
r_p(u)=\frac{\cY_s(u)}{2\sin\theta_0}=\frac{m(u)}{\sin\theta_0},\qquad\vev{\OO_{\cX}}=\cY_s(u)\cot\theta_0=2m(u)\cot\theta_0. \label{eq:sourcevevratio}
\end{equation}

We now evaluate the boundary stress tensor using the holographic prescription and renormalization scheme specified in Section~\ref{sec:sourcedata}. For the present solutions, the scalar boundary terms give no additional contribution at the relevant finite order, as shown in Appendix~\ref{app:holo}. Therefore,
\begin{equation}
\vev{T_{\alpha\beta}}=3g_{(3)\alpha\beta}=\Sigma(u)\delta_\alpha^u\delta_\beta^u.\label{eq:stress}
\end{equation}
In Cartesian boundary coordinates, this gives $\vev{T_{tt}}=\vev{T_{tx}}=\vev{T_{xx}}=\Sigma(u)/2$. Thus, $\Sigma(u)=\vev{T_{uu}}$ determines the null component of the boundary stress tensor independently of the scalar source profile. If we impose the local null energy condition (NEC) on the boundary stress tensor, we must require $\Sigma(u)\geq0$ at every $u$. The bulk equations do not impose this sign constraint. In particular, setting $\Sigma=0$ gives a vanishing boundary stress tensor, even when the scalar-induced particular wave $\cM(u)/(r^2-r_p(u)^2)^2$ is nonzero.

Finally, the resulting one-point functions satisfy the Ward identities~\eqref{eq:Weyl} and~\eqref{eq:diffeo}. Their right-hand sides vanish for arbitrary $r_p(u)$ and constant $\theta_0$, since $\cX_s=0$ and $\vev{\OO_{\cY}}=0$. The stress tensor is traceless because $g_{(0)}^{uu}=0$. For the diffeomorphism Ward identity, the only nonzero mixed component is $\vev{T^v{}_u}=-\Sigma(u)$, so that $\nabla^\alpha\vev{T_{\alpha u}}=-\partial_v \Sigma(u)=0$.

\begin{table}[t]
\centering
\caption{Supersymmetric null solutions and their boundary data in terms of the ABJM mass $m(u)=\cY_s(u)/2$. For all classes, $\cX_s=0$ and $\vev{\OO_{\cY}}=0$. The scalar phase $\theta_0$ is constant.}
\label{tab:solution_classes}

\begingroup
\footnotesize
\setlength{\tabcolsep}{4pt}
\renewcommand{\arraystretch}{1.4}
\begin{tabular}{|l|l|l|c|c|c|}
\hline
\multicolumn{3}{|c|}{Bulk perspective} & \multicolumn{3}{c|}{Boundary (ABJM) perspective} \\
\hline
Class & Bulk configuration & Interpretation & $m(u)$ & $\vev{\OO_{\cX}}$ & $\vev{T_{uu}}$ \\
\hline
Trivial & $r_p(u)=0,\ \Sigma=0$ & AdS vacuum & $0$ & $0$ & $0$ \\
\hline
Class I & $r_p(u)=0,\ \Sigma(u)\not\equiv0$ & Normalizable AdS wave & $0$ & $0$ & $\Sigma(u)$ \\
\hline
Class IIA & $r_p(u)=r_0>0,\ \Sigma=0$ & Static scalar flow & $r_0\sin\theta_0$ & $2r_0\cos\theta_0$ & $0$ \\
\hline
Class IIB & \shortstack[l]{$r_p(u)>0$ (nonconstant)\\$\Sigma=0$} & Null-dependent scalar flow & $r_p\sin\theta_0$ & $2r_p\cos\theta_0$ & $0$ \\
\hline
Class III & $r_p(u)>0,\ \Sigma(u)\not\equiv0$ & Scalar flow + normalizable wave & $r_p\sin\theta_0$ & $2r_p\cos\theta_0$ & $\Sigma(u)$ \\
\hline
\end{tabular}
\endgroup
\end{table}

\section{Eleven-dimensional Solutions and Their M-brane Interpretation}\label{sec:uplift}

In this section, we investigate the M-brane origin of the four-dimensional solutions by uplifting them to eleven dimensions. We first present the eleven-dimensional metric and four-form flux for the representative range $0\leq\theta_0\leq\pi$ in Section~\ref{sec:upliftmetric}. As discussed in the Introduction, the solutions fall into two branches distinguished by the presence or absence of a boundary mass source. On the Coulomb branch ($\theta_0=0,\pi$), we reconstruct the M2-brane charge distribution and its radial current in Section~\ref{sec:source}. We then determine how the transverse motion of the M2-branes contributes to the gravitational wave and the boundary stress tensor by matching the uplift to the fields of moving M2 sources in Section~\ref{sec:momentummatching}. On the dielectric branch ($0<\theta_0<\pi$), the solutions describe null deformations of the Pope--Warner dielectric flow. In Section~\ref{sec:dielectric}, we examine the resulting modifications of the four-form flux and discuss their interpretation in terms of M5-branes carrying dissolved M2 charge.

\subsection{Metric and four-form flux}\label{sec:upliftmetric}

The consistent $S^7$ reduction of eleven-dimensional supergravity~\cite{deWit:1986oxb,Cvetic:1999au} allows us to uplift the four-dimensional solutions constructed in Section~\ref{sec:4d}, including those with arbitrary null dependence. Using the dimensionless ratio $\hat r_p=r_p(u)/r$, we parametrize the complex scalar $\mathcal Z$ in terms of a real function $\lambda(\hat{r}_p)$ and the constant phase $\theta_0$ as
\begin{align}
\mathcal Z(r,u)=\tanh\frac{\lambda(\hat{r}_p)}{2}\,e^{i\theta_0},\qquad\lambda(\hat{r}_p)=4\arctanh\hat r_p.\label{eq:lambda}
\end{align}
Conversely, in the exterior region $0\leq\hat r_p<1$, the dimensionless ratio $\hat r_p$ can be expressed directly in terms of the complex scalar field as
\begin{equation}
\hat r_p=\tanh\frac{\lambda}{4}=\frac{|\mathcal Z|}{1+\sqrt{1-|\mathcal Z|^2}}.
\label{eq:rpinscalar}
\end{equation}

For the uplift, it is convenient to introduce the auxiliary function $D$ and the hyperbolic functions $C$ and $S$ associated with $\lambda$:
\begin{equation}
\begin{aligned}
&\frac{D}{r^2}=1-\hat r_p^2=\frac{2\sqrt{1-|\mathcal Z|^2}}{1+\sqrt{1-|\mathcal Z|^2}},\\[6pt]
&C(\hat{r}_p)=\cosh\lambda=\frac{1+|\mathcal Z|^2}{1-|\mathcal Z|^2},\\[6pt]
&S(\hat{r}_p)=\sinh\lambda=\frac{2|\mathcal Z|}{1-|\mathcal Z|^2}.
\end{aligned}
\label{eq:CS}
\end{equation}
The translation to the original uplift conventions is given in Appendix~\ref{app:uplift}. We also define $c(\xi)\equiv\cos\xi$ and $s(\xi)\equiv\sin\xi$, with $0\le\xi\le\pi/2$, and denote the metrics of two unit three-spheres by $\dd\Omega_3^2$ and $\dd\widetilde\Omega_3^2$. The corresponding eleven-dimensional metric is
\begin{equation}
\dd s_{11}^2=(\Xi_+\Xi_-)^{1/3}\left\{\frac{\dd r^2}{r^2}+\frac{D^2}{r^2}(-2\dd u\dd v+\dd y^2+H\dd u^2)+4\left[\dd\xi^2+\frac{c^2}{\Xi_+}\dd\Omega_3^2+\frac{s^2}{\Xi_-}\dd\widetilde\Omega_3^2\right]\right\},\label{eq:11metric}
\end{equation}
where the functions $\Xi_+$ and $\Xi_-$ are given by
\begin{equation}
\begin{aligned}
\Xi_+(\hat r_p,\xi)&=s^2+c^2(C+S\cos\theta_0)=s^2+c^2\frac{|1+\mathcal Z|^2}{1-|\mathcal Z|^2},\\[4pt]
\Xi_-(\hat r_p,\xi)&=c^2+s^2(C-S\cos\theta_0)=c^2+s^2\frac{|1-\mathcal Z|^2}{1-|\mathcal Z|^2}.
\end{aligned}
\label{eq:ZZ}
\end{equation}

The wave profile $H(r,u)$ appearing in~\eqref{eq:11metric} is given by~\eqref{eq:Hfull}, including the independent normalizable wave specified by $\Sigma(u)$. For $r_p=\Sigma=0$, the eleven-dimensional geometry reduces to $\AdS_4\times S^7$, with the sphere radius equal to two. For a positive constant $r_p$ and $\Sigma=0$, the solution belongs to Class IIA in Table~\ref{tab:solution_classes}. The uplift then describes the source-free Coulomb branch for $\theta_0=0,\pi$ and the static Pope--Warner dielectric flow for $0<\theta_0<\pi$.

We next turn to the eleven-dimensional four-form flux. The oriented volume forms $\om,\omt$ of the unit three-spheres satisfy $\int_{S^3}\om=\int_{\widetilde S^3}\omt=2\pi^2$. Our Hodge-star and orientation conventions are specified in Appendix~\ref{app:upliftconventions}. The volume form of the four-dimensional metric is
\begin{equation}
\vol_4=\frac{D^3}{r^4}\,\dd u\wedge\dd v\wedge\dd y\wedge\dd r.\label{eq:vol4main}
\end{equation}
We decompose the four-form into its Freund--Rubin contribution~\cite{Freund:1980xh}, a term containing $\dd\xi$, and a term involving the internal three-sphere volume forms $\om,\omt$. In these conventions, the uplift formula~\cite{Cvetic:1999au} gives
\begin{align}
F_4&=F_4^{\rm FR}+F_4^{I_1}+F_4^{I_2},\label{eq:fluxsum}\\
F_4^{\rm FR}&=-(2+C+\cos\theta_0 S\cos2\xi)\vol_4,\label{eq:FR}\\
F_4^{I_1}&=\cos\theta_0\sin2\xi\,(\star_4\dd\lambda)\wedge\dd\xi,\label{eq:I1}\\
F_4^{I_2}&=8\left(\dd Q_+\wedge\om-\dd Q_-\wedge\omt\right).\label{eq:I2}
\end{align}
Using $\mathcal Z=\cX+i\cY$, we write the functions $Q_\pm$ as
\begin{equation}
\begin{aligned}
Q_+(\hat r_p,\xi)&\equiv\frac{S\sin\theta_0\,c^4}{\Xi_+}=\frac{2\cY\,c^4}{(1-|\mathcal Z|^2)\Xi_+},\\[4pt]
Q_-(\hat r_p,\xi)&\equiv\frac{S\sin\theta_0\,s^4}{\Xi_-}=\frac{2\cY\,s^4}{(1-|\mathcal Z|^2)\Xi_-}.
\end{aligned}
\label{eq:Qdefs}
\end{equation}
The term $F_4^{I_1}$ involves the four-dimensional Hodge dual of $\dd\lambda$. Explicitly,
\begin{equation}
\dd\lambda=-\frac{4r_p}{D}\dd r+\frac{4r\dot r_p}{D}\dd u,\qquad \star_4\dd\lambda=\frac{4r_pD^2}{r^2}\dd u\wedge\dd v\wedge\dd y+\frac{4\dot r_p}{r}\dd u\wedge\dd y\wedge\dd r.\label{eq:starlambda}
\end{equation}
The three contributions to $F_4$ respond differently to the null dependence of the scalar. The Freund--Rubin term depends on $r_p(u)$ but contains no derivatives of it. By~\eqref{eq:starlambda}, $F_4^{I_1}$ acquires a term proportional to $\dot r_p\cos\theta_0$. In $F_4^{I_2}$, the $u$ dependence of $Q_\pm$ generates components along $\dd u\wedge\om$ and $\dd u\wedge\omt$, both proportional to $\dot r_p\sin\theta_0$. Appendix~\ref{app:uplift} gives the full expressions for $\dd Q_\pm$ in~\eqref{eq:dQplus} and~\eqref{eq:dQminus} and checks the normalization, orientation and Bianchi identity.

Although $\ddot r_p$ and $\Sigma(u)$ enter the metric through the wave profile $H$, neither appears in the coordinate components of $F_4$. This follows from the independence of $\vol_4$, $\star_4\dd r$ and $\star_4\dd u$ from $H$.

The phase dependence of the flux mirrors that of the boundary data in~\eqref{eq:onepoints}. At $\theta_0=0,\pi$, both the mass source and $F_4^{I_2}$ vanish, whereas at $\theta_0=\pi/2$, both the scalar condensate and $F_4^{I_1}$ vanish. The internal three-form potential gives $F_4^{I_2}=\dd C_3^{\rm int}$, with
\begin{equation}
C_3^{\rm int}=8(Q_+\om-Q_-\omt).\label{eq:Cinternal}
\end{equation}
This gauge potential is regular at both sphere-collapse loci in the region $r>r_p(u)$: $Q_+\sim\cos^4\xi$ where the first sphere collapses, and $Q_-\sim\sin^4\xi$ where the second sphere collapses. In Appendix~\ref{app:dielectric}, we give the corresponding argument for the vanishing of the flux through compact closed transverse four-cycles in the smooth exterior.

As $r\to\infty$, the components of $F_4^{I_1}$ and $F_4^{I_2}$ in an orthonormal frame of~\eqref{eq:11metric} vanish, while $F_4^{\rm FR}$ approaches the Freund--Rubin flux of $\AdS_4\times S^7$. Nevertheless, some components in the coordinate basis grow with $r$, reflecting the radial dependence of the coframe, including the factor $D^3/r^4\sim r^2$ in~\eqref{eq:vol4main}. Physical units are restored by $\dd s_{11,\mathrm{phys}}^2=L^2\dd s_{11}^2$ and $F_{4,\mathrm{phys}}=L^3F_4$, where $L$ is the $\AdS_4$ radius set to unity in Section~\ref{sec:sourcedata}.

Having examined the asymptotic region, we now turn to the singular radial endpoint of the four-dimensional solutions and its physical interpretation in eleven dimensions. The four-dimensional Ricci scalar is
\begin{equation}
R_4=-12\frac{r^4+r_p^4}{(r^2-r_p^2)^2}.\label{eq:Ricci}
\end{equation}
For $r_p(u)>0$, it diverges as $r\to r_p(u)^+$, where $|\mathcal Z|\to1$, signaling a curvature singularity in four dimensions.\footnote{The null dependence also contributes to curvature components such as $R_{\hat +\hat +}$, whose $\dot r_p$ dependence is given in~\eqref{eq:nullRicci} of Appendix~\ref{app:einstein}.} The eleven-dimensional uplift provides a way to understand the physical origin of this singularity in terms of brane sources. In the cases with vanishing boundary mass source, $\theta_0=0,\pi$, we show in the next subsection that the singular locus corresponds to an M2-brane charge distribution supported on a four-ball in the transverse space. For $0<\theta_0<\pi$, the corresponding solutions admit a dielectric M5-brane interpretation, which we discuss in Section~\ref{sec:dielectric}.

\subsection{Null-dependent M2 distribution on the Coulomb branch}\label{sec:source}

To make this interpretation explicit, we first focus on the case $\theta_0=0$. For a positive constant $r_p=r_0$ and $\Sigma=0$, the static solution describes a uniform M2-brane distribution on a solid four-ball~\cite{Cvetic:1999xx,Pope:2003jp}. We extend the brane-adapted coordinates of this static solution to the null-dependent case and use the eleven-dimensional four-form flux to reconstruct the M2 charge distribution and current.

For $\theta_0=0$ and arbitrary $r_p(u)>0$, the internal metric functions in~\eqref{eq:ZZ} simplify to
\begin{equation}
\Xi_+=\frac{P}{(r-r_p)^2}~,~ \Xi_-=\frac{P}{(r+r_p)^2},\qquad P(r,u,\xi)\equiv r^2+r_p(u)^2+2rr_p(u)\cos2\xi.\label{eq:P}
\end{equation}
This form allows us to rewrite the eleven-dimensional metric in coordinates adapted to the transverse M2-brane geometry $\mathbb R_X^4\times\mathbb R_{\Xt}^4$. We introduce two radial coordinates on this transverse geometry,
\begin{equation}
X\equiv 2\frac{r-r_p(u)}{\sqrt r}\cos\xi,\qquad
\Xt\equiv 2\frac{r+r_p(u)}{\sqrt r}\sin\xi.
\label{eq:XY}
\end{equation}
Here $\bX\in\mathbb R_X^4$ and $\bXt\in\mathbb R_{\Xt}^4$, with $X=|\bX|$ and $\Xt=|\bXt|$. At fixed $u$, the coordinate transformation gives
\begin{equation*}
(\dd X)^2+(\dd\Xt)^2
=\frac{P}{r^3}(\dd r)^2+\frac{4P}{r}(\dd\xi)^2.
\end{equation*}
Thus, the function $P$ naturally appears in the radial part of the flat eight-dimensional transverse metric.

Since $r_p$ depends on $u$, the transformation also introduces terms involving $\dd u$. It is convenient to incorporate these terms into the shifted one-forms
\begin{equation}
\mathcal D X=\dd X+\frac{\dot r_p X}{r-r_p}\dd u,
\qquad
\mathcal D\Xt=\dd\Xt-\frac{\dot r_p\Xt}{r+r_p}\dd u.
\label{eq:DXY}
\end{equation}
To express the eleven-dimensional metric in the standard warped M2-brane form, we define the warp function
\begin{equation}
\cH=\frac{r^3}{D^2P}.
\label{eq:harmonic}
\end{equation}
The full metric then takes the form
\begin{align}
\dd s_{11}^2
&=\cH^{-2/3}(-2\dd u\dd v+\dd y^2+H\dd u^2)\nonumber\\
&\quad+\cH^{1/3}\bigl[
(\mathcal D X)^2+X^2\dd\Omega_3^2
+(\mathcal D\Xt)^2+\Xt^2\dd\widetilde\Omega_3^2
\bigr].
\label{eq:branemetric}
\end{align}
This is a rewriting of the eleven-dimensional metric at $\theta_0=0$ in brane-adapted coordinates, with the null dependence encoded in the shifted one-forms. For constant $r_p$ and $\Sigma=0$, the wave profile vanishes, and the metric reduces to the standard distributed M2-brane solution~\cite{Duff:1990xz,Cvetic:1999xx}. We will show below that $\cH$, at each fixed $u$, is harmonic in the transverse space away from the M2 sources.

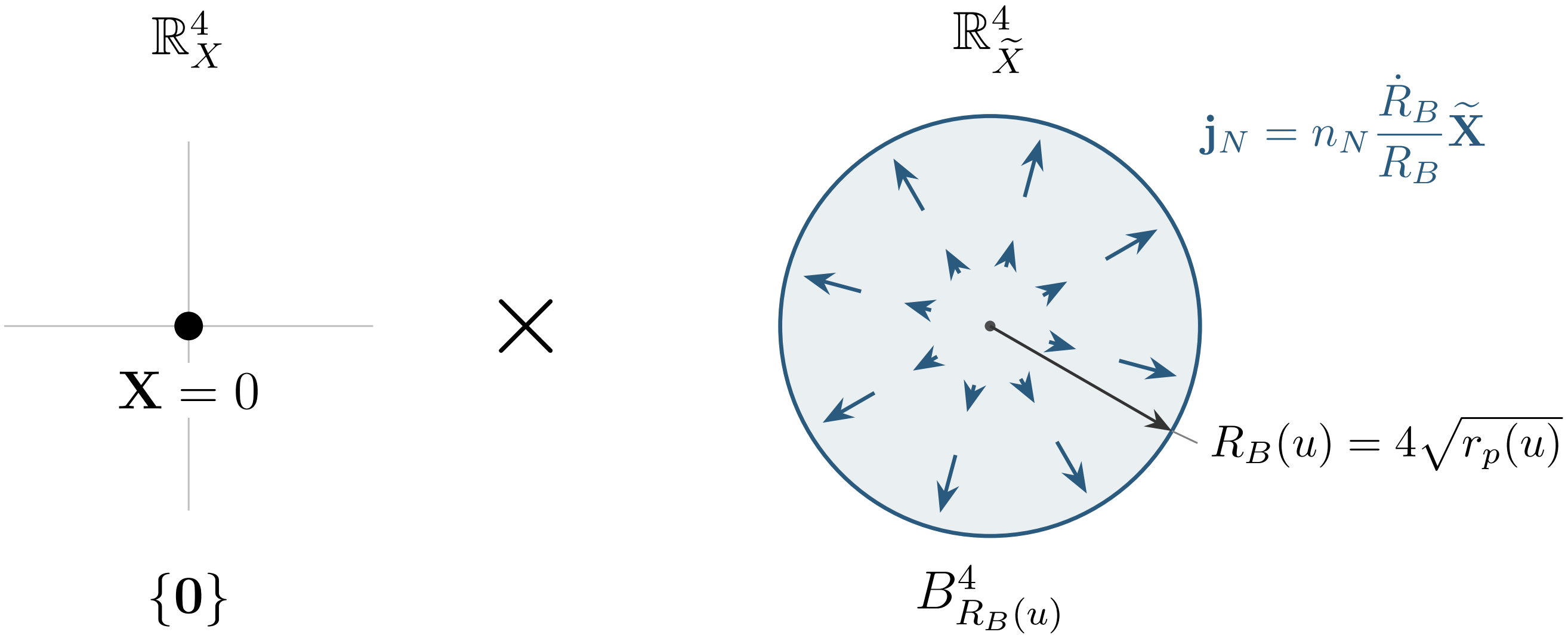
\begin{figure}[t]
\centering
\resizebox{0.97\linewidth}{!}{%
\begin{tikzpicture}[>=Stealth,font=\large]
\node at (0,2.25) {$\mathbb R_X^4$};
\node at (6.3,2.25) {$\mathbb R_{\Xt}^4$};
\draw[black!25,thin] (-1.45,0)--(1.45,0);
\draw[black!25,thin] (0,-1.45)--(0,1.45);
\fill (0,0) circle (3.2pt);
\node[below=8pt,fill=white,inner sep=2pt] at (0,0) {$\mathbf X=0$};
\node[font=\Huge] at (2.65,0) {$\times$};
\begin{scope}[shift={(6.3,0)}]
\filldraw[fill=charge!10,draw=charge,line width=0.9pt] (0,0) circle (1.65);
\foreach \a in {30,75,120,165,210,255,300,345}{
  \draw[->,charge,line width=0.85pt] (\a:0.48)--(\a:0.70);
  \draw[->,charge,line width=0.85pt] (\a:1.05)--(\a:1.52);
}
\fill[black!70] (0,0) circle (1.2pt);
\draw[->,black!80,line width=0.65pt] (0,0)--(-30:1.65);
\node[anchor=west,fill=white,inner sep=2pt,font=\normalsize] at (1.65,-0.92)
 {$R_B(u)=4\sqrt{r_p(u)}$};
\draw[black!50,thin] (-30:1.65)--(1.63,-0.92);
\end{scope}
\node at (0,-2.15) {$\{\mathbf 0\}$};
\node at (6.3,-2.15) {$B^4_{R_B(u)}$};
\node[anchor=west,font=\normalsize,text=charge] at (7.85,1.55)
 {$\displaystyle \mathbf j_N=n_N\frac{\dot R_B}{R_B}\bXt$};
\end{tikzpicture}%
}
\caption{M2 charge distribution for the source-free boundary condition at $\theta_0=0$ and $r_p(u)>0$. In the transverse space $\mathbb R_X^4\times\mathbb R_{\Xt}^4$, the branes are localized at $\bX=0$ and uniformly distributed over the solid four-ball $B^4_{R_B(u)}$, with $R_B(u)=4\sqrt{r_p(u)}$. The shaded disk is a two-dimensional section of this four-ball. The arrows show the outward radial current $\mathbf j_N=n_N(\dot R_B/R_B)\bXt$ for $\dot R_B>0$; they reverse when the radius decreases. The total M2 charge remains fixed as the radius varies.}
\label{fig:ballsupport}
\end{figure}

The brane-adapted coordinates also make the geometric meaning of the four-dimensional singular endpoint transparent. In the limit $r\to r_p(u)^+$,
\begin{equation}
X=0,\qquad
\Xt=R_B(u)\sin\xi,\qquad
R_B(u)=4\sqrt{r_p(u)}.
\label{eq:radius}
\end{equation}
At fixed $u$, this limiting locus is $\{\mathbf 0\}\times B^4_{R_B(u)}\subset\mathbb R_X^4\times\mathbb R_{\Xt}^4$, where $B^4_{R_B(u)}$ is the solid four-ball of radius $R_B(u)$ centered at $\bXt=0$, as illustrated in Figure~\ref{fig:ballsupport}. At $\theta_0=\pi$, the roles of the two transverse four-planes are exchanged. We now use the eleven-dimensional four-form flux to establish the M2 charge distribution on this locus and determine its radial current.

At $\theta_0=0$, $F_4^{I_2}$ vanishes, while the remaining contributions to $F_4$ in~\eqref{eq:fluxsum} both contain $\dd u$. Hence $F_4\wedge F_4=0$. Taking the eleven-dimensional Hodge dual gives
\begin{equation}
\star_{11}F_4=\dd\Psi\wedge\om\wedge\omt,\qquad
\Psi(r,u,\xi)=96s^4-64s^6
-256\frac{s^4c^4r\,r_p(u)}{P}.
\label{eq:Psi}
\end{equation}
In the exterior $r>r_p(u)$, this expression satisfies $\dd\star_{11}F_4=0$, since $\star_{11}F_4$ is expressed in terms of the exact one-form $\dd\Psi$ and the closed volume forms $\om$ and $\omt$. Thus, there are no local M2 charge sources in the smooth exterior. The nonvanishing electric charge must therefore be associated with an interior source locus, which we identify below by taking the limit $r\to r_p(u)^+$. The null dependence, including terms proportional to $\dot r_p$, is incorporated in $\dd\Psi$. The result is independent of the four-dimensional wave profile $H$, including its normalizable-wave coefficient $\Sigma(u)$.

In the asymptotic limit $r\to\infty$, the last term in $\Psi$ vanishes, leaving $\Psi_\infty(\xi)=96s^4-64s^6$, which ranges from zero to $32$ as $\xi$ varies from $0$ to $\pi/2$. The total electric M2 charge on the covering $S^7$ is
\begin{equation}
Q_{\rm M2}\equiv
\frac{L^6}{(2\pi\ell_p)^6}
\int_{S^7}\star_{11}F_4
=\frac{2L^6}{\pi^2\ell_p^6}
=kN.
\label{eq:totalflux}
\end{equation}
This charge is independent of $r_p(u)$.

To determine the charge distribution, we consider the electric flux through the angular region $0\leq\xi\leq\xi_0$ at fixed $r$ and $u$, given by $4\pi^4[\Psi(r,u,\xi_0)-\Psi(r,u,0)]$. Although this partial flux generally depends on $r$, its limit as $r\to r_p(u)^+$ determines the M2 charge enclosed within the corresponding four-ball of radius $\Xt_0=R_B(u)\sin\xi_0$. In this limit, we obtain
\begin{equation}
\lim_{r\to r_p(u)^+}\Psi(r,u,\xi)=32\sin^4\xi,
\qquad
\frac{Q_{\rm M2}(\Xt\leq\Xt_0)}{Q_{\rm M2}}
=\left(\frac{\Xt_0}{R_B}\right)^4.
\label{eq:cumulative}
\end{equation}
Since the volume of a four-ball scales as the fourth power of its radius, this result establishes a uniform M2 charge density over the source region at each fixed $u$.

To describe how this M2 charge distribution evolves as $R_B(u)$ varies, we now determine the associated radial current. For a regular, rotationally symmetric radial flow, charge conservation fixes the transverse velocity, as shown in Appendix~\ref{app:gauss},
\begin{equation}
\bv=\frac{\dot R_B}{R_B}\bXt=\frac{\dot r_p}{2r_p}\bXt.
\label{eq:velocity}
\end{equation}
Here $\bv=\dd\bXt/\dd u$ is the transverse velocity per unit null coordinate $u$. The corresponding M2 charge density and current are
\begin{equation}
n_N(\bX,\bXt;u)=\frac{2Q_{\rm M2}}{\pi^2R_B^4}\delta^{(4)}(\bX)\Theta(R_B-\Xt),\qquad \mathbf j_N=n_N\bv.
\label{eq:numberdensity}
\end{equation}
The radial current describes the expansion or contraction of the uniformly distributed charge as $R_B(u)$ varies. Including the terms proportional to $\delta(R_B-\Xt)$ from the moving boundary, the density and current obey
\begin{equation}
\partial_u n_N+\nabla_{\bXt}\cdot\mathbf j_N=0,\qquad \int\dd^4X\,\dd^4\Xt\,n_N=Q_{\rm M2}.
\label{eq:continuity}
\end{equation}
Here $\nabla_{\bXt}\cdot$ is the divergence in the flat transverse space $\mathbb R_{\Xt}^4$, and $\partial_u$ is taken at fixed Cartesian coordinates $(\bX,\bXt)$. The change in density compensates for the change in the four-volume, keeping the total M2 charge fixed.

The M2 charge distribution obtained from the four-form flux can also be checked directly against the warp function $\cH$ appearing in the eleven-dimensional metric. At fixed $u$, $\cH$ admits the Green-function representation of a continuous M2 distribution~\cite{Cvetic:1999xx},
\begin{equation}
\cH(\bX,\bXt;u)=\frac{128}{\pi^2R_B^4}\int_{|\bXt'|<R_B}\frac{\dd^4\Xt'}{[X^2+|\bXt-\bXt'|^2]^3}.
\label{eq:greenmain}
\end{equation}
Let $\Delta_8=\nabla_{\bX}^2+\nabla_{\bXt}^2$ denote the flat Laplacian on the eight-dimensional transverse space $\mathbb R_X^4\times\mathbb R_{\Xt}^4$. Applying it at fixed $u$ and using $\Delta_8|\mathbf R|^{-6}=-2\pi^4\delta^{(8)}(\mathbf R)$ gives
\begin{equation}
\Delta_8\cH=-\frac{256\pi^2}{R_B^4}\delta^{(4)}(\bX)\Theta(R_B-\Xt).
\label{eq:Poisson}
\end{equation}
Thus, $-\Delta_8\cH$ is proportional to the M2 charge density $n_N$ in~\eqref{eq:numberdensity}, independently confirming the uniform four-ball distribution obtained from the flux. The integral, its closed form, and its relation to the Pope--Warner coordinates are derived in Appendix~\ref{app:green}.

To relate the scalar condensate to the size of the M2 distribution, we define the charge-weighted average of a function $\mathfrak g$ at fixed $u$ by
\begin{equation}
\vev{\mathfrak g}_{\rm ball}=\frac1{Q_{\rm M2}}\int\dd^4X\,\dd^4\Xt\,n_N(\bX,\bXt;u)\mathfrak g(\bX,\bXt). \label{eq:ballaverage}
\end{equation}
The degree-two angular term in the large-distance expansion of $\cH$ depends on the difference between the second moments in the two transverse four-planes. On the $\theta_0=0$ branch the branes lie at $\bX=0$, so only the mean squared radius of the uniform four-ball contributes. Evaluating~\eqref{eq:ballaverage} gives
\begin{equation}
\vev{\Xt^2}_{\rm ball}=\frac23 R_B^2.\label{eq:moment}
\end{equation}
Using $\vev{\OO_{\cX}}=2r_p(u)$ and $R_B^2=16r_p(u)$ from~\eqref{eq:radius}, we obtain
\begin{equation}
\vev{\OO_{\cX}}=\frac{R_B^2}{8}=\frac{3}{16}\vev{\Xt^2}_{\rm ball}.\label{eq:condensatesize}
\end{equation}
The Green-function expansion thus relates the boundary scalar condensate to the second moment of the bulk M2 charge distribution.

\subsection{Fixing the wave coefficient from moving M2 sources}\label{sec:momentummatching}

The four-form flux determines the M2 charge distribution and its radial current independently of the wave coefficient $\Sigma(u)$. Assuming that the transverse motion of the M2-branes generates the entire gravitational wave, we determine $\Sigma^{\rm M2}(u)$ by matching the fields of the moving branes to the uplift. On the $\theta_0=0$, $r_p(u)>0$ branch, let $\mathbf{x}$ denote the point in the eight-dimensional transverse space at which the fields are evaluated. We label each source element by a fixed vector $\mathbf{q}$ in the unit four-ball $B^4_1$ and denote its position by $\mathbf{f}$. In Cartesian coordinates on $\mathbb R_X^4\times\mathbb R_{\Xt}^4$, we have
\begin{equation}\mathbf{x}=(\bX,\bXt),\qquad \mathbf{f}=(\mathbf 0,R_B(u)\mathbf{q}),\qquad |\mathbf{q}|<1.\label{eq:movingprofiles}\end{equation}
At fixed $\mathbf q$, the source velocity $\dot{\mathbf f}=(\mathbf 0,\dot R_B\mathbf q)$ reproduces the radial flow in~\eqref{eq:velocity}. Under the change of variables $\bXt'=R_B(u)\mathbf q$ in~\eqref{eq:greenmain}, the Jacobian $R_B^4$ cancels the factor $R_B^{-4}$ in the charge density, and the harmonic function becomes
\begin{equation}\cH=\frac{128}{\pi^2}\int_{B^4_1}\frac{\dd^4\mathbf{q}}{|\mathbf{x}-\mathbf{f}|^6}.\label{eq:Qmeasure}\end{equation}
Since the total M2 charge $Q_{\rm M2}$ is uniformly distributed over the comoving four-ball of volume $\pi^2/2$, each element carries a fixed charge $\dd N=(2Q_{\rm M2}/\pi^2)\dd^4\mathbf{q}$.

To determine the wave generated by these sources, we write the eleven-dimensional metric in the standard traveling-brane form~\cite{Sfetsos:2005bi},
\begin{equation}\dd s_{11}^2=\cH^{-2/3}\bigl[-2\dd u\dd v+\dd y^2+\mathsf K\dd u^2+2\mathsf A_i\dd \mathbf{x}^i\dd u\bigr]+\cH^{1/3}\dd\mathbf{x}^2,\label{eq:travelmetric}\end{equation}
where $i=1,\ldots,8$ labels Cartesian transverse coordinates and indices are contracted with $\delta_{ij}$. The moving M2 sources determine the vector coefficient $\mathsf A_i^{\rm M2}$ and the wave profile $\mathsf K_{\rm M2}$ through the same Green function that appears in~\eqref{eq:Qmeasure},
\begin{equation}\mathsf A_i^{\rm M2}=-\frac{128}{\pi^2}\int_{B^4_1}\frac{\dot{\mathbf{f}}_i\,\dd^4\mathbf{q}}{|\mathbf{x}-\mathbf{f}|^6},\qquad \mathsf K_{\rm M2}=\frac{128}{\pi^2}\int_{B^4_1}\frac{|\dot{\mathbf{f}}|^2\,\dd^4\mathbf{q}}{|\mathbf{x}-\mathbf{f}|^6}.\label{eq:travelprescription}\end{equation}
The weights $-\dot{\mathbf{f}}_i$ and $|\dot{\mathbf{f}}|^2$ follow from the M2 source action and a null rotation of the single-center solution, as derived in Appendix~\ref{app:momentummatching}. At fixed $\cH$ and $\mathsf A_i$, the $uu$-component of the Einstein equation allows us to add to $\mathsf K_{\rm M2}$ a function that is harmonic in the transverse coordinates away from the sources. This additional term represents an independent gravitational wave~\cite{Dabholkar:1995nc}. Setting it to zero selects the wave profile generated by the moving M2-branes. Matching the uplift to this profile then fixes $\Sigma(u)$.

Expanding $\mathcal D X$ and $\mathcal D \Xt$ in~\eqref{eq:branemetric} puts the uplifted metric in the form~\eqref{eq:travelmetric}. We denote the coefficients multiplying $2\cH^{-2/3}\dd u\,\dd \mathbf{x}^i$ and $\cH^{-2/3}\dd u^2$ by $\mathsf A_i^{\rm up}$ and $\mathsf K_{\rm up}$, respectively. In Cartesian transverse coordinates, the vector coefficients are
\begin{equation}
\mathsf A_{X^a}^{\rm up}=\cH\frac{\dot{r}_p X^a}{r-r_p}, \qquad \mathsf A_{\Xt^a}^{\rm up}=-\cH\frac{\dot{r}_p \Xt^a}{r+r_p}, \qquad a=1,\ldots,4. \label{eq:Aupmain}
\end{equation}

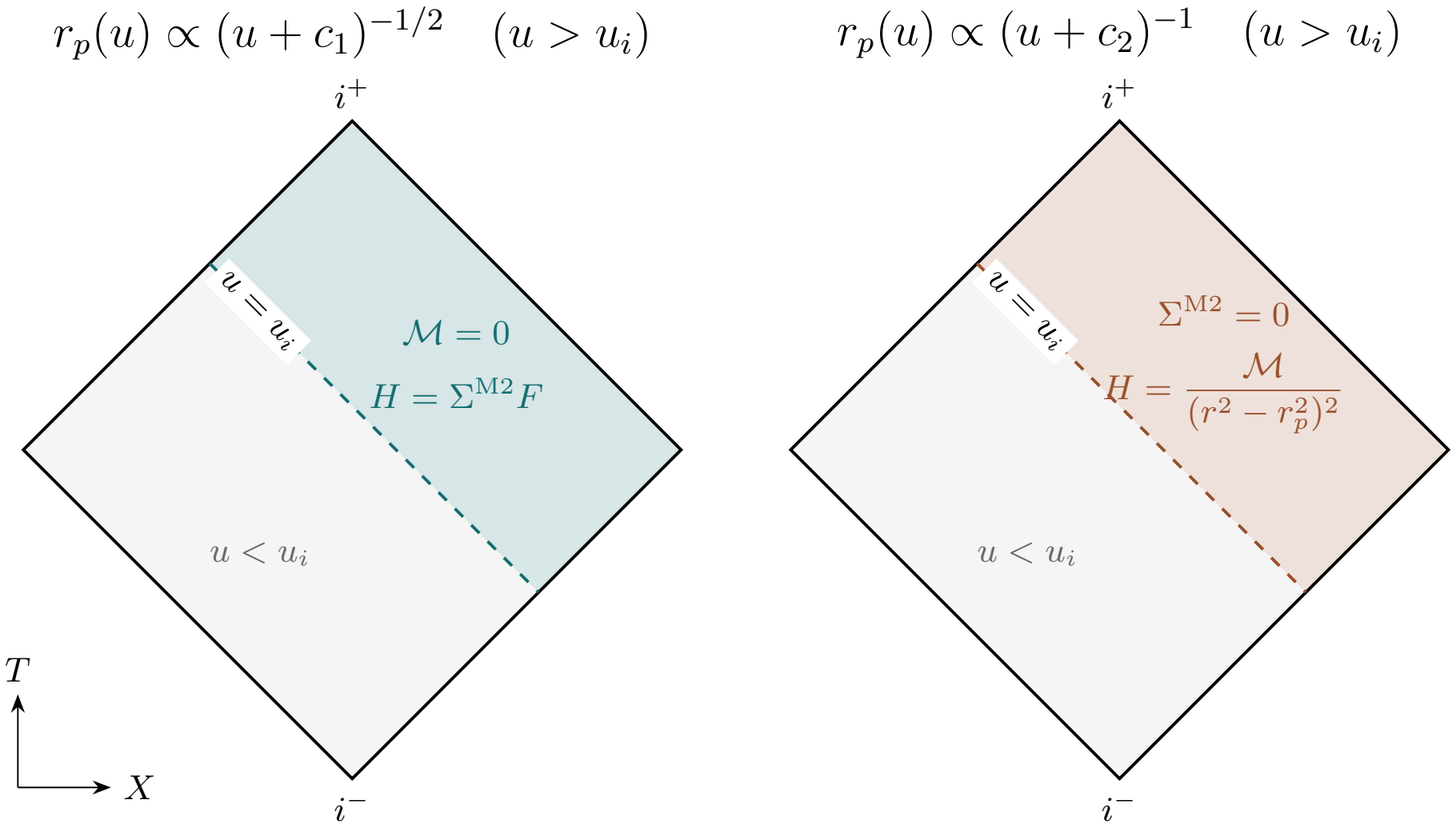
\begin{figure}[tbp]
\centering
\resizebox{0.672\linewidth}{!}{%
\begin{tikzpicture}[font=\small]
\definecolor{waveblue}{RGB}{19,109,112}
\definecolor{wavebrown}{RGB}{154,80,42}
\foreach \panelshift/\panelcolor/\profile/\vanishing/\surviving in {0/waveblue/{(u+c_1)^{-1/2}}/{\mathcal M=0}/{H=\Sigma^{\rm M2}F},7/wavebrown/{(u+c_2)^{-1}}/{\Sigma^{\rm M2}=0}/{H=\dfrac{\mathcal M}{(r^2-r_p^2)^2}}}{
\begin{scope}[xshift=\panelshift cm]
\node[font=\large] at (0,3.8) {$r_p(u)\propto\profile\quad (u>u_i)$};
\fill[black!4] (0,-3)--(3,0)--(0,3)--(-3,0)--cycle;
\fill[\panelcolor!17] (-1.3,1.7)--(0,3)--(3,0)--(1.7,-1.3)--cycle;
\draw[thick] (0,-3)--(3,0)--(0,3)--(-3,0)--cycle;
\draw[thick,dashed,\panelcolor] (-1.3,1.7)--(1.7,-1.3);
\node[rotate=-45,fill=white,inner sep=2pt] at (-0.86,1.26) {$u=u_i$};
\node[align=center,text=\panelcolor] at (0.95,0.78) {$\vanishing$\\[6pt]$\surviving$};
\node[text=black!60] at (-0.84,-0.95) {$u<u_i$};
\node[above] at (0,3) {$i^+$};
\node[below] at (0,-3) {$i^-$};
\end{scope}
}
\draw[-{Stealth}] (-3.05,-3.08)--++(0,0.85) node[above] {$T$};
\draw[-{Stealth}] (-3.05,-3.08)--++(0.85,0) node[right] {$X$};
\end{tikzpicture}%
}
\caption{Two illustrative examples of radial M2-brane motion on the $\theta_0=0$ Coulomb branch, shown on compactified $(t,x)$ slices of the boundary at fixed $y$. In each panel, the dashed line at $u=u_i$ marks the beginning of the shaded region $u>u_i$, where the indicated profile holds, with $u=(t+x)/\sqrt{2}$. The wave is generated entirely by the transverse motion of the branes, so $\Sigma=\Sigma^{\rm M2}$. For $r_p\propto(u+c_1)^{-1/2}$ (left), $\mathcal M$ vanishes and only the normalizable wave remains. In this case $\vev{T_{uu}}=-r_p/(u+c_1)^2<0$ throughout the shaded region, violating the local NEC. For $r_p\propto(u+c_2)^{-1}$ (right), $\Sigma^{\rm M2}$ vanishes and only the particular wave remains.}
\label{fig:null-wave-regions}
\end{figure}

To match the vector coefficients, we shift the null coordinate from $v_{\rm up}$ in the uplift to $v_{\rm M2}$ in the moving-M2 metric. In terms of the radial function $F(r;r_p(u))$ given in~\eqref{eq:Fclosed}, the shift is
\begin{equation}
v_{\rm up}=v_{\rm M2}+\Lambda_v,\qquad \Lambda_v=\dot r_p\left(\frac{r_p}{2(r^2-r_p^2)^2}-2F\right).\label{eq:vshiftmain}
\end{equation}
In the $v_{\rm M2}$ coordinate, the vector coefficients agree,
\begin{equation}\mathsf A_i^{\rm up}-\partial_i\Lambda_v=\mathsf A_i^{\rm M2}.\label{eq:Amatchmain}\end{equation}
Since $\Lambda_v$ vanishes at the asymptotic boundary, the shift reduces to the identity there and preserves the boundary metric. The transformed three-form potentials differ by the exact form in~\eqref{eq:movingC3gauge}, so their field strengths agree for every $\Sigma$. It remains to compare the wave profiles. In transforming $\mathsf K_{\rm up}$, we take the $u$ derivative of $\Lambda_v$ at fixed $\mathbf{x}=(\bX,\bXt)$, including the implicit $u$ dependence of $r$ and $\xi$. The calculation in Appendix~\ref{app:momentummatching} then gives
\begin{equation}
\mathsf K_{\rm up}-2\left.\partial_u\Lambda_v\right|_{\mathbf{x}}=\mathsf K_{\rm M2}+\left(\Sigma+4\ddot r_p-\frac{8\dot r_p^2}{r_p}\right)F.\label{eq:momentummatch}
\end{equation}
Matching the wave profiles throughout the exterior requires the coefficient of $F$ to vanish. Thus, on the $\theta_0=0$ branch with $r_p(u)>0$, the radial motion of the M2 sources selects the normalizable-wave coefficient
\begin{equation}\Sigma^{\rm M2}(u)=\frac{8\dot r_p^2}{r_p}-4\ddot r_p.\label{eq:C1M2}\end{equation}
Substituting this coefficient into~\eqref{eq:Hfull} gives the full four-dimensional wave profile for these sources,
\begin{equation}
H_{\rm M2}(r,u)=\frac{r_p\ddot r_p-3\dot r_p^2}{(r^2-r_p^2)^2}+\left(\frac{8\dot r_p^2}{r_p}-4\ddot r_p\right)F(r;r_p(u)).\label{eq:HM2profile}
\end{equation}
To illustrate the structure of the wave profile generated by the M2-brane motion, we consider two simple examples in which one of the two terms in~\eqref{eq:HM2profile} vanishes. As shown schematically in Figure~\ref{fig:null-wave-regions}, only the second term survives for $r_p\propto(u+c_1)^{-1/2}$, whereas only the first survives for $r_p\propto(u+c_2)^{-1}$.

On the source-free Coulomb branch, we can construct the source action for the moving M2 distribution by summing the individual M2 worldvolume actions. Appendix~\ref{app:momentummatching} gives the construction starting from~\eqref{eq:M2sourceaction}. Here we match the normalization of the source action to the M2 charge encoded in the bulk geometry. If $T_2$ is the tension of a single M2-brane, its action in our dimensionless coordinates has coefficient $T_2L^3$. Integrating the dual seven-form $\star_{11}F_4$ over the covering $S^7$ gives $Q_{\rm M2}=kN$ by~\eqref{eq:totalflux}. We then find
\begin{equation}
T_2L^3=\frac{\sqrt{Q_{\rm M2}}}{4\sqrt{2}\pi},\qquad \mathcal N_{\rm grav}\equiv\frac{L^2}{16\pi G_{S^7}^{(4)}}=\frac{Q_{\rm M2}^{3/2}}{12\sqrt{2}\pi}.\label{eq:stressnormalization}
\end{equation}
Here $G_{S^7}^{(4)}$ is the four-dimensional Newton constant obtained by reduction on the covering $S^7$. Each source element has transverse velocity $\dot{\mathbf{f}}=(\mathbf{0},\dot R_B\mathbf{q})$. Since the charge-weighted average of $|\mathbf{q}|^2$ over the unit four-ball is $2/3$, the transverse motion contributes
\begin{equation}
T_2L^3\int|\dot{\mathbf{f}}|^2\dd N=\frac{2}{3}T_2L^3 Q_{\rm M2}\dot R_B^2=2\mathcal N_{\rm grav}\dot R_B^2=8\mathcal N_{\rm grav}\frac{\dot r_p^2}{r_p}\label{eq:kineticmatch}
\end{equation}
to the $uu$-component of the stress tensor. Dividing by $\mathcal N_{\rm grav}$ gives the kinetic contribution in the normalization of the boundary stress tensor. The ABJM quotient divides both sides of~\eqref{eq:kineticmatch} by $k$.

For an effective description of this radial motion, we consider the action of a three-dimensional conformally coupled scalar $\varphi=R_B/4=\sqrt{r_p}$ on a boundary metric $g_{\alpha\beta}$,
\begin{equation}
S_{\rm eff}=-\frac{32}{2}\int\dd^3x\,\sqrt{-g}\left[g^{\alpha\beta}\partial_\alpha\varphi\,\partial_\beta\varphi+\frac18 R[g]\varphi^2\right].\label{eq:sizemodeaction}
\end{equation}
The kinetic normalization follows from $2\dot R_B^2=32\dot\varphi^2$, and $1/8$ is the conformal curvature coupling in three dimensions. Varying the action with respect to the metric and then evaluating the improved stress tensor~\cite{Callan:1970ze} on the flat boundary with $\varphi=\varphi(u)$ reproduces the holographic result in the renormalization scheme of Appendix~\ref{app:holo},
\begin{equation}
\vev{T_{uu}}_{\rm M2}=32\left[(\partial_u\varphi)^2-\frac18\partial_u^2(\varphi^2)\right]=\frac{8\dot r_p^2}{r_p}-4\ddot r_p=\Sigma^{\rm M2}.\label{eq:M2stress}
\end{equation}
The curvature coupling supplies the improvement term even on a flat boundary. The same collective field determines the scalar condensate through $\vev{\OO_{\cX}}=2\varphi^2$.

The improvement term $-4\ddot r_p$ in~\eqref{eq:M2stress} can outweigh the positive kinetic term locally, as in the left panel of Figure~\ref{fig:null-wave-regions}. To test the averaged null energy condition (ANEC), we integrate along a complete boundary null geodesic at fixed $v$ and $y$, with affine parameter $u$. Assume that $r_p(u)>0$ is smooth on the entire real line, that $\dot r_p\to0$ as $u\to\pm\infty$, and that the integrals converge. The improvement term then contributes only the vanishing endpoint term $-4[\dot r_p]_{-\infty}^{\infty}$. Using~\eqref{eq:kineticmatch}, we obtain
\begin{equation}
\begin{aligned}
\int_{-\infty}^{\infty}\dd u\,\vev{T_{uu}}_{\rm M2}
&=8\int_{-\infty}^{\infty}\dd u\,\frac{\dot r_p^2}{r_p}
=2\int_{-\infty}^{\infty}\dd u\,\dot R_B^2\\
&=\frac{T_2L^3}{\mathcal N_{\rm grav}}\int_{-\infty}^{\infty}\dd u\int_{B^4_1}|\dot{\mathbf f}|^2\,\dd N\geq0.
\end{aligned}
\label{eq:M2integratedstress}
\end{equation}
Thus the averaged null energy equals the integrated contribution of the transverse M2 kinetic terms in our normalization. For localized $\dot r_p$, the conserved energy per unit length along $y$ is $E/L_y=2^{-1/2}\int_{-\infty}^{\infty}\dd u\,\vev{T_{uu}}_{\rm M2}\geq0$.

The profiles in Figure~\ref{fig:null-wave-regions} are specified only on a portion of the null line. The local NEC violation in the left panel is therefore compatible with~\eqref{eq:M2integratedstress} for any smooth extension satisfying the above assumptions.

For the same M2 charge distribution and radial current, the bulk solution also admits an independent gravitational wave with coefficient $\Sigma^{\rm GW}(u)$. Its contributions to the wave profile $H$ and to the normalized boundary stress tensor component $\vev{T_{uu}}$ are $\Sigma^{\rm GW}(u)F(r;r_p(u))$ and $\Sigma^{\rm GW}(u)$, respectively. The full wave coefficient is therefore
\begin{equation}
\Sigma(u)=\Sigma^{\rm M2}(u)+\Sigma^{\rm GW}(u).\label{eq:Pi}
\end{equation}
For a static M2 distribution with $r_p=r_0>0$, both $\mathcal M$ and $\Sigma^{\rm M2}$ vanish, so $H(r,u)=\Sigma^{\rm GW}(u)F(r;r_0)$. For a moving distribution the radial profile $F(r;r_p(u))$ evolves with the brane radius, while the bulk equations leave $\Sigma^{\rm GW}(u)$ free. If we impose the ANEC on the total boundary stress tensor under the assumptions of~\eqref{eq:M2integratedstress}, then~\eqref{eq:Pi} gives the integral bound
\begin{equation*}
\int_{-\infty}^{\infty}\dd u\,\Sigma^{\rm GW}(u)\geq-8\int_{-\infty}^{\infty}\dd u\,\frac{\dot r_p^2}{r_p}.
\end{equation*}
This bound constrains the integrated wave contribution without fixing its sign at each $u$.

\subsection{Null deformation of the dielectric flow}\label{sec:dielectric}

\begin{figure}[tbp]
\centering
\begin{tikzpicture}[font=\normalsize,line cap=round,line join=round]
\definecolor{mfiveA}{RGB}{42,91,127}
\definecolor{mfiveB}{RGB}{157,90,48}
\draw[mfiveA!65,line width=0.75pt] (-3.16,1.02)--(-1.43,-0.16);
\draw[mfiveB!65,line width=0.75pt] (3.16,1.02)--(1.43,0.04);
\node[fill=white,inner sep=2pt,text=mfiveA,font=\large] at (-2.28,0.42) {$\times$};
\node[fill=white,inner sep=2pt,text=mfiveB,font=\large] at (2.28,0.54) {$\times$};
\foreach \xc/\col/\dirs/\all in {-4.1/mfiveA/{6,7,8}/{1,2,3;\,6,7,8},4.1/mfiveB/{9,10,11}/{1,2,3;\,9,10,11}} {
  \begin{scope}[shift={(\xc,1.3)}]
    \filldraw[fill=\col!7,draw=\col,line width=0.8pt] (0,0) circle (0.95);
    \draw[\col!65,densely dashed,line width=0.55pt]
      (-0.95,0) arc[start angle=180,end angle=0,x radius=0.95,y radius=0.29];
    \draw[\col!75,line width=0.55pt]
      (-0.95,0) arc[start angle=180,end angle=360,x radius=0.95,y radius=0.29];
    \draw[\col!50,line width=0.5pt] (0,0) ellipse[x radius=0.36,y radius=0.95];
    \node[fill=\col!7,inner sep=2pt,text=\col] at (0,0.36) {$S^3$};
    \node[text=\col] at (0,-1.2) {$\dirs$};
    \node[text=\col] at (0,1.36) {M5: $(\all)$};
  \end{scope}
}
\filldraw[fill=black!5,draw=black!65,line width=0.8pt]
  (-1.75,-0.65)--(0.95,-0.65)--(1.75,0.5)--(-0.95,0.5)--cycle;
\node[align=center,inner sep=0pt] at (0,-0.08) {M2\\[2pt]$1,2,3$};
\node at (0,-1.04) {Shared $\mathbb R^{1,2}_{123}$};
\end{tikzpicture}
\caption{The two M5-brane orientations in the static Pope--Warner flow. In the orthonormal frame of Ref.~\cite{Pope:2003jp}, both share the M2 directions $(123)$ and wrap the three-sphere along either $(678)$ or $(9\,10\,11)$. The diagram specifies only the worldvolume directions.}
\label{fig:dielectricM5}
\end{figure}
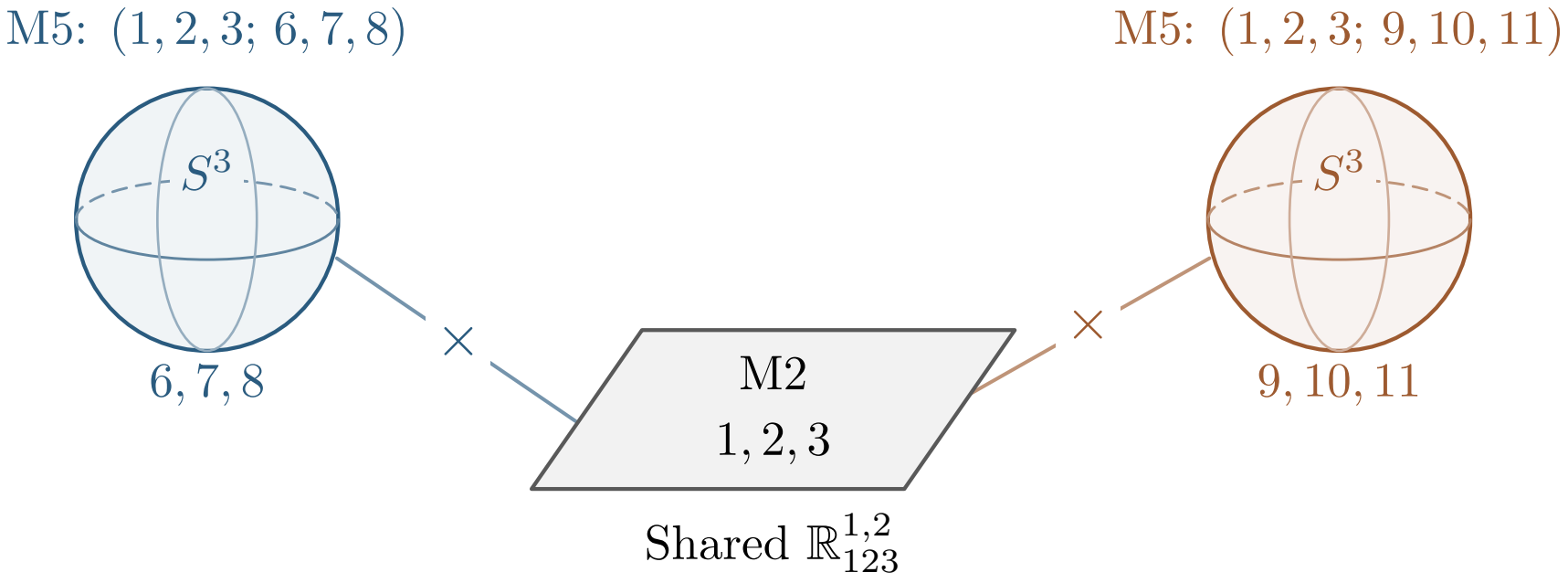

We now turn to the dielectric branch ($0<\theta_0<\pi$), characterized by a nonzero mass parameter $m(u)$ and internal four-form flux $F_4^{I_2}$. Let us first recall the M-brane interpretation of the static Pope--Warner flow~\cite{Pope:2003jp}, recovered for constant $r_p>0$ and $\Sigma=0$. In this limit $H$ vanishes. M5-branes carrying dissolved M2 charge extend along the original M2 worldvolume and wrap one of the two internal three-spheres~\cite{Bena:2000zb,Pope:2003jp}. The probe analysis of Bena and Warner~\cite{Bena:2004jw} supports this interpretation. Working in the type IIA picture, they found no-force configurations with vanishing effective potential for the two M5 orientations shown in Figure~\ref{fig:dielectricM5} in the limit of a small deformation angle and a large dissolved M2 charge.

The mass and the scalar condensate determine the radial scale of the flow. Combining~\eqref{eq:massnormalization} and~\eqref{eq:onepoints}, we obtain
\begin{equation}
r_p^2=m^2+\frac14\vev{\OO_{\cX}}^2.
\label{eq:dielectricScale}
\end{equation}
The phase $\theta_0$ fixes the ratio of the condensate to the mass. At fixed $\theta_0$ and $\xi$, the functions $\Xi_+$, $\Xi_-$ and $Q_\pm$ depend on $r$ and $u$ only through $\hat r_p=r_p(u)/r$, as follows from~\eqref{eq:lambda}, \eqref{eq:ZZ} and~\eqref{eq:Qdefs}. The exterior region ends at $r=r_p(u)$, where the four-dimensional Ricci scalar~\eqref{eq:Ricci} diverges.

At fixed $u$, the induced metric and magnetic four-form on the transverse slice coincide with those of the static flow at the same $r_p$. Since $Q_\pm$ depend on $\hat r_p$, they obey
\begin{equation}
\left(\partial_u+\frac{\dot r_p}{r_p}\,r\partial_r\right)Q_\pm=0.
\label{eq:dielectricScaling}
\end{equation}
This scaling relation alone does not determine the M5-brane trajectories. It does, however, fix the null component of $F_4^{I_2}$ through~\eqref{eq:Cinternal},
\begin{equation}
\begin{aligned} F_{4,\mathrm{null}}^{I_2} &=8\,\dd u\wedge\left(\partial_u Q_+\,\om-\partial_u Q_-\,\omt\right),\\
\partial_u Q_\pm &=-\frac{\dot r_p}{r_p}\,r\partial_r Q_\pm=\frac{4r\dot r_p}{r^2-r_p^2}\,\partial_\lambda Q_\pm .\end{aligned}\label{eq:dielectricNull}
\end{equation}
Here $\partial_u$ acts at fixed $r$ and $\xi$, and $\partial_\lambda$ at fixed $\xi$ and $\theta_0$. The variation of $r_p$ also contributes a term proportional to $\dot r_p\cos\theta_0$ to $F_4^{I_1}$ through~\eqref{eq:I1} and~\eqref{eq:starlambda}. The particular wave in~\eqref{eq:Hfull} depends on $\dot r_p$ and $\ddot r_p$. These expressions are exact for arbitrary smooth $r_p(u)>0$, while the coefficient $\Sigma(u)$ of the independent normalizable wave remains undetermined.

It is instructive to examine how the mass deformation and the scalar condensate of the boundary theory are encoded in the eleven-dimensional fields. Using~\eqref{eq:massnormalization}, \eqref{eq:FGscalar} and~\eqref{eq:onepoints}, we write the asymptotic expansion of the complex scalar as
\begin{equation*}
\mathcal Z=\mathcal X+i\mathcal Y=\frac{\vev{\OO_{\cX}}+2im(u)}{r}+\OO(r^{-3}).
\end{equation*}
Substituting this expansion into~\eqref{eq:ZZ} and~\eqref{eq:Qdefs} and using~\eqref{eq:dielectricNull}, we obtain
\begin{equation}
\begin{aligned}
\Xi_+&=1+\frac{2c^2\vev{\OO_{\cX}}}{r}+\OO(r^{-2}),\qquad \Xi_-=1-\frac{2s^2\vev{\OO_{\cX}}}{r}+\OO(r^{-2}),\\
Q_+&=\frac{4mc^4}{r}+\OO(r^{-2}),\qquad Q_-=\frac{4ms^4}{r}+\OO(r^{-2}),\\
F_{4,\mathrm{null}}^{I_2}&=\frac{32\dot m}{r}\,\dd u\wedge(c^4\om-s^4\omt)+\OO(r^{-2}).
\end{aligned}
\label{eq:asymptoticflux}
\end{equation}
Thus, at leading order, the scalar condensate $\vev{\OO_{\cX}}$ is encoded in the deformation of the internal geometry, while the mass parameter $m(u)$ is encoded in the internal three-form potential~\eqref{eq:Cinternal}. The null dependence of the mass further generates four-form flux proportional to $\dot m(u)$. In particular, for $\theta_0=\pi/2$, the scalar condensate $\vev{\OO_{\cX}}$ vanishes and the metric functions $\Xi_\pm$ receive no corrections at order $r^{-1}$, whereas the internal three-form potential and the associated null flux remain nonzero for a varying mass.

On the Coulomb branch, the electric flux allowed us to reconstruct the M2 charge distribution and its radial current. On the dielectric branch, the magnetic four-form is locally nonzero, yet its integral over every compact closed transverse four-cycle in the smooth exterior vanishes. As shown in Appendix~\ref{app:dielectric}, the transverse four-form is exact there, and the terms containing $\dd u$ drop out on each transverse slice. These flux integrals therefore cannot locate the M5 sources or determine their distribution. Establishing whether the M5 dynamics impose a condition on $\Sigma(u)$ requires a separate analysis of the singular locus at $r=r_p(u)$.

\section{Enhanced Symmetries and Null Infinity}\label{sec:enhancedsymmetries}

The Coulomb and dielectric branches share a special class of null profiles for which the number of preserved supercharges doubles. For $r_p(u)=c_0/(u-u_0)$ and $\Sigma(u)=0$, the null-dependent solution is locally equivalent to the static flow at the same scalar phase $\theta_0$. In Section~\ref{sec:reciprocalenhancement}, we explain how this equivalence accounts for the enhancement of both supersymmetry and spacetime symmetry. In particular, the induced conformal transformation on the boundary reveals how the three-dimensional Poincar\'e symmetry of the static flow is realized in the original null coordinates. In Section~\ref{sec:nullinfinity}, we examine the action of these spacetime symmetries on the null plane $u=u_0$ and show that they realize the global $\mathfrak{iso}(1,2)$ subalgebra of $\mathfrak{bms}_3$ at null infinity of the three-dimensional boundary spacetime.

\subsection{Supersymmetry enhancement and conformal symmetry}\label{sec:reciprocalenhancement}

As discussed in Section~\ref{sec:4d}, our solutions generically preserve eight real supercharges, independently of the scalar phase $\theta_0$. For $r_p(u)>0$, the Killing spinor equations derived in Appendix~\ref{app:maximal} admit additional solutions precisely when
\begin{equation}
\Sigma(u)=0,\qquad \ddot r_p-\frac{2\dot r_p^2}{r_p}=0.
\label{eq:enhancementcondition}
\end{equation}
The second condition admits two classes of solutions,
\begin{equation}
r_p(u)=r_0,\qquad r_p(u)=\frac{c_0}{u-u_0},
\label{eq:enhancedprofiles}
\end{equation}
where $r_0$ and $c_0$ are positive constants. For the inverse null profile, we work on the null half-space $u>u_0$. We henceforth set $u_0=0$ by a translation of $u$, so that the domain is $u>0$. In both cases, the number of preserved supercharges increases from eight to sixteen, or from six to twelve after the ABJM $\mathbb Z_k$ quotient for $k>2$. While the first solution describes one of the static flows studied by Pope and Warner~\cite{Pope:2003jp}, the second preserves the same number of supercharges despite its nontrivial null dependence and the presence of a nonvanishing wave profile $H$.

On the Coulomb branch with $\theta_0=0$, the enhancement condition has a direct interpretation in terms of the moving M2 sources of Section~\ref{sec:momentummatching}. The wave coefficient generated by their radial motion in~\eqref{eq:C1M2} can be written as
\begin{equation}
\Sigma^{\rm M2}=-4\left(\ddot r_p-\frac{2\dot r_p^2}{r_p}\right).
\label{eq:momentumSUSY}
\end{equation}
The combination of derivatives in~\eqref{eq:momentumSUSY} is precisely the one that appears in~\eqref{eq:enhancementcondition}. In the absence of an independent gravitational wave, $\Sigma=\Sigma^{\rm M2}$, so the boundary stress tensor component $\vev{T_{uu}}$ vanishes precisely when supersymmetry is enhanced. For a general solution, setting $\Sigma=0$ ensures a vanishing boundary stress tensor but leaves the differential condition on $r_p(u)$ to be imposed separately.

To understand the geometric origin of supersymmetry enhancement for the inverse null profile at arbitrary $\theta_0$, we start from the static Pope--Warner solution. Setting $r_p=r_0$ and $\Sigma=0$ in~\eqref{eq:mainfields} and~\eqref{eq:Hfull}, we obtain $H=0$. In coordinates $(R,U,V,\widetilde y)$, the solution takes the form
\begin{equation}
\begin{aligned}
\dd s_4^2&=\frac{\dd R^2}{R^2}+\frac{(R^2-r_0^2)^2}{R^2}\left(-2\dd U\dd V+\dd\widetilde y^2\right),\\
\mathcal Z&=e^{i\theta_0}\frac{2r_0R}{R^2+r_0^2}.
\end{aligned}
\label{eq:staticformap}
\end{equation}
Let $r_0=c_0/\ell>0$, where $\ell$ is a length scale. On the half-space $u>0$, we express the static coordinates in terms of $(r,u,v,y)$ as
\begin{equation}
\begin{aligned}
R&=\frac{u}{\ell}r,\qquad U=-\frac{\ell^2}{u},\qquad \widetilde y=\frac{\ell y}{u},\\
V&=v-\frac{y^2}{2u}-\frac{1}{2u(r^2-c_0^2/u^2)}.
\end{aligned}
\label{eq:reciprocalmap}
\end{equation}
Substituting~\eqref{eq:reciprocalmap} into~\eqref{eq:staticformap}, we find that the mixed $\dd r\,\dd u$ terms cancel and the metric and scalar field become
\begin{equation}
\begin{aligned}
\dd s_4^2&=\frac{\dd r^2}{r^2}+\frac{(r^2-c_0^2/u^2)^2}{r^2}\left(-2\dd u\dd v+\dd y^2\right)-\frac{c_0^2}{r^2u^4}\dd u^2,\\
\mathcal Z&=e^{i\theta_0}\frac{2c_0ru}{r^2u^2+c_0^2}.
\end{aligned}
\label{eq:inversenullmetric}
\end{equation}
Comparing with~\eqref{eq:mainfields} and~\eqref{eq:Hfull}, we recover the inverse null profile $r_p(u)=c_0/u$ with
\begin{equation}
\cM(u)=-\frac{c_0^2}{u^4},\qquad H(r,u)=\frac{\cM(u)}{(r^2-c_0^2/u^2)^2},\qquad \Sigma(u)=0.
\label{eq:inversenullwave}
\end{equation}
Thus, despite the nonvanishing wave profile $H$, the inverse null solution is locally diffeomorphic to the static Pope--Warner solution. The transformation~\eqref{eq:reciprocalmap} maps the exterior region $r>c_0/u$ onto the region $R>r_0$, $U<0$ of the static geometry. This equivalence extends to the eleven-dimensional metric and four-form flux and explains why the inverse null solution inherits both the supersymmetry and the three-dimensional Poincar\'e symmetry of the static flow.

At fixed $u>0$, the last term in $V$ vanishes as $r\to\infty$, and the bulk transformation~\eqref{eq:reciprocalmap} induces the boundary map
\begin{equation}
U=-\frac{\ell^2}{u},\qquad V=v-\frac{y^2}{2u},\qquad \widetilde y=\frac{\ell y}{u}.
\label{eq:boundaryconformalmap}
\end{equation}
The two flat boundary metrics are related by the conformal factor $\ell^2/u^2$,
\begin{equation}
-2\dd U\dd V+\dd\widetilde y^2=\frac{\ell^2}{u^2}\left(-2\dd u\dd v+\dd y^2\right).
\label{eq:boundaryconformalmetric}
\end{equation}
Thus, the Poincar\'e transformations in the coordinates $(U,V,\widetilde y)$ are realized as conformal transformations in the original boundary coordinates $(u,v,y)$.

For a generic null profile, the Killing vectors $P_v$, $P_y$ and $J_{vy}$ in~\eqref{eq:nullisometries} generate two translations and a null rotation. For $r_p(u)=c_0/u$ and $\Sigma=0$, three additional Killing vectors induce a dilatation and two special conformal transformations on the boundary,
\begin{equation}
\begin{aligned}
\mathcal D&=u\partial_u+v\partial_v+y\partial_y,\\
K_1&=u^2\partial_u+uy\partial_y+\frac{y^2}{2}\partial_v,\\
K_2&=2uy\partial_u+2vy\partial_v+(2uv+y^2)\partial_y.
\end{aligned}
\label{eq:additionalgenerators}
\end{equation}

Table~\ref{tab:poincaremap} expresses the six Poincar\'e generators of the static flow in the original boundary coordinates using~\eqref{eq:boundaryconformalmap}. In particular, a translation along $U$ becomes a special conformal transformation, while a boost in the $(U,V)$ plane becomes a dilatation. The commuting generators $\{P_v,J_{vy},K_1\}$ span the translation ideal, and $\{P_y,\mathcal D,K_2\}$ span the Lorentz subalgebra. Together they realize the embedding
\begin{equation*}
\mathfrak{iso}(1,2)=\mathfrak{so}(1,2)\ltimes\mathbb R^{1,2}\subset\mathfrak{so}(2,3).
\end{equation*}

\begin{table}[htbp]
\centering
\caption{Boundary generators in the static and inverse null coordinates. Each pair of columns gives the same vector fields in the two coordinate systems.}
\label{tab:poincaremap}
\small
\renewcommand{\arraystretch}{1.25}
\begin{tabular}{@{}cc@{\qquad\qquad}cc@{}}
\toprule
\multicolumn{2}{c}{Translations} & \multicolumn{2}{c}{Lorentz generators}\\
\cmidrule(lr){1-2}\cmidrule(lr){3-4}
$(U,V,\widetilde y)$ & $(u,v,y)$ & $(U,V,\widetilde y)$ & $(u,v,y)$\\
\midrule
$\partial_V$ & $P_v$ & $U\partial_{\widetilde y}+\widetilde y\partial_V$ & $-\ell P_y$\\
$\partial_{\widetilde y}$ & $J_{vy}/\ell$ & $-U\partial_U+V\partial_V$ & $\mathcal D$\\
$\partial_U$ & $K_1/\ell^2$ & $V\partial_{\widetilde y}+\widetilde y\partial_U$ & $K_2/(2\ell)$\\
\bottomrule
\end{tabular}
\end{table}

To see how these six transformations preserve the boundary data, we first restore the original flat metric in~\eqref{eq:boundaryconformalmetric} by a Weyl rescaling. Both the mass source and the scalar condensate have conformal weight one, so their static values $r_0\sin\theta_0$ and $2r_0\cos\theta_0$ acquire a common factor $\ell/u$. Using $\ell r_0=c_0$, we obtain
\begin{equation}
m(u)=\frac{c_0\sin\theta_0}{u},\qquad \vev{\OO_{\cX}}=\frac{2c_0\cos\theta_0}{u}.
\label{eq:conformalprofile}
\end{equation}
For a conformal Killing vector $\bm{\xi}$ satisfying $\mathcal L_{\bm{\xi}} g_{\alpha\beta}=2\sigma g_{\alpha\beta}$, the conditions for the mass profile and the scalar condensate to remain invariant are
\begin{equation}
\begin{aligned}
\bm{\xi}^\alpha\partial_\alpha m+\sigma m&=0,\\
\bm{\xi}^\alpha\partial_\alpha\vev{\OO_{\cX}}+\sigma\vev{\OO_{\cX}}&=0
\end{aligned}
\qquad\Longleftrightarrow\qquad \bm{\xi}^u=u\sigma.
\label{eq:profileinvariance}
\end{equation}
All six generators satisfy~\eqref{eq:profileinvariance}. For $\theta_0=0,\pi$, the mass vanishes and the condensate spontaneously breaks the conformal algebra of ABJM theory to $\mathfrak{iso}(1,2)$. For $0<\theta_0<\pi$, the mass profile explicitly breaks the conformal algebra to the same subalgebra, which also preserves the condensate. This realization is local on $u>0$. For example, a finite translation in $U$ need not preserve the patch $U<0$ covered by~\eqref{eq:boundaryconformalmap}.

For comparison, consider the spatial mass profile $m(x)\propto 1/x$ on $x>0$~\cite{Herzog:2019bom,Dulac:2026hry}. The Weyl rescaling that makes the mass constant gives an $\mathrm{AdS}_3$ metric in the spatial case and the flat metric~\eqref{eq:boundaryconformalmetric} in the null case. The two profiles thus preserve distinct six-dimensional subalgebras of $\mathfrak{so}(2,3)$, namely $\mathfrak{so}(2,2)$ and $\mathfrak{iso}(1,2)$, respectively. In the bulk, the $\mathrm{AdS}_3$ slicing of the spatial solutions has its counterpart in the Minkowski slicing of the static flow~\eqref{eq:staticformap}.

\subsection{Null infinity and the global \texorpdfstring{$\mathrm{BMS}_3$}{BMS3} subalgebra}\label{sec:nullinfinity}

\begin{figure}[htbp]
\centering
\begin{tikzpicture}[x=0.72cm,y=0.72cm,font=\small,>=Stealth]
\foreach \dx/\heading in {0/{Inverse null profile},8.6/{Static flow}}{
\begin{scope}[shift={(\dx,0)}]
\node at (0,3.9) {\textbf{\heading}};
\ifdim\dx pt=0pt
\fill[blue!10] (-1.5,1.5)--(0,3)--(3,0)--(1.5,-1.5)--cycle;
\else
\fill[blue!10] (-3,0)--(-1.5,1.5)--(1.5,-1.5)--(0,-3)--cycle;
\fi
\draw[blue!55!black,thick] (-3,0)--(0,3)--(3,0)--(0,-3)--cycle;
\node[above] at (0,3) {$i^+$};
\node[below] at (0,-3) {$i^-$};
\node[left] at (-3,0) {$i^0$};
\node[right] at (3,0) {$i^0$};
\end{scope}}
\draw[blue,ultra thick] (-1.5,1.5)--(1.5,-1.5) node[midway,sloped,fill=white,inner sep=1.5pt] {$u=0$};
\node at (.83,.83) {$u>0$};
\node at (-.83,-.83) {$u<0$};
\begin{scope}[shift={(8.6,0)}]
\draw[blue!55!black,dashed] (-1.5,1.5)--(1.5,-1.5) node[midway,sloped,fill=white,inner sep=1.5pt] {$U=0$};
\draw[blue,ultra thick] (-3,0)--(0,-3) node[midway,sloped,below=1pt] {$\mathcal I^-\ (U\to-\infty)$};
\node at (-.83,-.83) {$U<0$};
\node at (.83,.83) {$U>0$};
\end{scope}
\draw[->,blue,thick] (2.6,1.3)--(6,1.3) node[midway,above] {$U=-\ell^2/u$};
\node at (4.3,.88) {$V=v$};
\end{tikzpicture}
\caption{Penrose diagrams of the boundary slices $y=0$ and $\widetilde y=0$. The map~\eqref{eq:boundaryconformalmap} relates the shaded regions. The heavy lines mark the generator of the plane $u=0$ on the left and its image on past null infinity in the static frame on the right.}
\label{fig:inverseboundary}
\end{figure}
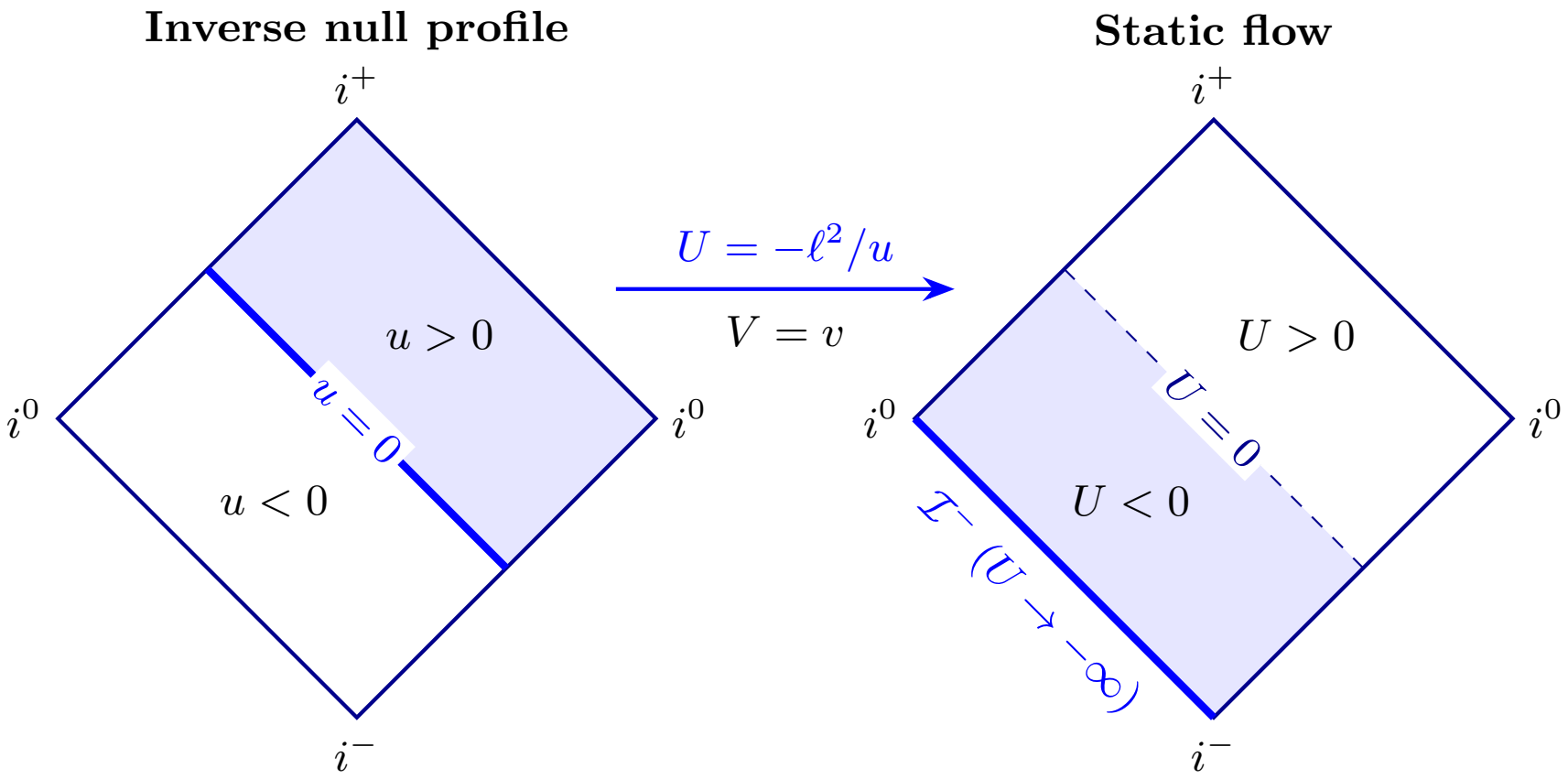

The inverse null profile diverges at $u=0$. To understand the geometric meaning of this plane, consider the flat boundary metric of the static flow in~\eqref{eq:boundaryconformalmetric}. Multiplication by $(u/\ell)^2$ gives a metric that extends smoothly to $u=0$. At fixed $v$ and $y$, the map~\eqref{eq:boundaryconformalmap} gives
\begin{equation}
U\to-\infty,\qquad \frac{\widetilde y}{U}=-\frac{y}{\ell},\qquad V-\frac{\widetilde y^2}{2U}=v \qquad (u\to0^+).
\label{eq:nullinfinitymap}
\end{equation}
Thus $u=0$ represents a patch of past null infinity $\mathcal I^-$ of the three-dimensional Minkowski spacetime in the static frame. The coordinate $y$ labels null directions and $v$ parametrizes the generators of $\mathcal I^-$. Figure~\ref{fig:inverseboundary} illustrates this correspondence for $y=0$. A similar conformal map between a null plane and null infinity appears in conformal collider physics~\cite{Hofman:2008ar}.

The six boundary generators in Table~\ref{tab:poincaremap} are tangent to $u=0$. Their restrictions to this plane are
\begin{equation}
\begin{aligned}
P_v&=\partial_v,\qquad J_{vy}=y\partial_v,\qquad K_1=\tfrac12 y^2\partial_v,\\
P_y&=\partial_y,\qquad \mathcal D=y\partial_y+v\partial_v,\qquad K_2=y^2\partial_y+2yv\partial_v.
\end{aligned}
\label{eq:nullplanegenerators}
\end{equation}
With coefficients $a_0,a_1,a_2$ for the first row and $b_0,b_1,b_2$ for the second, their general linear combination is
\begin{equation}
\begin{aligned}
\left.\bm{\xi}\right|_{u=0}&=Y(y)\partial_y+\bigl[T(y)+vY'(y)\bigr]\partial_v,\\
T(y)&=a_0+a_1y+\tfrac12 a_2y^2,\qquad Y(y)=b_0+b_1y+b_2y^2.
\end{aligned}
\label{eq:globalbms}
\end{equation}
These vector fields generate the global $\mathfrak{iso}(1,2)$ subalgebra of the three-dimensional Bondi--Metzner--Sachs algebra $\mathfrak{bms}_3$ in a planar chart~\cite{Barnich:2006av}. The translations of the static frame act along the null generators through $T$, while the Lorentz transformations act on the space of null directions through $Y$.

The intrinsic geometry of the null plane admits a larger symmetry. The degenerate metric $h=\dd y^2$ and the null generator $\partial_v$ define a Carroll structure~\cite{Hartong:2015usd}. For arbitrary smooth functions $Y$ and $T$ in this chart, the vector field in the first line of~\eqref{eq:globalbms} satisfies
\begin{equation}
\mathcal L_{\bm{\xi}}h=2Y'h,\qquad \mathcal L_{\bm{\xi}}\partial_v=-Y'\partial_v.
\label{eq:nullcarroll}
\end{equation}
These conformal Carroll transformations give the local realization of the infinite-dimensional $\mathfrak{bms}_3$ algebra.

Which of these vector fields extend off the null plane to conformal Killing vectors of the three-dimensional boundary? We impose the first line of~\eqref{eq:globalbms} as boundary data with unrestricted $Y$ and $T$, and solve
\begin{equation}
\partial_\alpha\bm{\xi}_\beta+\partial_\beta\bm{\xi}_\alpha=2\sigma g_{\alpha\beta},\qquad g_{\alpha\beta}\dd x^\alpha\dd x^\beta=-2\dd u\dd v+\dd y^2.
\label{eq:boundarycke}
\end{equation}
The $uu$ and $uy$ components give $\partial_u\bm{\xi}^v=0$ and $\partial_u\bm{\xi}^y=\partial_y\bm{\xi}^v$. The $yy$ and $uv$ components then fix $\sigma=\partial_y\bm{\xi}^y$ and $\partial_u\bm{\xi}^u=2\sigma-\partial_v\bm{\xi}^v$. Integrating from $u=0$, we find
\begin{equation}
\begin{aligned}
\bm{\xi}^v&=T+vY',\qquad \bm{\xi}^y=Y+u(T'+vY''),\\
\bm{\xi}^u&=u\sigma,\qquad \sigma=Y'+u(T''+vY''').
\end{aligned}
\label{eq:carrollextension}
\end{equation}
The $vv$ component requires $\partial_v\bm{\xi}^u=u^2Y'''=0$. With $Y'''=0$, the $vy$ component reduces to $\partial_y\bm{\xi}^u-\partial_v\bm{\xi}^y=u^2T'''=0$. Hence a smooth conformal extension exists precisely when
\begin{equation}
Y'''(y)=T'''(y)=0.
\label{eq:globalbmscondition}
\end{equation}
This recovers exactly the polynomials in~\eqref{eq:globalbms}. Moreover, the relation $\bm{\xi}^u=u\sigma$ in~\eqref{eq:carrollextension} is precisely the condition~\eqref{eq:profileinvariance} for preserving the inverse null mass and condensate profiles. Thus the six symmetries inherited from the static flow exhaust the conformal Carroll transformations that extend to conformal Killing vectors of the flat boundary. This restriction follows from the boundary metric alone and persists even if we allow $r_p(u)$ and $\Sigma(u)$ to vary among solutions.

\section{Conclusion}\label{sec:discussion}

We have constructed exact supersymmetric solutions of four-dimensional maximal gauged supergravity and their eleven-dimensional uplifts for null-dependent mass deformations of ABJM theory. On the nontrivial scalar branch, the solutions are exact for any smooth $r_p(u)>0$ and $\Sigma(u)$, without a derivative expansion. At fixed scalar phase $\theta_0$, $r_p(u)$ determines both the mass source $m=r_p\sin\theta_0$ and the scalar condensate $\vev{\OO_{\cX}}=2r_p\cos\theta_0$. The mass therefore has a fixed sign or vanishes identically. The normalizable wave coefficient $\Sigma(u)$ gives $\vev{T_{uu}}=\Sigma(u)$ in our conventions. The particular wave induced by the varying scalar falls off too rapidly to contribute to the boundary stress tensor. The holographic one-point functions satisfy the trace and diffeomorphism Ward identities.

The eleven-dimensional uplift reveals how brane dynamics can fix the wave coefficient left free by the bulk equations. On the Coulomb branch, the M2 charge is uniformly distributed over a four-ball of radius $R_B=4\sqrt{r_p}$. We reconstructed the conserved radial current and matched the uplift to the fields of moving M2-branes~\cite{Sfetsos:2005bi,Dabholkar:1995nc}. When their transverse motion generates the entire wave, this matching fixes $\Sigma=\Sigma^{\rm M2}$ as in~\eqref{eq:C1M2}. In our renormalization scheme the resulting stress tensor takes the improved form of a conformally coupled scalar describing the collective size of the distribution. For smooth positive profiles with $\dot r_p$ vanishing at both ends of a complete null line, the improvement term integrates to zero. The averaged null energy, when finite, is then entirely due to the transverse motion of the M2-branes.

For nonzero mass, the uplift describes a null deformation of the Pope--Warner dielectric flow~\cite{Pope:2003jp,Bena:2004jw}. At each $u$ the transverse fields retain the static profiles with scale $r_p(u)$. The leading internal three-form potential encodes $m(u)$, and the leading null component of the corresponding four-form flux encodes $\dot m(u)$. An open question is whether the dynamics of M5-branes carrying dissolved M2 charge can determine the normalizable wave coefficient on this branch. Extending the static probe analysis of Ref.~\cite{Bena:2004jw} to the null-dependent geometry would require treating the motion of the wrapped M5-branes and their worldvolume three-form in the vicinity of the singular locus $r=r_p(u)$.

On both branches, generic solutions preserve eight real supercharges for $k=1,2$ and six for $k>2$. For $r_p>0$ these numbers double precisely when $\Sigma=0$ and $r_p$ is constant or has the inverse null profile $c_0/(u-u_0)$ on the patch $u>u_0$. On the Coulomb branch, these are also the only profiles with a vanishing boundary stress tensor when the M2 motion generates the entire wave. After a translation sets $u_0=0$, the coordinate transformation~\eqref{eq:reciprocalmap} relates the inverse null solution, including its nonzero particular wave, to the static flow at the same scalar phase. This local equivalence explains the enhancement and the survival of the three-dimensional Poincar\'e algebra.

The same transformation identifies $u=0$ with a patch of past null infinity of the three-dimensional boundary spacetime in the static frame. Its intrinsic conformal Carroll symmetry is infinite-dimensional. Requiring a smooth conformal extension to the flat three-dimensional boundary selects the global $\mathfrak{iso}(1,2)$ subalgebra of $\mathfrak{bms}_3$. The extended generators automatically preserve the inverse null profiles of the mass and condensate. This gives a geometric connection to flat-space holography within an asymptotically $\mathrm{AdS}_4$ bulk. Whether the remaining Carroll transformations admit conserved charges intrinsic to the null plane requires a separate analysis of boundary conditions and fluxes at $u=0$.

Two-point functions in these backgrounds could probe propagation through varying mass profiles and allow a comparison with holographic models of null cosmologies~\cite{Das:2006pw}. On the Coulomb branch, one could test the quantum null energy condition~\cite{Koeller:2015qmn} by comparing the null component of the boundary stress tensor with the second variation of holographic entanglement entropy~\cite{Hubeny:2007xt} under null deformations of the entangling surface. The construction could also be extended to other theories with supersymmetric mass deformations and known gravity duals, such as $\mathcal N=4$ SYM theory.\footnote{S.~Hyun, K.~Kim and T.~Song, ``Holographic null mass deformations of $\mathcal N=4$ SYM,'' work in progress.}


\section*{Acknowledgment}


We thank the participants of the Focus Program [APCTP-2026-T04] held at APCTP, Pohang, Korea, for fruitful discussions. We are members of the Korea Research Network for Theoretical Physics and thank the other members for constructive discussions.

\appendix

\section{Supersymmetry and field equations}\label{app:bps}

We first derive the null BPS equations in the $\cN=1$ language used in~\cite{Gauntlett:2018vhk,Arav:2018njv}, then evaluate the full $\cN=8$ variations and the remaining bosonic equations.

\subsection{BPS equations in \texorpdfstring{$\cN=1$}{N=1} supergravity}\label{app:n1bps}

With the gauge fields set to zero, this metric--scalar sector can be written in the language of $D=4$, $\cN=1$ supergravity coupled to one chiral multiplet~\cite{Gauntlett:2018vhk,Arav:2018njv}. Denoting the K\"ahler potential by $\cK$ and the scalar potential by $\mathcal V$, we write the bosonic action as
\begin{equation}
S=\int\dd^4x\sqrt{-g}\left[R-G\,\partial_\mu \mathcal{Z}\partial^\mu\bar{\mathcal{Z}}-\mathcal V\right], \qquad G=2\partial_\mathcal{Z}\partial_{\bar{\mathcal{Z}}}\cK. \label{eq:n1action}
\end{equation}
For this truncation, the K\"ahler potential, holomorphic superpotential and scalar kinetic metric are
\begin{equation}
\cK=-\log[8(1-\mathcal{Z}\bar{\mathcal{Z}})],\qquad W=4\sqrt2,\qquad G =2\partial_\mathcal{Z}\partial_{\bar{\mathcal{Z}}}\cK=\frac{2}{(1-\mathcal{Z}\bar{\mathcal{Z}})^2}.\label{eq:KW}
\end{equation}
The real superpotential $\cW$ associated with $W$ determines the scalar potential through
\begin{equation}
\cW=-e^{\cK/2}|W|,\qquad \mathcal V=4G^{-1}\partial_\mathcal{Z}\cW\partial_{\bar{\mathcal{Z}}}\cW-\frac32\cW^2. \label{eq:n1potential}
\end{equation}
For the functions~\eqref{eq:KW}, this gives
\begin{equation}
\cW=-\frac2{\sqrt{1-|\mathcal{Z}|^2}},\qquad \mathcal V=-\frac{2(3-|\mathcal{Z}|^2)}{1-|\mathcal{Z}|^2}. \label{eq:n1functions}
\end{equation}
Substitution into~\eqref{eq:n1action} reproduces the action~\eqref{eq:action}. The same real superpotential fixes the scalar counterterm used in Appendix~\ref{app:holo}.

Write the four-component Majorana parameter as $\widehat\epsilon=(\epsilon,\widetilde\epsilon)^T$, with $\widetilde\epsilon= i\sigma^2\epsilon^*$. In an orthonormal Cartesian frame we take $\sigma^{\hat a}=(1,\vec\sigma)$ and $\bar\sigma^{\hat a}=(-1,\vec\sigma)$, and use their light-cone combinations for~\eqref{eq:frame}. Our covariant derivative and K\"ahler connection are
\begin{align}
\nabla_\mu\epsilon&=\left(\partial_\mu+\frac14\omega_{\mu\hat a\hat b} \sigma^{[\hat a}\bar\sigma^{\hat b]}\right)\epsilon, \\
\cA_\mu&=\frac{i}{6}\left((\partial_\mathcal{Z}\cK)\partial_\mu \mathcal{Z}-(\partial_{\bar{\mathcal{Z}}}\cK)\partial_\mu\bar{\mathcal{Z}}\right). \label{eq:kahlerconnection}
\end{align}
We use the K\"ahler-covariant derivatives $D_\mathcal{Z}W=(\partial_\mathcal{Z}+\partial_\mathcal{Z}\cK)W$ and $D_{\bar{\mathcal{Z}}}\bar W=(\partial_{\bar{\mathcal{Z}}}+\partial_{\bar{\mathcal{Z}}}\cK)\bar W$. Setting the spin-$\tfrac12$ and gravitino variations to zero gives, respectively,
\begin{align}
0&=\sigma^\mu\partial_\mu \mathcal{Z}\,\widetilde\epsilon -e^{\cK/2}G^{-1}D_{\bar{\mathcal{Z}}}\bar W\,\epsilon,\label{eq:n1chi}\\
0&=\left(\nabla_\mu-\frac{3 i}{2}\cA_\mu\right)\epsilon +\frac14e^{\cK/2}W\sigma_\mu\widetilde\epsilon .\label{eq:n1psi}
\end{align}
The complex-conjugate equations must also hold. These conventions agree with the $\cN=1$ formulation of~\cite{Gauntlett:2018vhk,Arav:2018njv}. For the functions~\eqref{eq:KW}, the scalar-dependent factors needed below are
\begin{equation}
e^{\cK/2}G^{-1}D_{\bar{\mathcal{Z}}}\bar W=\mathcal{Z}\sqrt{1-|\mathcal{Z}|^2},\qquad \frac12 e^{\cK/2}W=\frac{1}{\sqrt{1-|\mathcal{Z}|^2}}.\label{eq:shifts}
\end{equation}
Even for constant $W$, the K\"ahler-covariant derivative $D_{\bar{\mathcal Z}}\bar W$ contributes through $\partial_{\bar{\mathcal Z}}\cK$.

For the coframe~\eqref{eq:frame}, Cartan's first structure equation gives the independent spin connection one-forms with raised Lorentz indices,
\begin{equation}
\begin{aligned}
\omega^{\hat +\hat -}&=-e^{-A}\dot A\,e^{\hat +},\qquad \omega^{\hat +\hat r}=\frac{A'}{\Nlapse{}}e^{\hat +},\qquad \omega^{\hat -\hat y}=e^{-A}\dot V\,e^{\hat y},\\
\omega^{\hat -\hat r}&=-\frac{H'}{2\Nlapse{}}e^{\hat +}+\frac{A'}{\Nlapse{}}e^{\hat -}+e^{-A}\frac{\dot{\Nlapse{}}}{\Nlapse{}}e^{\hat r},\qquad \omega^{\hat y\hat r}=\frac{V'}{\Nlapse{}}e^{\hat y}.
\end{aligned}
\label{eq:generalspinconn}
\end{equation}
Lowering a null index exchanges the two directions with a minus sign. In particular,
\begin{equation}
\begin{aligned} \sigma_u&=-e^A\sigma^{\hat -}+\tfrac12He^A\sigma^{\hat +},& \sigma_v&=-e^A\sigma^{\hat +},\\
\sigma_y&=e^V\sigma^{\hat y},&\sigma_r&=\Nlapse{}\sigma^{\hat r}. \end{aligned}
\end{equation}

We use the radial projection of the Poincar\'e-invariant scalar flow, allowing a real phase $\eta_{\rm p}$, together with the null projection:
\begin{equation}
\sigma^{\hat +}\widetilde\epsilon=0,\qquad \sigma^{\hat r}\widetilde\epsilon=-e^{ i\eta_{\rm p}}\epsilon .\label{eq:n1project}
\end{equation}
We first construct spinors invariant under translations in $v$ and $y$. In Appendix~\ref{app:maximal} we count the Killing spinors without this restriction. Using~\eqref{eq:n1project} and its complex conjugate, we obtain the following independent component equations:
\begin{align}
&e^{i\eta_{\rm p}}\Nlapse{}^{-1}\mathcal{Z}'+e^{\cK/2}G^{-1}D_{\bar{\mathcal{Z}}}\bar W=0,\label{eq:n1redchi}\\
&\Nlapse{}^{-1}A'=\Nlapse{}^{-1}V'=\tfrac12e^{\cK/2}We^{i\eta_{\rm p}},\label{eq:n1redwarp}\\
&\partial_v\epsilon=\partial_y\epsilon=0,\qquad \left(\partial_u-\tfrac12\dot A-\tfrac{3 i}{2}\cA_u\right)\epsilon=0,\label{eq:n1redu}\\
&\left(\partial_r-\tfrac12A'-\tfrac{3 i}{2}\cA_r\right)\epsilon=0 .\label{eq:n1redr}
\end{align}
In the $u$ equation the $H'$ and $HA'$ terms multiply $\sigma^{\hat +}\bar\sigma^{\hat r}\epsilon$, which vanishes by the null projection. The $\dot V$ and $\dot \Nlapse{}$ terms are removed in the same way.

Since $W$ is real and nonzero, the reality condition on~\eqref{eq:n1redwarp} fixes $e^{i\eta_{\rm p}}=\varsigma=\pm1$. In terms of $\mathcal{Z}=\rho e^{i\theta}$, the K\"ahler connection takes the form
\begin{equation}
\cA_\mu=-\frac{\rho^2}{3(1-\rho^2)}\partial_\mu\theta.
\end{equation}
The imaginary part of~\eqref{eq:n1redchi} gives $\theta'=0$, so $\cA_r=0$ and $\epsilon=e^{A/2}\eta(u)$. The remaining equation for $\eta(u)$ is
\begin{equation}
\left(\partial_u+\frac{ i}{2}\frac{\rho^2}{1-\rho^2}\dot\theta\right)\eta(u)=0.
\end{equation}
Taking its radial derivative yields
\begin{equation}
\partial_r\!\left(\frac{\rho^2}{1-\rho^2}\right)\dot\theta\,\eta=0.
\end{equation}
On a nontrivial flow the radial coefficient is nonzero, proving $\dot\theta=0$.

The radial equations leave $V-A=\zeta_A(u)$ as a function of $u$. The flat boundary metric of Section~\ref{sec:4d} fixes $\zeta_A=0$, so $V=A$.

With the outward radial orientation of the main text, we set $\varsigma=+1$ and $\Nlapse{}=1/r$. For $r_p(u)>0$, integrating the radial equations subject to $e^A/r\to1$ as $r\to\infty$ gives
\begin{equation}
\rho=\sech\zeta_r,\qquad e^A=2r_p(u)\sinh\zeta_r,\qquad \zeta_r=\log\frac{r}{r_p(u)}.
\end{equation}
This reproduces~\eqref{eq:flow} for arbitrary smooth $r_p(u)>0$.

\paragraph*{\textbf{Relation to the Klemm--Zorzan classification.}}
With the vector field strengths set to zero, the model of Klemm and Zorzan~\cite{Klemm:2009uw} with prepotential $\mathcal F=- i Z^0Z^1$ and equal FI parameters $\xi_0=\xi_1=\xi$ is related to~\eqref{eq:action} by $w=(1+\mathcal{Z})/(1-\mathcal{Z})$, $g\xi=1/2$, and an overall factor of two in the Lagrangian. Here $w$ is the complex scalar used in their formulation. For vanishing vector field strengths, their Eq.~(4.37) requires the null-spinor parameter $\chi_{\rm KZ}=0$, identifying the branch in their Section~4.2. Their null ansatz allows $u$-dependent scalars; the further restriction to $u$-independent scalars in Section~4.3.2 is not needed here. The supersymmetry count in the full four-dimensional $\cN=8$ theory follows from the direct calculation below.

\subsection{Supersymmetry in \texorpdfstring{$\cN=8$}{N=8} gauged supergravity}\label{app:maximal}

Split the internal index as $a,b,c,d=1,\ldots,4$ and $p,q,m,n=5,\ldots,8$. Let $\Omega_L$ and $\Omega_R$ denote the invariant antisymmetric tensors in the two blocks. The fermion variations of maximal gauged supergravity~\cite{deWit:1982bul}, restricted to this sector and written in the chiral notation of~\cite{Gauntlett:2018vhk,Arav:2018njv}, are
\begin{align}
\frac12\delta\psi_\mu^a &=\left(\nabla_\mu -\frac14\frac{ \overline{\mathcal{Z}}\partial_\mu\mathcal{Z} -\mathcal{Z}\partial_\mu\overline{\mathcal{Z}} }{1-|\mathcal{Z}|^2}\right)\epsilon^a +\frac{1}{2\sqrt{1-|\mathcal{Z}|^2}}\Gamma_\mu\epsilon_a, \label{eq:n8psia}\\
\frac12\delta\psi_\mu^p &=\left(\nabla_\mu +\frac14\frac{ \overline{\mathcal{Z}}\partial_\mu\mathcal{Z} -\mathcal{Z}\partial_\mu\overline{\mathcal{Z}} }{1-|\mathcal{Z}|^2}\right)\epsilon^p +\frac{1}{2\sqrt{1-|\mathcal{Z}|^2}}\Gamma_\mu\epsilon_p, \label{eq:n8psip}\\
\frac1{\sqrt2}\delta\chi^{abc} &=\frac{\Omega_L^{abcd}}{1-|\mathcal{Z}|^2} \left(\Gamma^\mu\partial_\mu\overline{\mathcal{Z}}\,\epsilon_d -\overline{\mathcal{Z}}\sqrt{1-|\mathcal{Z}|^2}\,\epsilon^d\right), \label{eq:n8chia}\\
\frac1{\sqrt2}\delta\chi^{pqm} &=\frac{\Omega_R^{pqmn}}{1-|\mathcal{Z}|^2} \left(\Gamma^\mu\partial_\mu\mathcal{Z}\,\epsilon_n -\mathcal{Z}\sqrt{1-|\mathcal{Z}|^2}\,\epsilon^n\right). \label{eq:n8chip}
\end{align}
The remaining variations follow by complex conjugation, which also relates supersymmetry parameters with upper and lower indices. The mixed variations $\delta\chi^{abp}$ and $\delta\chi^{apq}$ vanish because the scalar coset current and fermion shifts have support only on $\Omega_L$ and $\Omega_R$. For $\mathcal Z=e^{i\theta_0}\rho$, the composite connections vanish and the phases $e^{\pm i\theta_0}$ factor out of the spin-$\tfrac12$ equations. Combining each chiral pair into a Majorana spinor $\widehat\epsilon^I=\epsilon^I+\epsilon_I$ (no sum on $I$), we obtain the same equations for all eight internal labels. In terms of the real superpotential $\cW=-2/\sqrt{1-\rho^2}$ in~\eqref{eq:n1functions}, they read
\begin{equation}
\left(\Gamma^\mu\partial_\mu\rho+\frac{2\rho}{\cW}\right)\widehat\epsilon^I=0,\qquad \left(\nabla_\mu-\frac{\cW}{4}\Gamma_\mu\right)\widehat\epsilon^I=0.
\label{eq:MajoranaKSE}
\end{equation}
Thus supersymmetry imposes no additional projection on the internal indices.

For $\Nlapse{}=1/r$ and $V=A$, the radial BPS equations~\eqref{eq:bps} give $r\rho'=2\rho/\cW$ and $rA'=-\cW/2$. The spin-$\tfrac12$ equation therefore becomes
\begin{equation}
\frac{2\rho}{\cW}(\gr+1)\widehat\epsilon^I+e^{-A}\dot\rho\gp\widehat\epsilon^I=0.
\label{eq:algebraicchi}
\end{equation}
We use $\Gamma^{\hat a\hat b}=\tfrac12[\Gamma^{\hat a},\Gamma^{\hat b}]$ and $\nabla_{\hat a}=E_{\hat a}+\tfrac14\omega_{\hat a\hat b\hat c}\Gamma^{\hat b\hat c}$, where $E_{\hat a}$ is the dual frame and the sum includes both orders of the antisymmetric indices. Lowering the Lorentz indices in~\eqref{eq:generalspinconn}, we obtain the four frame components of the gravitino equation,
\begin{align}
0&=r\partial_r\widehat\epsilon^I-\frac{\cW}{4}\gr\widehat\epsilon^I,\label{eq:n8r}\\
0&=e^{-A}\partial_v\widehat\epsilon^I+\frac{\cW}{4}\gp(\gr+1)\widehat\epsilon^I,\label{eq:n8v}\\
0&=e^{-A}\partial_y\widehat\epsilon^I-\tfrac12 e^{-A}\dot A\Gamma^{\hat +\hat y}\widehat\epsilon^I-\frac{\cW}{4}\gy(\gr+1)\widehat\epsilon^I,\label{eq:n8y}\\
0&=e^{-A}\left(\partial_u+\tfrac12 H\partial_v\right)\widehat\epsilon^I+\left[\tfrac12 e^{-A}\dot A\Gamma^{\hat +\hat -}+\frac{rH'}4\Gamma^{\hat +\hat r}+\frac{\cW}{4}\gm(\gr+1)\right]\widehat\epsilon^I.\label{eq:n8u}
\end{align}
For spinors invariant under translations in $v$ and $y$, equation~\eqref{eq:n8y} gives
\begin{equation}
(\gr+1)\widehat\epsilon^I=\frac{2e^{-A}\dot A}{\cW}\gp\widehat\epsilon^I.
\label{eq:yproject}
\end{equation}
Substituting into~\eqref{eq:algebraicchi} and using~\eqref{eq:flow}, we find
\begin{equation}
e^{-A}\left(\dot\rho+\frac{4\rho}{\cW^2}\dot A\right)\gp\widehat\epsilon^I=\frac{2r^2(r^2-r_p^2)}{(r^2+r_p^2)^3}\dot r_p\,\gp\widehat\epsilon^I=0.
\label{eq:projectcoefficient}
\end{equation}
Where $\dot r_p\ne0$, this enforces the null projection $\gp\widehat\epsilon^I=0$, and~\eqref{eq:yproject} then gives the radial projection.

The projections imply
\begin{equation}
\Gamma^{\hat +\hat -}\widehat\epsilon^I=-\widehat\epsilon^I,\qquad \Gamma^{\hat +\hat r}\widehat\epsilon^I=0,\qquad \Gamma^{\hat -\hat r}\widehat\epsilon^I=-\gm\widehat\epsilon^I .
\end{equation}
Using these identities and $rA'=-\cW/2$, we reduce~\eqref{eq:n8r}--\eqref{eq:n8u} to
\begin{equation}
\partial_r\widehat\epsilon^I=\tfrac12A'\widehat\epsilon^I,\quad \partial_u\widehat\epsilon^I=\tfrac12\dot A\widehat\epsilon^I,\quad \partial_v\widehat\epsilon^I=\partial_y\widehat\epsilon^I=0.
\end{equation}
This proves~\eqref{eq:killingspinor} and shows explicitly why $\partial_r H$ imposes no further condition. The null constraint is equivalent to $P_-\widehat\epsilon^I=\widehat\epsilon^I$, where
\begin{equation}
P_-=\tfrac12(1-\Gamma^{\hat +\hat -}),\qquad P_-^2=P_-,\qquad [P_-,\gr]=0.
\end{equation}
The radial projection reduces each four-component Majorana parameter to two real components. The independent null projection commutes with it and halves this space again, leaving one real component for each of the eight internal labels. The preceding calculation determines the spinors invariant under translations in $v$ and $y$. To search for additional Killing spinors, we return to the chiral parameters $\epsilon^I,\epsilon_I$ and work on an interval where $r_p>0$. Before imposing the null projection, we use $-\cW\dot\rho/(2\rho)=\dot r_p/r_p$ to eliminate the conjugate spinor from the chiral form of~\eqref{eq:algebraicchi},
\begin{equation}
\epsilon_I=-\gr\epsilon^I+e^{-A}\frac{\dot r_p}{r_p}\gp\epsilon^I.
\end{equation}
Substituting into the gravitino equations and using $\dot A=(1+\cW/2)\dot r_p/r_p$, we obtain
\begin{align}
\partial_v\epsilon^I&=0,\qquad \partial_y\epsilon^I=-\frac{\dot r_p}{2r_p}\gy\gp\epsilon^I,\label{eq:generalspinory}\\
\partial_u\epsilon^I&=-\frac{\dot r_p}{2r_p}\left(\Gamma^{\hat +\hat -}-\frac{\cW}{2}\right)\epsilon^I-\frac{e^A rH'}{4}\Gamma^{\hat +\hat r}\epsilon^I.\label{eq:generalspinoru}
\end{align}
The integrability condition $[\partial_u,\partial_y]\epsilon^I=0$ then reduces to
\begin{equation}
\left(\ddot r_p-\frac{2\dot r_p^2}{r_p}\right)\gy\gp\epsilon^I=0.\label{eq:enhancementobstruction}
\end{equation}
For a generic profile this enforces the null projection. Additional Killing spinors require the prefactor in~\eqref{eq:enhancementobstruction} to vanish, which gives the two profiles in~\eqref{eq:enhancedprofiles}. For the inverse null profile, we set $u_0=0$ and use~\eqref{eq:reciprocalmap} to pass to the static frame. We can therefore determine the remaining condition on $\Sigma$ for both profiles by studying a wave on the static scalar background~\eqref{eq:staticformap}.

Consider a normalizable wave $H_0=\Sigma_0(U)F(R;r_0)$ on the static background~\eqref{eq:staticformap} with warp factor $e^{A_0(R)}=(R^2-r_0^2)/R$. Under~\eqref{eq:reciprocalmap}, $e^{A_0(R)}=(u/\ell)e^{A(r,u)}$, $\dd U=(\ell/u)^2\dd u$ and $F(R;r_0)=(\ell/u)^3F(r;r_p(u))$. Thus the term $e^{2A_0}H_0\dd U^2$ adds $\Sigma(u)F(r;r_p(u))$ to the particular wave profile in~\eqref{eq:inversenullwave}, with
\begin{equation}
\Sigma_0(U)=\left(\frac{u}{\ell}\right)^5\Sigma(u).\label{eq:waveweight}
\end{equation}
This weight agrees with the boundary transformation of the stress tensor in our renormalization scheme. In particular, $\Sigma_0$ vanishes if and only if $\Sigma$ vanishes on the patch $u>0$.

To determine the supersymmetry preserved by this wave, we eliminate the conjugate chiral spinor using the spin-$\tfrac12$ equation at fixed $r_0$. The radial gravitino equation gives $\epsilon^I=e^{A_0/2}\eta^I(U)$, and the remaining components give
\begin{equation}
\partial_V\eta^I=\partial_{\widetilde y}\eta^I=0,\qquad \partial_U\eta^I=-\frac{e^{A_0}R\partial_RH_0}{4}\Gamma^{\hat +\hat r}\eta^I.
\end{equation}
Since $\eta^I$ is independent of $R$, differentiating the last equation with respect to $R$ yields
\begin{equation}
\partial_R\!\left(e^{A_0}R\partial_RH_0\right)\Gamma^{\hat +\hat r}\eta^I=0,\qquad \partial_R\!\left(e^{A_0}R\partial_RH_0\right)=\frac{2\Sigma_0 R(R^2+r_0^2)}{(R^2-r_0^2)^3}.
\end{equation}
If $\Sigma_0$ is nonzero on an interval, this equation enforces $\Gamma^{\hat +}\eta^I=0$ and leaves exactly eight real supercharges. If it vanishes identically, only the radial projection remains and sixteen real supercharges survive. Together with~\eqref{eq:enhancementobstruction} and~\eqref{eq:waveweight}, this establishes the necessary and sufficient conditions~\eqref{eq:enhancementcondition} for enhancement on a connected interval with $r_p>0$.

\subsection{The bosonic field equations}\label{app:einstein}

We now verify the scalar equation~\eqref{eq:scalarEOM} and the Einstein equation $\mathcal{E}_{\mu\nu}=0$ of~\eqref{eq:Einstein}. For the ansatz~\eqref{eq:ansatz}, $g^{uu}=0$ and all fields are independent of $v$. Thus only radial derivatives contribute to the scalar kinetic term and the Laplacian. Using the radial vector $E_{\hat r}=\Nlapse{}^{-1}\partial_r$ dual to $e^{\hat r}$ in~\eqref{eq:frame}, we obtain
\begin{equation}
(\partial\rho)^2=(E_{\hat r}\rho)^2,\qquad \square\rho=E_{\hat r}(E_{\hat r}\rho)+\bigl(2E_{\hat r}A+E_{\hat r}V\bigr)E_{\hat r}\rho.
\end{equation}
In terms of the real superpotential~\eqref{eq:n1functions}, the radial BPS equations read
\begin{equation}
E_{\hat r}\rho=\frac{2\varsigma\rho}{\cW},\qquad E_{\hat r}A=E_{\hat r}V=-\frac{\varsigma}{2}\cW.
\end{equation}
Acting once more with $E_{\hat r}$ on the first equation gives $E_{\hat r}(E_{\hat r}\rho)=\rho(1-2\rho^2)$. Substitution into~\eqref{eq:scalarEOM} shows that the scalar equation is identically satisfied.

The same radial equations give
\begin{equation}
e^{-2A}R_{uv}=-e^{-2V}R_{yy}=\frac{3-\rho^2}{1-\rho^2},\qquad R_{rr}=-3\Nlapse{}^2,\qquad R_{ur}=-\frac{2\varsigma\Nlapse{}\rho\dot\rho}{(1-\rho^2)^{3/2}}.
\end{equation}
Substitution into~\eqref{eq:Einstein} gives $\mathcal{E}_{uv}=\mathcal{E}_{yy}=\mathcal{E}_{rr}=\mathcal{E}_{ur}=0$. In particular, $R_{ur}=2\rho'\dot\rho/(1-\rho^2)^2$, so the mixed equation imposes no further constraint on $r_p(u)$. Only the $uu$-component of the Einstein equation remains to be imposed. This is consistent with the integrability conditions for the Killing spinor equation in eleven-dimensional supergravity~\cite{Gauntlett:2002fz,Gauntlett:2003wb}. Once the four-form satisfies its Bianchi identity and equation of motion, a Killing spinor with a timelike vector bilinear implies all components of the Einstein equation, whereas a null bilinear leaves the null-null component to be imposed separately.

In $\mathcal{E}_{uu}$, the term $-HR_{uv}$ in $R_{uu}$ cancels the term proportional to $g_{uu}$ in~\eqref{eq:Einstein}. Using $2A'+V'=-3\varsigma\Nlapse{}\cW/2$, we obtain
\begin{equation}
H''-\left(\frac{3\varsigma\Nlapse{}\cW}{2}+\frac{\Nlapse{}'}{\Nlapse{}}\right)H'
=2\Nlapse{}^2e^{-2A}\left[2\dot A\dot V-\dot V^2-\ddot V+\frac{2\dot A\dot{\Nlapse{}}-\ddot{\Nlapse{}}}{\Nlapse{}}-\frac{2\dot\rho^2}{(1-\rho^2)^2}\right].
\label{eq:generalHode}
\end{equation}
For the flow~\eqref{eq:flow} with $\Nlapse{}=1/r$ and $V=A$, equation~\eqref{eq:generalHode} reduces to~\eqref{eq:Hode}. Writing $D=r^2-r_p^2$, we integrate once with respect to $r$,
\begin{equation}
\partial_r\!\left(\frac{D^3}{r^2}H'\right)=\frac{4\cM}{r^2},\qquad \frac{D^3}{r^2}H'=-\frac{4\cM}{r}-\Sigma(u).
\end{equation}
A second radial integration with $H\to0$ at the boundary yields~\eqref{eq:Hfull}. Taking the trace of~\eqref{eq:Einstein} and using the radial BPS equation for $\rho$, we obtain
\begin{equation}
R_4=\frac{2\rho^2-4(3-\rho^2)}{1-\rho^2}=-12\frac{r^4+r_p^4}{D^2},
\end{equation}
in agreement with~\eqref{eq:Ricci}.

Although $R_4$ is independent of $\dot\rho$, the null component of the Ricci tensor retains this dependence. In the coframe~\eqref{eq:frame} with $V=A$ and $\Nlapse{}=1/r$, we find
\begin{equation}
R_{\hat +\hat +}=\frac{2e^{-2A}\dot\rho^2}{(1-\rho^2)^2}=\frac{8r^4\dot r_p^2}{(r^2-r_p^2)^4}.\label{eq:nullRicci}
\end{equation}

\section{Holographic renormalization}\label{app:holo}

\subsection{Boundary terms and scalar one-point functions}\label{app:scalaronepoints}

We use the standard radial-cutoff prescription for holographic renormalization~\cite{deHaro:2000vlm,Skenderis:2002wp}, with the boundary terms required by supersymmetry and alternate scalar quantization~\cite{Klebanov:1999tb,Freedman:2016yue}. Write the induced metric at a radial cutoff as $\gamma_{\alpha\beta}$, distinct from the rescaled FG metric $g_{\alpha\beta}$ used in Section~\ref{sec:holo}. Our normal and extrinsic curvature conventions are
\begin{equation}
n=r\partial_r,\qquad K_{\alpha\beta}=\tfrac12r\partial_r\gamma_{\alpha\beta}.
\end{equation}
We denote its trace by $K=\gamma^{\alpha\beta}K_{\alpha\beta}$. The regulated action is the bulk action plus the Gibbons--Hawking term, local counterterms and a Legendre term implementing alternate quantization for $\cX$. Using the real superpotential in~\eqref{eq:n1functions}, we write the combined boundary contribution as~\cite{Gauntlett:2018vhk,Arav:2018njv}
\begin{equation}
S_{\rm bdy}=\int_{r=\Lambda}\dd^3x\sqrt{-\gamma} \left[2K+2\cW-R[\gamma]+4(r\cX\partial_r\cX+\cX^2)\right], \label{eq:bdyaction}
\end{equation}
where $2K$ is the Gibbons--Hawking term, $2\cW-R[\gamma]$ contains the local counterterms, and the last term performs the Legendre transform. The superpotential is $\cW=-2/\sqrt{1-\cX^2-\cY^2}$. The curvature counterterm $-R[\gamma]$ cancels curvature divergences for general boundary metrics; additional finite curvature terms represent a separate scheme choice, discussed below. We use~\eqref{eq:bdyaction} without additional finite multi-trace or curvature terms.

We first compute the scalar variation at fixed boundary metric before adding the Legendre term. The scalar kinetic term gives the on-shell boundary contribution
\begin{equation}
\delta S_{\rm kin}\big|_{\partial M} =-4\int\dd^3x\sqrt{-\gamma}\, \frac{r\partial_r\cX\,\delta\cX+r\partial_r\cY\,\delta\cY} {(1-\cX^2-\cY^2)^2}.
\end{equation}
Since $\cX,\cY=\OO(r^{-1})$, the difference between the denominator and one contributes only $\OO(r^{-1})$ to this cutoff variation. The variation of the superpotential counterterm supplies $-4\cX\delta\cX-4\cY\delta\cY$ at the required order, cancelling the leading scalar divergence. Using the expansions $\cX=\cX_1/r+\cX_2/r^2+\cdots$ and $\cY=\cY_1/r+\cY_2/r^2+\cdots$, we obtain the finite variation for standard quantization of both scalars,
\begin{equation}
\delta S_{\rm std}\big|_{\rm scalar} =\int\dd^3x\sqrt{-g_{(0)}} \left(4\cX_2\delta\cX_1+4\cY_2\delta\cY_1\right).
\end{equation}
We now include the last term in~\eqref{eq:bdyaction}, whose finite limit is
\begin{equation}
4\int\dd^3x\sqrt{-\gamma}(r\cX\partial_r\cX+\cX^2) \xrightarrow{r\to\infty}-4\int\dd^3x\sqrt{-g_{(0)}}\cX_1\cX_2 .
\end{equation}
Adding its variation to the standard-quantization result gives
\begin{equation}
\delta S_{\rm ren}\big|_{\rm scalar} =\int\dd^3x\sqrt{-g_{(0)}} \left[\cX_1\delta(-4\cX_2)+4\cY_2\delta\cY_1\right],\label{eq:scalarvariation}
\end{equation}
which proves~\eqref{eq:dictionary}. After the Legendre transform, $\cX_1$ is the expectation value conjugate to $\cX_s=-4\cX_2$.

\subsection{Holographic stress tensor}\label{app:stresstensor}

Let $S_{\rm os+ct}$ denote the on-shell bulk action plus all boundary terms in~\eqref{eq:bdyaction}, including the Gibbons--Hawking term, counterterms, and Legendre term. We next vary the boundary metric, defining the stress tensor $\pi_{\alpha\beta}$ at the radial cutoff and its renormalized boundary limit by~\cite{Balasubramanian:1999re,deHaro:2000vlm}
\begin{align}
\delta S_{\rm os+ct}&=-\frac12\int\dd^3x\sqrt{-\gamma}\,\pi_{\alpha\beta}\delta\gamma^{\alpha\beta} +\text{scalar terms},\\
\delta S_{\rm ren}&=-\frac12\int\dd^3x\sqrt{-g_{(0)}}\, \vev{T_{\alpha\beta}}\delta g_{(0)}^{\alpha\beta}+\text{scalar terms}.
\end{align}
In FG gauge the required cutoff expression is
\begin{equation}
\pi_{\alpha\beta}=-2(K_{\alpha\beta}-K\gamma_{\alpha\beta})+2\cW\gamma_{\alpha\beta} +2G_{\alpha\beta}[\gamma]+4(r\cX\partial_r\cX+\cX^2)\gamma_{\alpha\beta}.\label{eq:pi}
\end{equation}
Here $G_{\alpha\beta}[\gamma]$ is the Einstein tensor of the induced metric $\gamma_{\alpha\beta}$. The cutoff and boundary metric variations are related by
\begin{equation*}
\sqrt{-\gamma}\,\delta\gamma^{\alpha\beta} =r\sqrt{-g_{(0)}}\,\delta g_{(0)}^{\alpha\beta}+\cdots,
\end{equation*}
so the renormalized boundary stress tensor is
\begin{equation}
\vev{T_{\alpha\beta}}=\lim_{r\to\infty}r\pi_{\alpha\beta}.\label{eq:Tlimit}
\end{equation}

For the null solution~\eqref{eq:mainfields}, the extrinsic curvature and the real superpotential satisfy
\begin{equation}
K_{\alpha\beta}=rA'\gamma_{\alpha\beta}+\tfrac12 e^{2A}rH'\delta_\alpha^u\delta_\beta^u,\qquad K=3rA',\qquad \cW=-2rA'.
\end{equation}
The term proportional to $H'$ drops out of the trace because $\gamma^{uu}=0$. In~\eqref{eq:pi}, the superpotential cancels the part of the extrinsic curvature contribution proportional to $\gamma_{\alpha\beta}$, leaving
\begin{equation}
\pi_{\alpha\beta}=-e^{2A}rH'\delta_\alpha^u\delta_\beta^u+2G_{\alpha\beta}[\gamma]+4(r\cX\partial_r\cX+\cX^2)\gamma_{\alpha\beta}.
\end{equation}
Using the scalar profile~\eqref{eq:mainscalar}, we find
\begin{equation}
r\cX\partial_r\cX+\cX^2=\frac{8r_p^4r^2\cos^2\theta_0}{(r^2+r_p^2)^3}=\OO(r^{-4}).
\end{equation}
Since $\gamma_{\alpha\beta}=\OO(r^2)$, the Legendre term vanishes in the limit~\eqref{eq:Tlimit}. At fixed $r$, the metric $e^{-2A}\gamma_{\alpha\beta}$ is flat. The only potentially nonzero component of the Einstein tensor is $G_{uu}[\gamma]=\dot A^2-\ddot A=\OO(r^{-2})$, so the curvature counterterm also makes no finite contribution.

It remains to evaluate the two terms in the wave profile~\eqref{eq:Hfull}. Writing $D=r^2-r_p(u)^2$ and $H_p=\cM/D^2$, we obtain
\begin{equation}
-e^{2A}r\partial_r H_p=\frac{4\cM}{D},\qquad -e^{2A}r\partial_r(\Sigma F)=\frac{r\Sigma}{D}.
\end{equation}
After multiplication by $r$ in~\eqref{eq:Tlimit}, the first term vanishes as $r\to\infty$ and the second tends to $\Sigma(u)$. We thus recover $\vev{T_{uu}}=\Sigma(u)$ with the sign and normalization in~\eqref{eq:stress}.

\subsection{Normalization of the ABJM mass parameter}\label{app:massnormalization}

We determine the conversion factor $\cY_s=C_m m$ by comparing the operators conjugate to the two sources at the undeformed ABJM fixed point. Here $\OO_m$ denotes the operator in~\eqref{eq:FTmassoperator}, whereas $\OO_{\cY}$ is normalized by the holographic variation in Appendix~\ref{app:scalaronepoints}. We restore the AdS radius $L$ and Newton constant $G_4$ in this subsection. We work at leading order in the supergravity limit and compare Euclidean correlators at separated points. The term quadratic in $m$ in~\eqref{eq:FTdeformation} contributes only a contact term to the second source derivative at $m=0$.

We normalize the stress tensor coefficient $c_T$ so that a free real scalar or a free Majorana fermion contributes one unit. Supersymmetric Ward identities relate the two-point functions of the dimension-two mass operators in the stress tensor multiplet to $c_T$. To fix the relative normalization, we use the real mass parameters $m_\pm$ of Ref.~\cite{Binder:2019mpb}, Eqs.~(3.1)--(3.11). The four chiral multiplets have masses $(m_+/2,m_-/2,-m_+/2,-m_-/2)$. Up to an ordering of the fields and an overall choice of sign, the deformation with $M$ in~\eqref{eq:MAB} therefore corresponds to $m_+=m_-=2m$. Denoting the dimension-two operators conjugate to $m_\pm$ in flat space by $K_\pm$, we have
\begin{equation}
\vev{K_i(x)K_j(0)}=\frac{c_T\,\delta_{ij}}{256\pi^2|x|^4},\qquad i,j\in\{+,-\}.
\label{eq:massKnorm}
\end{equation}
The mixed correlator vanishes because the two polarizations are orthogonal. Differentiation along the common mass direction gives a factor of two for each insertion. Thus the full supersymmetric mass operator, including the quartic terms in~\eqref{eq:FTmassoperator}, has the normalization
\begin{equation}
\vev{\OO_m(x)\OO_m(0)}=4\sum_{i,j=\pm}\vev{K_i(x)K_j(0)}=\frac{c_T}{32\pi^2|x|^4}.
\label{eq:massFTnorm}
\end{equation}

On the gravity side, the quadratic kinetic term for $\cY$ in~\eqref{eq:action} is four times the canonical one. In Euclidean $\AdS_4$ with $z=1/r$, the regular linearized solution with boundary momentum $p$ is $\cY(z,p)=z\,e^{-|p|z}\cY_s(p)$. Hence $\cY_2(p)=-|p|\cY_s(p)$. Using~\eqref{eq:dictionary} and the Fourier transform of $|x|^{-4}$, which is $-\pi^2|p|$ up to contact terms, we obtain
\begin{equation}
\vev{\OO_{\cY}(x)\OO_{\cY}(0)}=\frac{4L^2}{16\pi G_4}\frac{1}{\pi^2|x|^4}=\frac{c_T}{128\pi^2|x|^4},
\label{eq:massGRnorm}
\end{equation}
where $c_T=32L^2/(\pi G_4)$ in these conventions~\cite{Freedman:2016yue}. The ratio of~\eqref{eq:massFTnorm} to~\eqref{eq:massGRnorm} gives $C_m^2=4$. We choose the orientation of the bulk pseudoscalar so that $C_m=2$. This choice fixes the sign in~\eqref{eq:massnormalization}. With the Lorentzian source conventions of~\eqref{eq:FTdeformation} and Section~\ref{sec:sourcedata}, the linear couplings then obey $-m\OO_m=\cY_s\OO_{\cY}$. The normalization is fixed in the undeformed theory and applies pointwise to a null-dependent source.

An independent check follows from the large-$N$ sphere free energy at $k=1$~\cite{Freedman:2013oja}. Retaining only the first complex scalar in Eq.~(3.5) of that reference gives~\eqref{eq:action}. On a sphere of radius $a$, let $\delta_1=iam$ be the corresponding shift of the R-charges and $c_1$ the bulk integration constant, with the other two deformations set to zero. The localization result and the Legendre transform of the renormalized bulk action, respectively, give
\begin{equation}
\frac{F_{\rm ABJM}}{F_0}=1-4\delta_1^2,\qquad \frac{F_{\rm grav}}{F_0}=1-c_1^2,
\label{eq:massSphere}
\end{equation}
where $F_0$ is the undeformed sphere free energy. In the branch of Eqs.~(6.14)--(6.15) of Ref.~\cite{Freedman:2013oja}, the leading terms are $z^1=4c_1e^{-\rho}+\cdots$ and $\widetilde z^1=0$. With $r=e^\rho/(2a)$ and $\cY=(z^1-\widetilde z^1)/(2i)$, the source is $\cY_s=c_1/(ia)$. Matching the two free energies gives $c_1^2=4\delta_1^2$, in agreement with $C_m^2=4$.

\section{Uplift conventions and four-form flux}\label{app:uplift}

\subsection{Uplift conventions and normalization}\label{app:upliftconventions}

We use the four-dimensional volume form~\eqref{eq:vol4main} and normalize the Hodge dual and the volume forms of the unit three-spheres by
\begin{equation}
\alpha\wedge\star_4\beta=(\alpha,\beta)\vol_4,\qquad \int_{S^3}\om=\int_{\widetilde S^3}\omt=2\pi^2.
\label{eq:orientation}
\end{equation}
The eleven-dimensional orientation is fixed by $\vol_4\wedge\dd\xi\wedge\om\wedge\omt$. Away from sources, the eleven-dimensional field equations~\cite{Cremmer:1978km} are
\begin{subequations}\label{eq:11EOM}
\begin{gather}
R_{MN}=\frac1{12}\left(F_{MPQR}F_N{}^{PQR}-\frac1{12}g_{MN}F_{PQRS}F^{PQRS}\right),\\
\dd F_4=0,\qquad \dd\star_{11}F_4+\frac12F_4\wedge F_4=0.
\end{gather}
\end{subequations}
By consistency of the reduction~\cite{deWit:1986oxb,Cvetic:1999au}, the uplift of each four-dimensional solution satisfies these equations.

In the conventions of Cveti\v{c}, L\"u and Pope (CLP)~\cite{Cvetic:1999au}, the dilaton $\phi$, axion $\chi$ and metric functions are related to our variables by
\begin{equation}
\begin{aligned}
X_{\rm CLP}^2&=e^\phi=C+S\cos\theta_0,\qquad \chi X_{\rm CLP}^2=S\sin\theta_0,\\
\widetilde X_{\rm CLP}^2&=X_{\rm CLP}^{-2}(1+\chi^2X_{\rm CLP}^4)=C-S\cos\theta_0,
\end{aligned}
\label{eq:CLPdict}
\end{equation}
where the last equality follows from $C^2-S^2=1$. We denote the overall metric factor in~\eqref{eq:11metric} by $\Omega\equiv(\Xi_+\Xi_-)^{1/3}$. Comparing~\eqref{eq:lambda} and~\eqref{eq:ZZ} with the Pope--Warner parametrization~\cite{Pope:2003jp}, we find
\begin{equation}
\begin{aligned}
\lambda&=2\alpha_{\rm PW},\qquad \theta_0=\zeta_{\rm PW},\qquad \xi=\theta_{\rm PW},\\
\Omega&=\Omega_{\rm PW}^2,\qquad \Xi_+=Y_{\rm PW},\qquad \Xi_-=\widetilde Y_{\rm PW}.
\end{aligned}
\end{equation}

In terms of the $SU(2)$ one-forms $\sigma_i$ of the CLP reduction, the unit three-sphere has metric and oriented volume form
\begin{equation}
\dd\Omega_3^2=\frac14\sum_{i=1}^3\sigma_i^2,\qquad \om=\frac18\sigma_1\wedge\sigma_2\wedge\sigma_3,
\end{equation}
with analogous expressions for the second sphere. Setting the CLP gauge coupling to $g=1/\sqrt2$ gives $2g^{-2}=4$ for the coefficient of $\dd\xi^2$ inside the brackets in~\eqref{eq:11metric}. By~\eqref{eq:CLPdict}, the coefficient of $\sigma_1\wedge\sigma_2\wedge\sigma_3$ in the internal three-form potential is
\begin{equation}
\frac{g^{-3}}{2\sqrt2}\frac{c^4\chi X_{\rm CLP}^2}{\Xi_+}=\frac{S\sin\theta_0\,c^4}{\Xi_+}=Q_+.
\end{equation}
Converting the two products of one-forms to $\om$ and $\omt$ accounts for the factor of eight in~\eqref{eq:Cinternal}.

\subsection{Four-form flux and asymptotic M2 charge}\label{app:fluxcharge}

For the metric~\eqref{eq:mainmetric}, the convention~\eqref{eq:orientation} gives
\begin{equation}
\star_4\dd r=-r e^{3A}\,\dd u\wedge\dd v\wedge\dd y,\qquad \star_4\dd u=\frac{e^A}{r}\,\dd u\wedge\dd y\wedge\dd r.
\label{eq:hodgeduals}
\end{equation}
The first sign follows by moving $\dd r$ past three one-forms. The second follows by wedging with $\dd v$ and using $g^{vu}=-e^{-2A}$. With $e^A=D/r$ and $D=r^2-r_p(u)^2$, these identities give $\star_4\dd\lambda$ in~\eqref{eq:starlambda}.

To check the relative signs of the electric flux components, we construct a three-form potential in the exterior. Defining
\begin{equation}
U_\theta=\frac{D^2}{r^3}\left(r^2+r_p^2+2rr_p\cos\theta_0\cos2\xi\right),
\end{equation}
we can write the potential as
\begin{equation}
C_3=U_\theta\,\dd u\wedge\dd v\wedge\dd y+\frac{2\dot r_p\cos\theta_0\cos2\xi}{r}\,\dd u\wedge\dd y\wedge\dd r+C_3^{\rm int},
\label{eq:C3full}
\end{equation}
where $C_3^{\rm int}$ is given in~\eqref{eq:Cinternal}. Differentiating the first two terms gives
\begin{align}
-\partial_rU_\theta&=-(2+C+S\cos\theta_0\cos2\xi)\frac{D^3}{r^4},\label{eq:Uradial}\\
-\partial_\xi U_\theta&=\frac{4r_pD^2}{r^2}\cos\theta_0\sin2\xi,\label{eq:Ulatitude}\\
\dd\!\left(\frac{2\dot r_p\cos\theta_0\cos2\xi}{r}\,\dd u\wedge\dd y\wedge\dd r\right)&=\frac{4\dot r_p\cos\theta_0\sin2\xi}{r}\,\dd u\wedge\dd y\wedge\dd r\wedge\dd\xi.\label{eq:Unull}
\end{align}
These terms reproduce~\eqref{eq:FR} and~\eqref{eq:I1}, including the sign of the term proportional to $\dot r_p$. For $\theta_0=0$ and constant $r_p$, the potential reduces to $C_3=\cH^{-1}\dd u\wedge\dd v\wedge\dd y$.

For the internal contribution~\eqref{eq:I2}, differentiating~\eqref{eq:Qdefs} and using $\dd\lambda$ from~\eqref{eq:starlambda} gives
\begin{align}
\dd Q_+={}&\frac{4\sin\theta_0\,c^4(c^2+Cs^2)}{\Xi_+^2D}(-r_p\dd r+r\dot r_p\dd u)\nonumber\\
&-\frac{2S\sin\theta_0\,sc^3}{\Xi_+^2}\bigl[2s^2+c^2(1+C+S\cos\theta_0)\bigr]\dd\xi,\label{eq:dQplus}\\
\dd Q_-={}&\frac{4\sin\theta_0\,s^4(s^2+Cc^2)}{\Xi_-^2D}(-r_p\dd r+r\dot r_p\dd u)\nonumber\\
&+\frac{2S\sin\theta_0\,s^3c}{\Xi_-^2}\bigl[2c^2+s^2(1+C-S\cos\theta_0)\bigr]\dd\xi.\label{eq:dQminus}
\end{align}
The full flux thus satisfies $F_4=\dd C_3$ and $\dd F_4=0$ for arbitrary smooth $r_p(u)$ in the exterior. Since $\vol_4$ and the Hodge duals in~\eqref{eq:hodgeduals} are independent of $H$, the normalizable wave leaves the coordinate components of $F_4$ unchanged.

Restoring the common length scale $L$, we have $\dd s_{11,\rm phys}^2=L^2\dd s_{11}^2$, $C_3^{\rm phys}=L^3C_3$ and $F_4^{\rm phys}=L^3F_4$. The quantized M2 charge is the Page charge~\cite{Page:1983mke,Marolf:2000cb},
\begin{equation}
N=\frac1{(2\pi\ell_p)^6}\int_{S^7/\mathbb Z_k}\left(\star_{\rm phys}F_4^{\rm phys}+\frac12 C_3^{\rm phys}\wedge F_4^{\rm phys}\right).
\end{equation}
At the asymptotic boundary the second term vanishes, and $\star_{\rm phys}F_4^{\rm phys}=L^6\star_{11}F_4$ gives
\begin{equation}
\int_{S^7/\mathbb Z_k}\star_{\rm phys}F_4^{\rm phys}=\frac{128\pi^4L^6}{k},\qquad L^6=\frac{\pi^2}{2}Nk\ell_p^6.
\label{eq:quantization}
\end{equation}
Equivalently, the asymptotic seven-sphere has radius $2L$ with $(2L)^6=32\pi^2Nk\ell_p^6$, in agreement with the ABJM flux normalization~\cite{Aharony:2008ug}. The null deformation leaves this charge unchanged. The quotient carries $N$ units of M2 charge, where $N$ is the ABJM rank. The integral over the covering sphere $S^7$ gives the charge $Q_{\rm M2}=kN$ used in Section~\ref{sec:source}.

\subsection{Magnetic flux through transverse four-cycles}\label{app:dielectric}

At fixed $u$ and $r>r_p(u)>0$, the two three-spheres fibered over $0\leq\xi\leq\pi/2$ form a smooth $S^7$ before the $\mathbb Z_k$ quotient. The transverse exterior $(r_p(u),\infty)\times S^7$ and its quotient both have vanishing fourth homology. We can also see why the magnetic flux through any compact closed four-cycle vanishes by checking the regularity of $C_3^{\rm int}$ at the two poles. From~\eqref{eq:Qdefs},
\begin{equation}
Q_+=S\sin\theta_0\,c^4+\OO(c^6)\quad(c\to0),\qquad Q_-=S\sin\theta_0\,s^4+\OO(s^6)\quad(s\to0).
\end{equation}
Near $c=0$, let $z^i=c\,n^i$ be local Cartesian coordinates, with $\sum_{i=1}^4(n^i)^2=1$. Then
\begin{equation}
c^4\om=\frac1{3!}\epsilon_{ijkl}z^i\,\dd z^j\wedge\dd z^k\wedge\dd z^l,\qquad \epsilon_{1234}=+1.
\end{equation}
This form is smooth at $z^i=0$, and the same argument applies to $s^4\omt$ at $s=0$. Hence $C_3^{\rm int}$ is regular throughout the exterior. On each transverse slice of fixed $u,v,y$, Stokes' theorem gives
\begin{equation}
\left.F_4\right|_{\rm transverse}=\dd_{\rm transverse}C_3^{\rm int},\qquad \int_{\Sigma_4}F_4=0\quad\text{for every compact closed four-cycle }\Sigma_4.
\label{eq:noM5charge}
\end{equation}
The terms proportional to $\dot r_p$ in~\eqref{eq:dQplus} and~\eqref{eq:dQminus} enter the flux through~\eqref{eq:dielectricNull}. They are required for $F_4^{I_2}=\dd C_3^{\rm int}$ for a varying scale $r_p(u)$, but their factor of $\dd u$ makes their pullback to each transverse slice vanish.

\section{M2 charge distribution and moving-source matching}\label{app:source}

\subsection{Gauss-law reconstruction of the current}\label{app:gauss}

We reconstruct the M2 current from the distributional derivative of $\star_{11}F_4$. At $\theta_0=0$, equations~\eqref{eq:FR}--\eqref{eq:I2} give
\begin{equation}
F_4=\dd u\wedge\dd v\wedge\dd y\wedge(\mathcal F_r\,\dd r+\mathcal F_\xi\,\dd\xi)+\mathcal F_{r\xi}\,\dd u\wedge\dd y\wedge\dd r\wedge\dd\xi,
\end{equation}
where the subscripts label the transverse differentials in each term. With $D=r^2-r_p^2$ and $P$ as in~\eqref{eq:P}, the coefficients are
\begin{equation}
\mathcal F_r=-(2+C+S\cos2\xi)\frac{D^3}{r^4},\qquad \mathcal F_\xi=\frac{4r_pD^2}{r^2}\sin2\xi,\qquad \mathcal F_{r\xi}=\frac{4\dot r_p}{r}\sin2\xi.
\label{eq:ArAxB}
\end{equation}
For the metric~\eqref{eq:11metric}, omitting the volume densities of the two unit three-spheres, we have
\begin{equation}
\sqrt{-g_{11}}=\frac{128\Omega e^{3A}}{r}c^3s^3,\qquad g^{uv}=-g^{yy}=-\frac{e^{-2A}}{\Omega},\qquad g^{rr}=\frac{r^2}{\Omega},\qquad g^{\xi\xi}=\frac1{4\Omega}.
\label{eq:11inverse}
\end{equation}
Here $e^A=D/r$ and $\Omega=(\Xi_+\Xi_-)^{1/3}$. Since $g^{uu}=0$, antisymmetry eliminates the contribution of $g^{vv}$ when raising the indices of $F_4$. With the orientation of Appendix~\ref{app:upliftconventions}, we obtain
\begin{equation}
\star_{11}F_4=\bigl(\partial_r\Psi\,\dd r+\partial_\xi\Psi\,\dd\xi+\partial_u\Psi\,\dd u\bigr)\wedge\om\wedge\omt,
\label{eq:dualcomponents}
\end{equation}
where the coefficients agree with the derivatives of $\Psi$ in~\eqref{eq:Psi},
\begin{equation}
\begin{aligned}
\partial_r\Psi&=\frac{256r_pD s^4c^4}{P^2},\qquad \partial_u\Psi=-\frac{256r\dot r_p D s^4c^4}{P^2},\\
\partial_\xi\Psi&=\frac{128s^3c^3D^2}{P^2}(2+C+S\cos2\xi).
\end{aligned}
\end{equation}
The term proportional to $\mathcal F_{r\xi}$ supplies the $\partial_u\Psi$ contribution. For varying $r_p$, this term completes the exact one-form $\dd\Psi$ and ensures that $\dd\star_{11}F_4=0$ in the exterior.

To reconstruct the source current, let $\varepsilon=r-r_p(u)$ and surround the singular source locus by a small tube. As the tube approaches $r=r_p(u)$, the limiting exterior flux and the resulting source current admit the step-function representation
\begin{equation}
G_7=\Theta(\varepsilon)\dd\Psi\wedge\om\wedge\omt, \qquad J_8=\dd G_7 .\label{eq:jump}
\end{equation}
Thus $J_8$ is supported at $r=r_p(u)$.

For $c\ne0$, setting $r=r_p$ gives $P=4r_p^2c^2$ and
\begin{equation}
\Psi\big|_{\varepsilon=0}=32s^4,\qquad \dd\Psi\big|_{\varepsilon=0}=128cs^3\dd\xi,\qquad \dd\varepsilon=\dd r-\dot{r}_p\dd u.
\end{equation}
In the middle expression, $\dd\Psi$ is evaluated along the surface $r=r_p(u)$, with $\dd r=\dot{r}_p\,\dd u$. Therefore
\begin{equation}
J_8=128\delta(r-r_p)cs^3(\dd r-\dot{r}_p\dd u) \wedge\dd\xi\wedge\om\wedge\omt .\label{eq:Jradial}
\end{equation}
The minus sign in $-\dot{r}_p\,\dd u$ fixes the relative sign of the charge-density and current terms.

Near the interior of the ball, $X=2c\varepsilon/\sqrt{r_p}+\OO(\varepsilon^2)$, so $\delta(\varepsilon)\dd\varepsilon=\delta(X)\dd X$ in the radial measure on $X\ge0$. At the source, $\Xt=R_Bs$, hence
\begin{equation}
\dd\xi=\frac1{R_Bc}\left(\dd \Xt-\frac{\dot R_B}{R_B}\Xt\dd u\right).
\end{equation}
Substitution into~\eqref{eq:Jradial} gives
\begin{equation}
J_8=\frac{128}{R_B^4}\delta(X)\Theta(R_B-\Xt)\, \dd X\wedge \Xt^3(\dd \Xt-V_{\perp \Xt}\dd u)\wedge\om\wedge\omt, \qquad V_{\perp \Xt}=\frac{\dot R_B}{R_B}\Xt .\label{eq:Jpolar}
\end{equation}
The radial delta function $\delta(X)$ is normalized so that
\begin{equation}
\delta(X)\dd X\wedge\om=2\pi^2\delta^{(4)}(\bX)\dd^4X, \qquad \dd^4\Xt=\Xt^3\dd \Xt\wedge\omt .
\end{equation}
The M2 number density and current are $n_N$ and $j_N^a=n_NV_\perp^a$ in~\eqref{eq:numberdensity}. In the normalization of the field equation $\dd\star_{11}F_4=J_8$, they give
\begin{equation}
\begin{aligned} J_8={}&-\frac{128\pi^4}{Q_{\rm M2}}\,\dd^4X\wedge \left[n_N\dd^4\Xt -\frac1{3!}\epsilon_{abcd}j_N^a\, \dd u\wedge\dd \Xt^b\wedge\dd \Xt^c\wedge\dd \Xt^d\right]. \end{aligned}\label{eq:J8}
\end{equation}
Here $\dd^4\Xt=\dd \Xt^1\wedge\cdots\wedge\dd \Xt^4$, and similarly for $\dd^4X$; $\epsilon_{1234}=+1$ and repeated indices are summed. The overall minus sign follows from moving the one-form $\dd \Xt-V_{\perp \Xt}\dd u$ past $\om$ in~\eqref{eq:Jpolar}. The first term encodes the charge density and the second its radial current, with $V_\perp^a=\dot R_B \Xt^a/R_B$.

The coordinate transformation degenerates at $c=0$, but the integrated charge remains finite and continuous. Integrating the limiting flux up to $\xi_0<\pi/2$ gives
\begin{equation}
\Phi(\xi_0)=(2\pi^2)^2[\Psi(r_p,\xi_0)-\Psi(r_p,0)] =128\pi^4\sin^4\xi_0 .
\end{equation}
Its limit at $\xi_0=\pi/2$ equals the flux at infinity. The integral representation below confirms that the distribution contains no additional charge confined to the boundary three-sphere.

To check~\eqref{eq:continuity}, we differentiate the density and current in~\eqref{eq:numberdensity}, including the moving boundary of the ball. The derivative of $R_B^{-4}$ cancels the divergence of the radial velocity field, $\nabla_{\bXt}\cdot\mathbf V_\perp=4\dot R_B/R_B$. The boundary terms give
\begin{equation}
\partial_u n_N+\nabla_{\bXt}\cdot\mathbf j_N=\frac{2Q_{\rm M2}}{\pi^2R_B^4}\delta^{(4)}(\bX)\,\dot R_B\left(1-\frac{\Xt}{R_B}\right)\delta(R_B-\Xt)=0.
\end{equation}
Thus the current is conserved in the distributional sense, i.e., $\dd J_8=0$.

\subsection{Harmonic function of the M2 distribution}\label{app:green}

We derive the integral representation and normalization of the M2 harmonic function $\cH$. At fixed $u$, differentiation of~\eqref{eq:XY} gives
\begin{align}
\dd X\big|_u&=\frac{r+r_p}{r^{3/2}}c\,\dd r -2\frac{r-r_p}{\sqrt r}s\,\dd\xi,\\
\dd \Xt\big|_u&=\frac{r-r_p}{r^{3/2}}s\,\dd r +2\frac{r+r_p}{\sqrt r}c\,\dd\xi.
\end{align}
The cross terms cancel, so
\begin{equation}
(\dd X)^2\big|_u+(\dd \Xt)^2\big|_u =\frac{P}{r^3}\dd r^2+\frac{4P}{r}\dd\xi^2 .\label{eq:flattransverse}
\end{equation}
Together with $X^2=4(r-r_p)^2c^2/r$ and $\Xt^2=4(r+r_p)^2s^2/r$, this reproduces the fixed-$u$ transverse metric in~\eqref{eq:branemetric}. The full differentials contain the additional terms
\begin{equation}
\dd X=\dd X|_u-\frac{2\dot{r}_p}{\sqrt r}c\,\dd u,\qquad \dd \Xt=\dd \Xt|_u+\frac{2\dot{r}_p}{\sqrt r}s\,\dd u,
\end{equation}
which give the shifted one-forms~\eqref{eq:DXY} and complete the verification of~\eqref{eq:branemetric}.

With dimensionless coordinates $x=X/R_B$ and $\mathbf w=\bXt/R_B$, the reconstructed charge distribution can be checked independently by evaluating the Green integral
\begin{equation}
h_{\rm G}(x,\mathbf w)=\frac1{4\pi^2} \int_{|\mathbf z|<1}\frac{\dd^4z}{[x^2+|\mathbf w-\mathbf z|^2]^3},\qquad w=|\mathbf w|.\label{eq:PWgreen}
\end{equation}
Choosing the polar axis along $\mathbf w$ and performing the angular and radial integrations, we obtain
\begin{equation}
h_{\rm G}(x,w)=\frac{1}{16x^2w^2} \left[x^2+w^2- \frac{(x^2+w^2)^2+x^2-w^2} {\sqrt{[x^2+(w-1)^2][x^2+(w+1)^2]}}\right]. \label{eq:greenclosed}
\end{equation}
Since $R_B^2=16r_p$, the charge normalization in~\eqref{eq:greenmain} corresponds to $h_{\rm G}/(8r_p^3)$. Expressing this function in the transverse coordinates $X=R_Bx$ and $\Xt=R_Bw$ gives
\begin{equation}
\cH=\frac{32}{R_B^4} \frac{(X^2+\Xt^2)L_B-(X^2+\Xt^2)^2-R_B^2(X^2-\Xt^2)}{X^2\Xt^2L_B},\label{eq:Hclosed}
\end{equation}
where $L_B=\sqrt{[X^2+(\Xt-R_B)^2][X^2+(\Xt+R_B)^2]}$. Substituting the coordinate relations~\eqref{eq:XY} into~\eqref{eq:Hclosed} gives $\cH=r^3/(D^2P)$, reproducing the uplifted harmonic function~\eqref{eq:harmonic}. Values on $X=0$ or $\Xt=0$ away from the source follow by taking continuous limits. Rescaling the integration variable as $\bXt'=R_B\mathbf z$, with $R_B^2=16r_p$, yields~\eqref{eq:greenmain}, including its coefficient $128/(\pi^2R_B^4)$.

For $\mathbf R\in\mathbb R^8$ and $\mathcal R=|\mathbf R|$, the eight-dimensional Laplacian satisfies
\begin{equation}
\Delta_8\frac1{\mathcal R^6}=-6\vol(S^7)\delta^{(8)}(\mathbf R) =-2\pi^4\delta^{(8)}(\mathbf R).
\end{equation}
Applying it to~\eqref{eq:greenmain} yields~\eqref{eq:Poisson}. This also shows that the M2 charge fills the four-ball uniformly, with no additional delta-function charge at $\Xt=R_B$.

As a normalization check, the integral gives $\cH\sim64/\mathcal R^6\sim r^{-3}$, where $\mathcal R^2=X^2+\Xt^2\sim4r$ at fixed $u$, in agreement with~\eqref{eq:harmonic}.

At fixed $u$, the radial coordinate $R_{\rm PW}$ and scalar $\alpha_{\rm PW}$ of the static Coulomb solution~\cite{Pope:2003jp} are related to our variables by
\begin{equation}
e^{\alpha_{\rm PW}}=\frac{r+r_p}{r-r_p},\qquad e^{R_{\rm PW}/L}=\frac{r}{r_p}.
\label{eq:PWradial}
\end{equation}
The transverse radii in that solution coincide with the dimensionless variables $x,w$ of~\eqref{eq:PWgreen}. In these coordinates,
\begin{equation}
h_{\rm PW}(x,w)=\frac{\sinh^3\alpha_{\rm PW}}{e^{-\alpha_{\rm PW}}s^2+e^{\alpha_{\rm PW}}c^2},\qquad \cH(X,\Xt;u)=\frac{h_{\rm PW}(x,w)}{8r_p^3}.
\label{eq:PWscaling}
\end{equation}
Comparison with~\eqref{eq:Hclosed} therefore gives $h_{\rm G}=h_{\rm PW}$ on each fixed-$u$ slice.

\subsection{Matching to moving M2 sources}\label{app:momentummatching}

We derive the moving-source fields and the coordinate and gauge transformations used in Section~\ref{sec:momentummatching}. We work at $\theta_0=0$ and $r>r_p(u)>0$. In the comoving coordinates of~\eqref{eq:movingprofiles}, the measure in the harmonic function~\eqref{eq:Qmeasure} and the M2 number measure are related by
\begin{equation}
\frac{128}{\pi^2}\dd^4\mathbf q=\frac{64}{Q_{\rm M2}}\dd N,\qquad \dd N=\frac{2Q_{\rm M2}}{\pi^2}\dd^4\mathbf q.
\end{equation}
Both are independent of $u$ at fixed $\mathbf q$.

\paragraph*{\textbf{The M2 source action.}}  
Let $X^M(\sigma)$ specify the M2 embedding, with worldvolume coordinates $\sigma^a$, $a=0,1,2$, and spacetime indices $M,N,P=0,\ldots,10$. The induced metric is
\begin{equation}
\gamma_{ab}=g_{MN}(X)\,\partial_aX^M\partial_bX^N.
\end{equation}
The bosonic M2 action is~\cite{Bergshoeff:1987cm}
\begin{equation}
\begin{aligned} S_{\rm M2}={}&-T_2\int\dd^3\sigma\sqrt{-\det\gamma}\\
&+\frac{T_2}{3!}\int\dd^3\sigma\, \varepsilon^{abc}C_{MNP}(X)\, \partial_aX^M\partial_bX^N\partial_cX^P, \end{aligned}\label{eq:M2sourceaction}
\end{equation}
where $T_2=(2\pi)^{-2}\ell_p^{-3}$ and $\varepsilon^{abc}$ is the antisymmetric symbol with $\varepsilon^{012}=+1$. We use $C_3=\frac1{3!}C_{MNP}\dd X^M\wedge\dd X^N\wedge\dd X^P$ and choose the worldvolume orientation for a positively charged M2. We first extract the relative charge, current and momentum from the action in flat space, avoiding products of singular self-fields. We then check the resulting weights against the exact single-center M2 geometry by a null rotation. We use static gauge $(\sigma^0,\sigma^1,\sigma^2)=(u,v,y)$, with transverse embedding $\mathbf{x}^i=\mathbf{f}^i(u)$. Set $\bv=\dot{\mathbf{f}}$ and $|\bv|^2=V_{\perp i}V_{\perp i}$. The induced metric and its inverse are
\begin{equation}
\gamma_{ab}=\begin{pmatrix}|\bv|^2&-1&0\\
-1&0&0\\
0&0&1\end{pmatrix}, \qquad \gamma^{ab}=\begin{pmatrix}0&-1&0\\
-1&-|\bv|^2&0\\
0&0&1\end{pmatrix}, \qquad \det\gamma=-1. \label{eq:M2induced}
\end{equation}
Every smooth $\mathbf{f}^i(u)$ satisfies the flat-space embedding equation: $\gamma^{uu}=0$, and the remaining derivative acts along $v$. The metric variation, with $e_a^M=\partial_aX^M$, is
\begin{equation}
T^{MN}_{\rm flat}=-T_2\gamma^{ab}e_a^Me_b^N \delta^{(8)}(\mathbf{x}-\mathbf{f}). \label{eq:M2flatstress}
\end{equation}
In particular, writing $\delta_f=\delta^{(8)}(\mathbf{x}-\mathbf{f})$, we obtain
\begin{equation}
T_{uv}^{\rm flat}=T_2\delta_f,\qquad T_{ui}^{\rm flat}=-T_2V_{\perp i}\delta_f,\qquad T_{uu}^{\rm flat}=T_2|\bv|^2\delta_f. \label{eq:M2stressratios}
\end{equation}
The Wess--Zumino term fixes the charge coefficient $T_2$ and does not contribute to the metric variation. Equation~\eqref{eq:M2stressratios} thus fixes the relative weights of the transverse current and the $uu$-component of the M2 stress tensor.

To check these weights in the backreacted geometry, we determine $\mathsf A_i$ and $\mathsf K$ for a moving single-center M2 solution. We temporarily restore the asymptotically flat harmonic function $\cH_{\rm af}=1+h_{\rm c}$, and take $V_{\perp i}$ to be constant. The flat-space null rotation
\begin{equation}
\mathbf{x}'^i=\mathbf{x}^i-V_\perp^iu,\qquad v'=v-V_{\perp i}\mathbf{x}^i+\tfrac12|\bv|^2u \label{eq:M2nullrotation}
\end{equation}
puts the static M2 metric into~\eqref{eq:travelmetric}, with
\begin{equation}
h_{\rm c}=\frac{Q_{\rm c}}{|\mathbf x-\bv u|^6},\qquad \mathsf A_i=(1-\cH_{\rm af})V_{\perp i}=-h_{\rm c}V_{\perp i},\qquad \mathsf K=(\cH_{\rm af}-1)|\bv|^2=h_{\rm c}|\bv|^2.
\label{eq:M2boostcoefficients}
\end{equation}
Here $Q_{\rm c}$ is the charge coefficient of a single center. For general profiles the exterior equations admit transverse harmonic functions $\cH$, $\mathsf A_i$ and $\mathsf K$ satisfying $\partial_u\cH=\partial_i\mathsf A_i$~\cite{Sfetsos:2005bi}. Dropping the additive constant in $\cH_{\rm af}$ in the near-horizon limit and superposing the centers with the weights in~\eqref{eq:M2stressratios} gives~\eqref{eq:travelprescription} in the continuum limit.

\paragraph*{\textbf{Fields of the moving M2 distribution.}}
To evaluate the moments in~\eqref{eq:travelprescription}, we introduce the weighted Green integral
\begin{equation}
I_F=\frac{128}{\pi^2}\int_{B^4_1}\frac{(1-|\mathbf q|^2)\,\dd^4\mathbf q}{|\mathbf x-\mathbf f|^6}.
\label{eq:weightedGreen}
\end{equation}
Choosing the polar axis along $\bXt$ and performing the angular and radial integrations, we obtain
\begin{equation}
I_F=\frac{r(r^2+r_p^2)}{8r_p^2D^2}-\frac1{16r_p^3}\log\frac{r+r_p}{r-r_p}=F(r;r_p).
\label{eq:weightedFidentity}
\end{equation}
The integral of $1-|\mathbf q|^2$ over the unit four-ball is $\pi^2/6$. Hence $I_F\sim64/(3\mathcal R^6)\sim1/(3r^3)$, in agreement with~\eqref{eq:Fasym}. Equation~\eqref{eq:weightedGreen} also shows that $F$ is positive and harmonic in the transverse coordinates outside the ball. Since $|\mathbf f|^2=R_B^2|\mathbf q|^2$, subtracting~\eqref{eq:weightedGreen} from~\eqref{eq:Qmeasure} gives
\begin{equation}
\frac{128}{\pi^2}\int_{B^4_1}\frac{|\mathbf f|^2\,\dd^4\mathbf q}{|\mathbf x-\mathbf f|^6}=R_B^2(\cH-F).
\label{eq:secondGreenmoment}
\end{equation}

For the first moment, we differentiate~\eqref{eq:weightedGreen} at fixed $u$. Since $\mathbf f=(\mathbf 0,R_B\mathbf q)$, the Green function obeys $\partial_{\Xt^a}|\mathbf x-\mathbf f|^{-6}=-R_B^{-1}\partial_{\mathbf q^a}|\mathbf x-\mathbf f|^{-6}$. Integration by parts on the unit four-ball gives
\begin{equation}
\partial_{\Xt^a}I_F=-\frac{128}{\pi^2R_B}\int_{B^4_1}(1-|\mathbf q|^2)\,\partial_{\mathbf q^a}|\mathbf x-\mathbf f|^{-6}\,\dd^4\mathbf q
=-\frac{256}{\pi^2R_B}\int_{B^4_1}\frac{\mathbf q^a\,\dd^4\mathbf q}{|\mathbf x-\mathbf f|^6}.
\label{eq:firstmomentIBP}
\end{equation}
The boundary term vanishes because the weight is zero at $|\mathbf q|=1$. Using $I_F=F$ and $\mathbf f_{\Xt^a}=R_B\mathbf q^a$, we find
\begin{equation}
\frac{128}{\pi^2}\int_{B^4_1}\frac{\mathbf f_{\Xt^a}\,\dd^4\mathbf q}{|\mathbf x-\mathbf f|^6}=-\frac{R_B^2}{2}\partial_{\Xt^a}F,\qquad \mathbf f_{X^a}=0.
\label{eq:firstGreenmoment}
\end{equation}
Substituting these moments into~\eqref{eq:travelprescription} with $\dot{\mathbf f}=(\dot r_p/2r_p)\mathbf f$ and $R_B^2=16r_p$, we obtain
\begin{equation}
\mathsf A_{X^a}^{\rm M2}=0,\qquad \mathsf A_{\Xt^a}^{\rm M2}=4\dot r_p\,\partial_{\Xt^a}F,\qquad \mathsf K_{\rm M2}=\frac{4\dot r_p^2}{r_p}(\cH-F),
\label{eq:travelmoments}
\end{equation}
where $F$ is the radial function in~\eqref{eq:F} evaluated at $r(\mathbf x,u)$.
\paragraph*{\textbf{Matching the metric and three-form potential.}}
Expanding $\mathcal D X$ and $\mathcal D \Xt$ in~\eqref{eq:branemetric} gives
\begin{subequations}\label{eq:uptravel}
\begin{align}
\mathsf A_i^{\rm up}&=\cH b_i,\qquad \mathsf K_{\rm up}=H+\frac{4\dot{r}_p^2}{r}\cH,\\
b_{X^a}&=\frac{\dot{r}_p X^a}{r-r_p},\qquad b_{\Xt^a}=-\frac{\dot{r}_p \Xt^a}{r+r_p}.
\end{align}
\end{subequations}
In obtaining $\mathsf K_{\rm up}$, we used $b_i b_i=4\dot{r}_p^2/r$. $\mathsf A_i^{\rm up}$ and $\mathsf A_i^{\rm M2}$ differ by a gradient,
\begin{equation}
\mathsf A_i^{\rm up}-\mathsf A_i^{\rm M2}=\partial_i\Lambda_v, \qquad \Lambda_v=\dot{r}_p\left(\frac{r_p}{2D^2}-2F\right). \label{eq:LambdaV}
\end{equation}
To verify the gradient relation, we need the radial derivatives in Cartesian transverse coordinates. At fixed $u$, inversion of the coordinate Jacobian gives
\begin{equation}
\partial_X r=\frac{r^{3/2}(r+r_p)\cos\xi}{P},\qquad \partial_{\Xt} r=\frac{r^{3/2}(r-r_p)\sin\xi}{P}. \label{eq:rXYderivatives}
\end{equation}
Writing the difference of the vector coefficients as a one-form in $(r,\xi)$ coordinates gives
\begin{align}
(\mathsf A_i^{\rm up}-\mathsf A_i^{\rm M2})\dd \mathbf{x}^i\big|_u &=\dot{r}_p\frac{2r(r-r_p)}{D^3}\dd r\nonumber\\
&=\dd_{\mathbf{x}}\!\left[\dot{r}_p\left(\frac{r_p}{2D^2}-2F\right)\right], \label{eq:vectorgradientproof}
\end{align}
with no $\dd\xi$ component. Here $\dd_{\mathbf{x}}$ is the transverse differential at fixed $u$. This proves~\eqref{eq:LambdaV}. At large $r$ the shift has the expansion
\begin{equation}
\Lambda_v=-\frac{2\dot{r}_p}{3r^3}+\frac{r_p\dot{r}_p}{2r^4}+\OO(r^{-5}), \label{eq:LambdaUV}
\end{equation}
so the boundary value of $v$ is unchanged. The shift $v_{\rm up}=v_{\rm M2}+\Lambda_v$ then maps the coefficients to $\mathsf A_i^{\rm M2}$ and $\mathsf K_{\rm up}-2\partial_u\Lambda_v|_{\mathbf{x}}$. The $u$ derivative must include the implicit dependence of $r,\xi$ at fixed $\mathbf{x}$. Differentiating~\eqref{eq:XY} with $X,\Xt$ fixed gives
\begin{equation}
\left.\partial_{r_p} r\right|_{\mathbf{x}} =\frac{2r(r_p+r\cos2\xi)}{P},\qquad \left.\partial_{r_p}\xi\right|_{\mathbf{x}} =-\frac{r\sin2\xi}{P}. \label{eq:fixedxderivatives}
\end{equation}
The radial derivative of $F$ follows from~\eqref{eq:F}, while homogeneity of degree $-3$ in $(r,r_p)$ determines its derivative with respect to $r_p$ at fixed $r$,
\begin{equation}
\partial_r F=-\frac{r^2}{D^3},\qquad \left.\partial_{r_p} F\right|_r=\frac{-3F-r\partial_r F}{r_p}. \label{eq:Fhomogeneity}
\end{equation}
For $\mathcal G_v=r_p/(2D^2)-2F$, the chain rule therefore gives
\begin{equation}
\left.\partial_{r_p}\mathcal G_v\right|_{\mathbf{x}} =\frac{6F}{r_p}-\frac{3}{2D^2} +2\cH\left(\frac1r-\frac1{r_p}\right),\qquad \left.\partial_u\Lambda_v\right|_{\mathbf{x}} =\ddot r_p\mathcal G_v+\dot{r}_p^2\left.\partial_{r_p}\mathcal G_v\right|_{\mathbf{x}}. \label{eq:Gfixedx}
\end{equation}
Substitution into $H+4\dot{r}_p^2\cH/r-2\partial_u\Lambda_v|_{\mathbf{x}}$ cancels the $D^{-2}$ terms and leaves
\begin{equation}
\frac{4\dot{r}_p^2}{r_p}\cH +\left(\Sigma+4\ddot r_p-\frac{12\dot{r}_p^2}{r_p}\right)F =\mathsf K_{\rm M2}+(\Sigma-\Sigma^{\rm M2})F,
\end{equation}
which proves~\eqref{eq:momentummatch} for arbitrary smooth $r_p>0$ in the exterior.

Finally, at $\theta_0=0$, the potential~\eqref{eq:C3full} and a potential for the traveling M2 solution are
\begin{align}
C_3^{\rm up}&=\cH^{-1}\dd u\wedge\dd v_{\rm up}\wedge\dd y +\frac{2\dot{r}_p\cos2\xi}{r}\dd u\wedge\dd y\wedge\dd r,\nonumber\\
C_3^{\rm M2}&=\cH^{-1}\dd u\wedge (\dd v_{\rm M2}-\mathsf A_i^{\rm M2}\dd \mathbf{x}^i)\wedge\dd y. \label{eq:movingC3potentials}
\end{align}
After the same shift of $v$, their difference is
\begin{equation}
C_3^{\rm up}-C_3^{\rm M2} =\dd u\wedge\dd y\wedge \left(\frac{2\dot{r}_p\cos2\xi}{r}\dd r-b_i\dd \mathbf{x}^i\right). \label{eq:C3difference}
\end{equation}
To evaluate this difference, we use the transverse one-form in~\eqref{eq:uptravel},
\begin{equation}
b_i\dd \mathbf{x}^i\big|_u =\dot{r}_p\left[\frac{2(r_p+r\cos2\xi)}{r^2}\dd r -4\sin2\xi\,\dd\xi\right].
\end{equation}
Substituting this one-form into~\eqref{eq:C3difference} gives
\begin{equation}
C_3^{\rm up}-C_3^{\rm M2} =\dd\!\left[2\dot{r}_p\left(\frac{r_p}{r}-\cos2\xi\right) \dd u\wedge\dd y\right]. \label{eq:movingC3gauge}
\end{equation}
Terms proportional to $\dd u$ from differentiating the coefficient vanish upon wedging with $\dd u\wedge\dd y$. In the orientation~\eqref{eq:orientation}, moving a transverse one-form past $\dd u\wedge\dd y$ gives a plus sign, fixing the sign in~\eqref{eq:movingC3gauge}. The four-form field strengths therefore agree for every $\Sigma(u)$. Together with the metric matching at $\Sigma=\Sigma^{\rm M2}$ and the charge normalization, this establishes equality of the exterior fields for the M2 sources specified in Section~\ref{sec:momentummatching}.

\paragraph*{\textbf{Normalization of the collective modulus.}}
Using $16\pi G_{11}=(2\pi)^8\ell_p^9$ and the radius $2L$ of $S^7$ gives
\begin{equation}
\frac{L^2}{16\pi G_{S^7}^{(4)}} =\frac{L^2\operatorname{vol}(S^7)(2L)^7}{(2\pi)^8\ell_p^9} =\frac{L^9}{6\pi^4\ell_p^9}.
\end{equation}
Together with~\eqref{eq:quantization}, this gives~\eqref{eq:stressnormalization}. The mean squared radius of the unit four-ball is
\begin{equation}
\frac{1}{Q_{\rm M2}}\int_{B^4_1}|\mathbf q|^2\,\dd N=\frac{2}{\pi^2}\int_{B^4_1}|\mathbf q|^2\,\dd^4\mathbf q=\frac23.
\end{equation}
With $\mathbf f=(\mathbf 0,4\sqrt{r_p}\,\mathbf q)$, this gives~\eqref{eq:kineticmatch} and $T_2L^3\int|\mathbf f|^2\,\dd N=32\mathcal N_{\rm grav}r_p$.

\paragraph*{\textbf{Independent gravitational wave.}}
At fixed M2 charge and current, the independent wave has coefficient $\Sigma^{\rm GW}=\Sigma-\Sigma^{\rm M2}$ as in~\eqref{eq:Pi}. By~\eqref{eq:weightedFidentity}, its contribution to the traveling-brane metric is
\begin{equation}
\mathsf K_{\rm extra}=\Sigma^{\rm GW}(u)F(r;r_p(u))=\frac{128\Sigma^{\rm GW}(u)}{\pi^2}\int_{B^4_1}\frac{(1-|\mathbf q|^2)\,\dd^4\mathbf q}{|\mathbf x-\mathbf f|^6}.
\label{eq:extramomentum}
\end{equation}
This representation assigns the wave a spatial weight $1-|\mathbf q|^2$ on the same four-ball. In this source model, $\Sigma^{\rm GW}\geq0$ gives a nonnegative additional contribution to the $uu$-component of the boundary stress tensor. The weight reproduces the radial mode of the four-dimensional truncation, while the microscopic origin of the independent wave remains undetermined.

\providecommand{\href}[2]{#2}\begingroup\raggedright

\endgroup


\begin{thebibliography}{99}

\bibitem{Aharony:2008ug}
O.~Aharony, O.~Bergman, D.~L.~Jafferis and J.~Maldacena, ``N=6 superconformal Chern-Simons-matter theories, M2-branes and their gravity duals,'' JHEP \textbf{10}, 091 (2008)
[arXiv:0806.1218 [hep-th]].

\bibitem{Hosomichi:2008jb}
K.~Hosomichi, K.~M.~Lee, S.~Lee, S.~Lee and J.~Park, ``N=5,6 Superconformal Chern-Simons Theories and M2-branes on Orbifolds,'' JHEP \textbf{09}, 002 (2008)
[arXiv:0806.4977 [hep-th]].

\bibitem{Gomis:2008vc}
J.~Gomis, D.~Rodriguez-Gomez, M.~Van Raamsdonk and H.~Verlinde, ``A Massive Study of M2-brane Proposals,'' JHEP \textbf{09}, 113 (2008)
[arXiv:0807.1074 [hep-th]].

\bibitem{Kim:2010mr}
H.~C.~Kim and S.~Kim, ``Supersymmetric vacua of mass-deformed M2-brane theory,'' Nucl. Phys. B \textbf{839}, 96-111 (2010)
[arXiv:1001.3153 [hep-th]].

\bibitem{Pope:2003jp}
C.~N.~Pope and N.~P.~Warner, ``A Dielectric flow solution with maximal supersymmetry,'' JHEP \textbf{04}, 011 (2004)
[arXiv:hep-th/0304132 [hep-th]].

\bibitem{Bena:2004jw}
I.~Bena and N.~P.~Warner, ``A Harmonic family of dielectric flow solutions with maximal supersymmetry,'' JHEP \textbf{12}, 021 (2004)
[arXiv:hep-th/0406145 [hep-th]].

\bibitem{Lin:2004nb}
H.~Lin, O.~Lunin and J.~M.~Maldacena, ``Bubbling AdS space and 1/2 BPS geometries,'' JHEP \textbf{10}, 025 (2004)
[arXiv:hep-th/0409174 [hep-th]].

\bibitem{Jang:2016aug}
D.~Jang, Y.~Kim, O.~K.~Kwon and D.~D.~Tolla, ``Mass-deformed ABJM Theory and LLM Geometries: Exact Holography,'' JHEP \textbf{04}, 104 (2017)
[arXiv:1612.05066 [hep-th]].

\bibitem{Kim:2018qle}
K.~K.~Kim and O.~K.~Kwon, ``Janus ABJM Models with Mass Deformation,'' JHEP \textbf{08}, 082 (2018)
[arXiv:1806.06963 [hep-th]].

\bibitem{Gauntlett:2018vhk}
J.~P.~Gauntlett and C.~Rosen, ``Susy Q and spatially modulated deformations of ABJM theory,'' JHEP \textbf{10}, 066 (2018)
[arXiv:1808.02488 [hep-th]].

\bibitem{Arav:2018njv}
I.~Arav, J.~P.~Gauntlett, M.~Roberts and C.~Rosen, ``Spatially modulated and supersymmetric deformations of ABJM theory,'' JHEP \textbf{04}, 099 (2019)
[arXiv:1812.11159 [hep-th]].

\bibitem{Kim:2019kns}
K.~K.~Kim, Y.~Kim, O.~K.~Kwon and C.~Kim, ``Aspects of Massive ABJM Models with Inhomogeneous Mass Parameters,'' JHEP \textbf{12}, 153 (2019)
[arXiv:1910.05044 [hep-th]].

\bibitem{Ahn:2019pqy}
B.~Ahn, S.~Hyun, K.~K.~Kim, O.~K.~Kwon and S.~A.~Park, ``AdS Q-Soliton and Inhomogeneously mass-deformed ABJM Model,'' JHEP \textbf{02}, 132 (2020)
[arXiv:1911.05783 [hep-th]].

\bibitem{Hyun:2019juj}
S.~Hyun, B.~Ahn, K.~K.~Kim, O.~K.~Kwon and S.~A.~Park, ``Thermodynamics of Inhomogeneously Mass-deformed ABJM Model and Pressure Anisotropy,'' JHEP \textbf{02}, 062 (2020)
[arXiv:1912.00784 [hep-th]].

\bibitem{Kim:2020jrs}
Y.~Kim, O.~K.~Kwon and D.~D.~Tolla, ``Super Yang-Mills Theories with Inhomogeneous Mass Deformations,'' JHEP \textbf{12}, 060 (2020)
[arXiv:2008.00868 [hep-th]].

\bibitem{Kwon:2021flc}
O.~K.~Kwon, C.~Kim and Y.~Kim, ``Supersymmetric inhomogeneous field theories in 1+1 dimensions,'' JHEP \textbf{01}, 140 (2022)
[arXiv:2110.13393 [hep-th]].

\bibitem{Kwon:2022fhv}
O.~K.~Kwon, J.~Ho, S.~A.~Park and S.~H.~Yi, ``Toward quantization of inhomogeneous field theory,'' Eur. Phys. J. Plus \textbf{138}, no.3, 202 (2023)
[arXiv:2206.13210 [hep-th]].

\bibitem{Ho:2022omx}
J.~Ho, O.~K.~Kwon, S.~A.~Park and S.~H.~Yi, ``Supersymmetric backgrounds in (1 + 1) dimensions and inhomogeneous field theory,'' JHEP \textbf{11}, 219 (2023)
[arXiv:2211.05699 [hep-th]].

\bibitem{Kim:2023abp}
Y.~Kim, O.~K.~Kwon and D.~D.~Tolla, ``Spontaneous supersymmetry breaking in inhomogeneous supersymmetric field theories and BPS vacua,'' JHEP \textbf{11}, 074 (2023)
[arXiv:2308.08136 [hep-th]].

\bibitem{Kim:2024gpu}
Y.~Kim, O.~K.~Kwon, H.~Song and C.~Kim, ``Inhomogeneous abelian Chern-Simons Higgs model with new inhomogeneous BPS vacuum and solitons,'' JHEP \textbf{03}, 065 (2025)
[arXiv:2409.11978 [hep-th]].

\bibitem{Kim:2024gfn}
Y.~Kim, S.~Jeon, O.~K.~Kwon, H.~Song and C.~Kim, ``Vacuum and vortices in the inhomogeneous Abelian Higgs model,'' Phys. Rev. D \textbf{111}, no.4, 045018 (2025)
[arXiv:2409.12451 [hep-th]].

\bibitem{Herzog:2019bom}
C.~P.~Herzog and I.~Shamir, ``On Marginal Operators in Boundary Conformal Field Theory,'' JHEP \textbf{10}, 088 (2019)
[arXiv:1906.11281 [hep-th]].

\bibitem{Dulac:2026hry}
R.~Dulac, ``A New Holographic Duality for Conformal Mass Deformations,'' [arXiv:2611.03784 [hep-th]].

\bibitem{Chu:2006pa}
C.~S.~Chu and P.~M.~Ho, ``Time-dependent AdS/CFT duality and null singularity,'' JHEP \textbf{04}, 013 (2006)
[arXiv:hep-th/0602054 [hep-th]].

\bibitem{Das:2006dz}
S.~R.~Das, J.~Michelson, K.~Narayan and S.~P.~Trivedi, ``Time dependent cosmologies and their duals,'' Phys. Rev. D \textbf{74}, 026002 (2006)
[arXiv:hep-th/0602107 [hep-th]].

\bibitem{Das:2006pw}
S.~R.~Das, J.~Michelson, K.~Narayan and S.~P.~Trivedi, ``Cosmologies with Null Singularities and their Gauge Theory Duals,'' Phys. Rev. D \textbf{75}, 026002 (2007)
[arXiv:hep-th/0610053 [hep-th]].

\bibitem{Awad:2007fj}
A.~Awad, S.~R.~Das, K.~Narayan and S.~P.~Trivedi, ``Gauge theory duals of cosmological backgrounds and their energy momentum tensors,'' Phys. Rev. D \textbf{77}, 046008 (2008)
[arXiv:0711.2994 [hep-th]].

\bibitem{Narayan:2012wn}
K.~Narayan, ``AdS null deformations with inhomogeneities,'' Phys. Rev. D \textbf{86}, 126004 (2012)
[arXiv:1209.4348 [hep-th]].

\bibitem{Celi:2006pd}
A.~Celi, ``Null deformed domain wall,'' JHEP \textbf{02}, 078 (2007)
[arXiv:hep-th/0610300 [hep-th]].

\bibitem{Klemm:2009uw}
D.~Klemm and E.~Zorzan, ``All null supersymmetric backgrounds of N=2, D=4 gauged supergravity coupled to abelian vector multiplets,'' Class. Quant. Grav. \textbf{26}, 145018 (2009)
[arXiv:0902.4186 [hep-th]].

\bibitem{Ishino:2005ru}
T.~Ishino, H.~Kodama and N.~Ohta, ``Time-dependent solutions with null killing spinor in M-theory and superstrings,'' Phys. Lett. B \textbf{631}, 68-73 (2005)
[arXiv:hep-th/0509173 [hep-th]].

\bibitem{Ohta:2006sw}
N.~Ohta and K.~L.~Panigrahi, ``Supersymmetric Intersecting Branes in Time-dependent Backgrounds,'' Phys. Rev. D \textbf{74}, 126003 (2006)
[arXiv:hep-th/0610015 [hep-th]].

\bibitem{Maeda:2009tq}
K.~i.~Maeda, N.~Ohta, M.~Tanabe and R.~Wakebe, ``Supersymmetric Intersecting Branes in Time-dependent Backgrounds,'' JHEP \textbf{06}, 036 (2009)
[arXiv:0903.3298 [hep-th]].

\bibitem{Sfetsos:2005bi}
K.~Sfetsos, ``Fundamental branes and shock waves,'' Nucl. Phys. B \textbf{726}, 1-34 (2005)
[arXiv:hep-th/0507134 [hep-th]].

\bibitem{Dabholkar:1995nc}
A.~Dabholkar, J.~P.~Gauntlett, J.~A.~Harvey and D.~Waldram, ``Strings as solitons and black holes as strings,'' Nucl. Phys. B \textbf{474}, 85-121 (1996)
[arXiv:hep-th/9511053 [hep-th]].

\bibitem{Imaanpur:2010yk}
A.~Imaanpur and M.~Naghdi, ``Dual Instantons in Anti-membranes Theory,'' Phys. Rev. D \textbf{83}, 085025 (2011)
[arXiv:1012.2554 [hep-th]].

\bibitem{Minahan:2008hf}
J.~A.~Minahan and K.~Zarembo, ``The Bethe ansatz for superconformal Chern-Simons,'' JHEP \textbf{09}, 040 (2008)
[arXiv:0806.3951 [hep-th]].

\bibitem{Klebanov:1999tb}
I.~R.~Klebanov and E.~Witten, ``AdS / CFT correspondence and symmetry breaking,'' Nucl. Phys. B \textbf{556}, 89-114 (1999)
[arXiv:hep-th/9905104 [hep-th]].

\bibitem{Freedman:2016yue}
D.~Z.~Freedman, K.~Pilch, S.~S.~Pufu and N.~P.~Warner, ``Boundary Terms and Three-Point Functions: An AdS/CFT Puzzle Resolved,'' JHEP \textbf{06}, 053 (2017)
[arXiv:1611.01888 [hep-th]].

\bibitem{Balasubramanian:1999re}
V.~Balasubramanian and P.~Kraus, ``A Stress tensor for Anti-de Sitter gravity,'' Commun. Math. Phys. \textbf{208}, 413-428 (1999)
[arXiv:hep-th/9902121 [hep-th]].

\bibitem{deHaro:2000vlm}
S.~de Haro, S.~N.~Solodukhin and K.~Skenderis, ``Holographic reconstruction of space-time and renormalization in the AdS / CFT correspondence,'' Commun. Math. Phys. \textbf{217}, 595-622 (2001)
[arXiv:hep-th/0002230 [hep-th]].

\bibitem{Skenderis:2002wp}
K.~Skenderis, ``Lecture notes on holographic renormalization,'' Class. Quant. Grav. \textbf{19}, 5849-5876 (2002)
[arXiv:hep-th/0209067 [hep-th]].

\bibitem{deWit:1982bul}
B.~de Wit and H.~Nicolai, ``N=8 Supergravity,'' Nucl. Phys. B \textbf{208}, 323 (1982)

\bibitem{Cvetic:1999au}
M.~Cvetic, H.~Lu and C.~N.~Pope, ``Four-dimensional N=4, SO(4) gauged supergravity from D = 11,'' Nucl. Phys. B \textbf{574}, 761-781 (2000)
[arXiv:hep-th/9910252 [hep-th]].

\bibitem{deWit:1986oxb}
B.~de Wit and H.~Nicolai, ``The Consistency of the S**7 Truncation in D=11 Supergravity,'' Nucl. Phys. B \textbf{281}, 211-240 (1987)

\bibitem{Freund:1980xh}
P.~G.~O.~Freund and M.~A.~Rubin, ``Dynamics of Dimensional Reduction,'' Phys. Lett. B \textbf{97}, 233-235 (1980)

\bibitem{Cvetic:1999xx}
M.~Cvetic, S.~S.~Gubser, H.~Lu and C.~N.~Pope, ``Symmetric potentials of gauged supergravities in diverse dimensions and Coulomb branch of gauge theories,'' Phys. Rev. D \textbf{62}, 086003 (2000)
[arXiv:hep-th/9909121 [hep-th]].

\bibitem{Duff:1990xz}
M.~J.~Duff and K.~S.~Stelle, ``Multi-membrane solutions of D = 11 supergravity,'' Phys. Lett. B \textbf{253}, 113-118 (1991)

\bibitem{Callan:1970ze}
C.~G.~Callan, Jr., S.~R.~Coleman and R.~Jackiw, ``A New improved energy - momentum tensor,'' Annals Phys. \textbf{59}, 42-73 (1970)

\bibitem{Bena:2000zb}
I.~Bena, ``The M theory dual of a three-dimensional theory with reduced supersymmetry,'' Phys. Rev. D \textbf{62}, 126006 (2000)
[arXiv:hep-th/0004142 [hep-th]].

\bibitem{Hofman:2008ar}
D.~M.~Hofman and J.~Maldacena, ``Conformal collider physics: Energy and charge correlations,'' JHEP \textbf{05}, 012 (2008) [arXiv:0803.1467 [hep-th]].

\bibitem{Barnich:2006av}
G.~Barnich and G.~Comp\`ere, ``Classical central extension for asymptotic symmetries at null infinity in three spacetime dimensions,'' Class. Quant. Grav. \textbf{24}, F15 (2007) [arXiv:gr-qc/0610130].

\bibitem{Hartong:2015usd}
J.~Hartong, ``Holographic reconstruction of 3D flat space-time,'' JHEP \textbf{10}, 104 (2016) [arXiv:1511.01387 [hep-th]].

\bibitem{Koeller:2015qmn}
J.~Koeller and S.~Leichenauer, ``Holographic Proof of the Quantum Null Energy Condition,'' Phys. Rev. D \textbf{94}, no.2, 024026 (2016)
[arXiv:1512.06109 [hep-th]].

\bibitem{Hubeny:2007xt}
V.~E.~Hubeny, M.~Rangamani and T.~Takayanagi, ``A Covariant holographic entanglement entropy proposal,'' JHEP \textbf{07}, 062 (2007)
[arXiv:0705.0016 [hep-th]].

\bibitem{Gauntlett:2002fz}
J.~P.~Gauntlett and S.~Pakis, ``The Geometry of D = 11 killing spinors,'' JHEP \textbf{04}, 039 (2003)
[arXiv:hep-th/0212008 [hep-th]].

\bibitem{Gauntlett:2003wb}
J.~P.~Gauntlett, J.~B.~Gutowski and S.~Pakis, ``The Geometry of D = 11 null Killing spinors,'' JHEP \textbf{12}, 049 (2003)
[arXiv:hep-th/0311112 [hep-th]].

\bibitem{Binder:2019mpb}
D.~J.~Binder, S.~M.~Chester and S.~S.~Pufu, ``AdS$_4$/CFT$_3$ from Weak to Strong String Coupling,'' JHEP \textbf{01}, 034 (2020) [arXiv:1906.07195 [hep-th]].

\bibitem{Freedman:2013oja}
D.~Z.~Freedman and S.~S.~Pufu, ``The Holography of F-maximization,'' JHEP \textbf{03}, 135 (2014) [arXiv:1302.7310 [hep-th]].

\bibitem{Cremmer:1978km}
E.~Cremmer, B.~Julia and J.~Scherk, ``Supergravity Theory in 11 Dimensions,'' Phys. Lett. B \textbf{76}, 409-412 (1978)

\bibitem{Page:1983mke}
D.~N.~Page, ``Classical Stability of Round and Squashed Seven Spheres in Eleven-dimensional Supergravity,'' Phys. Rev. D \textbf{28}, 2976 (1983)

\bibitem{Marolf:2000cb}
D.~Marolf, ``Chern-Simons terms and the three notions of charge,'' [arXiv:hep-th/0006117 [hep-th]].

\bibitem{Bergshoeff:1987cm}
E.~Bergshoeff, E.~Sezgin and P.~K.~Townsend, ``Supermembranes and Eleven-Dimensional Supergravity,'' Phys. Lett. B \textbf{189}, 75-78 (1987)
\end{thebibliography}
\end{document}